\documentclass[11pt]{article}
\usepackage[margin=1in]{geometry}
\usepackage{amsmath,amssymb,amsthm,array,booktabs,hyperref}
\newtheorem{proposition}{Proposition}
\newtheorem{theorem}[proposition]{Theorem}
\newtheorem{lemma}[proposition]{Lemma}
\newtheorem*{framedlemma}{Lemma}
\newtheorem{corollary}[proposition]{Corollary}

\newcommand{\PP}{\mathbb P}
\newcommand{\CC}{\mathbb C}
\newcommand{\cO}{\mathcal O}
\newcommand{\KN}{\mathcal K}
\title{Ramond correlators and the spinor-valued superstring measure}
\author{Ron Donagi\\[3pt]
\small Departments of Mathematics and Physics\\
\small University of Pennsylvania, Philadelphia, PA, USA}
\date{}
\begin{document}
\maketitle

\begin{abstract}
We compare the geometric spinor-valued superstring measure with the
paired fixed-spin Ramond--Neveu--Schwarz block in flat ten-dimensional
spacetime. In genus \(g\geq1\), we take \(2r\geq2\) Ramond--Ramond
ground states at zero external momenta and integrate the common loop
momentum. On each connected marked good chart near the physical
diagonal, we use the free-field Schiffer prescription with disjoint
left and right supports and assume the ordinary unnormalized
stress-tensor Ward identity. Matching one nonzero matrix element of
the unprojected tensor at a single reduced point then gives equality
for every polarization, to every order in the left and right odd
moduli. A recursion extends this equality, with the same
normalization, to any finite number of separated zero-momentum
Neveu--Schwarz matter currents on either sheet. The proof combines
residue Ward identities with a determinant comparison in one
transverse Ramond state.

For two Ramond punctures we compare neutral chiral coefficients at
zero loop momentum in genera one through three. In genus two we also
verify one projected coefficient of bidegree \((3,3)\) in fixed
super-period coordinates, including the finite antighost contact
term. On the sphere at zero momentum, the reduced chiral
differentials agree up to one constant for each \(2r\geq4\). For six
punctures the same constant gives agreement on the full chiral
supermoduli space before odd integration. For four Ramond states at
on-shell momenta and uniform chirality on each sheet, we recover the
four-point differential and the closed-string integral over the
cross-ratio, up to the overall sphere and vertex normalization.
\end{abstract}

\tableofcontents
\clearpage

\section{Introduction: The comparison problem}\label{sec:intro}
The goal of this work is to test the spinor-valued superstring measure
proposed in~\cite{I} by comparing its predictions with correlators in
the Ramond--Neveu--Schwarz worldsheet theory. (With the hope of making
this accessible to geometers, some worldsheet terminology is explained
in geometric terms in Section~\ref{sec:guide}.) We find agreement in
the following cases.

\begin{itemize}

\item \emph{Ramond ground states in arbitrary positive genus.}
For \(g\geq1\) and \(2r\geq2\) Ramond--Ramond punctures, at zero
external momenta and with the common loop momentum integrated, the
physical and geometric tensors agree to every order in the odd moduli
up to one nonzero constant \(C_{g,r}^{LR}\). This holds at fixed spin
on each connected marked good chart, under the Schiffer and Ward
identity hypotheses of Theorem~\ref{thm:paired-scalar}. One nonzero
matrix element of the unprojected tensor at one reduced point fixes
the normalization for every polarization and every external GSO
projection on that chart.

\item \emph{Additional Neveu--Schwarz matter currents.}
Under the same hypotheses, the comparison extends to any finite number
of separated zero-momentum NS matter currents on either sheet. The
constant is the same \(C_{g,r}^{LR}\) as for the Ramond tensor with
no additional insertions (Proposition~\ref{prop:separated-ns-currents}).

\item \emph{The chiral matter tensor.}
On the reduced good locus in any genus, the geometric and physical
Ramond matter tensors have the same relative polarization coefficients,
including their signs and phases in common Clifford frames. The
remaining factor is independent of the external states but can depend
on the pointed spin curve. On the sphere this projective agreement
persists over the odd moduli (Theorem~\ref{thm:unsquared} and
Proposition~\ref{prop:exact-sphere}).

\item \emph{Any even number of Ramond ground states on the sphere.}
For \(2r\geq4\) at zero momentum, the reduced chiral differentials,
including the ghost determinant, agree up to one constant for each
\(r\), independent of the marked points and external spinors. For six
Ramond states the same constant gives agreement on the full chiral
supermoduli space before odd integration. The unprojected six-point
tensor is nonzero, while its uniform external GSO projection vanishes
(Theorem~\ref{thm:sphere-reduced} and Proposition~\ref{prop:six-full}).

\item \emph{Four Ramond states on the sphere at on-shell momenta.}
For each choice of uniform chirality on a sheet, the geometric and
physical four-point differentials on \(M_{0,4}\) agree up to one
constant independent of the cross-ratio and the polarizations.
Restoring the Koba--Nielsen factor and pairing the two sheets gives
the closed-string four-point integral up to the overall sphere and
vertex normalization (Theorem~\ref{four} and
Section~\ref{sec:twisted-periods}).

\item \emph{Two Ramond states and one NS vector on the sphere.}
The geometric Ramond pairing, with the Clifford action of the NS
polarization \(e\) on one spinor, gives the physical three-point
tensor up to the overall chiral normalization. In the standard BPZ
frame the physical fermion--spin-field OPE fixes the insertion to
\(\Gamma(e)/\sqrt{2}\) (Section~\ref{sec:three-point}).

\item \emph{Direct two-Ramond comparisons in genera one, two, and three.}
At zero external and loop momenta, the neutral chiral coefficients
agree on the full marked good chart up to one constant \(c_g\) in
each genus. The direct calculations exhaust the even odd-modulus
degrees, including the quadratic terms in genus two and the quartic
terms in genus three. Assuming factorization of the leading vacuum
coefficients, separating NS sewing determines \(c_1c_3/c_2^2\) up
to the remaining relative period-frame sign
(Corollary~\ref{cor:signed-ns-sewing}).

\item \emph{Projected two-Ramond blocks in genera one and two.}
In genus one the mixed response gives the entire fixed-spin,
GSO-projected block up to its common normalization. In genus two
the charge-four and charge-six first responses agree in relative
sign and magnitude. Fixing the scale with one nonzero
bidegree-\((1,1)\) entry also gives agreement for the calculated
bidegree-\((3,3)\) coefficient in the tested polarization, with no
further normalization (Sections~\ref{sec:elliptic-spin-sum}
and~\ref{sec:projected-test}). For these projected blocks we integrate the common loop
momentum, and in genus two we compute the bidegree-\((3,3)\) coefficient
in fixed super-period coordinates.

\end{itemize}

In joint work with Ott~\cite{DO24}, we used the super Mumford
isomorphism and the Ramond super period pairing to construct a scalar
measure near the diagonal of doubled supermoduli for \(g\geq2\) and
\(2r\geq4\) Ramond punctures.

A Ramond insertion has a space of ground states at its puncture.
Let \(G\) denote the geometric measure of \cite{I} and \(B\) the
worldsheet functional of those states, expressed in common determinant
and Clifford frames. Inserting one more matter fermion imposes residue
equations on \(B\). The residues form a maximal isotropic subbundle,
and the common kernel of their Clifford operators is the spinor line
bundle generated by \(G\). Thus \(B=fG\) locally. We determine the
even scalar \(f\) before projecting the external states to a physical
chirality.

\paragraph{Setup and assumptions.}
Let \(U\) be a connected marked good chart of doubled moduli near the
physical diagonal, with genus \(g\geq1\) and both spin structures fixed.
The only vertices are \(2r\geq2\) labelled Ramond--Ramond ground states
in picture \((-\tfrac12,-\tfrac12)\), ordered by their labels on each
sheet. On each reduced curve \(C\) with Ramond divisor \(D\), the spin
line bundle \(L\) satisfies \(L^2=K_C(D)\) and \(H^1(C,L)=0\).

Take a flat noncompact ten-dimensional target and set all external
momenta to zero. Integrate the common loop momentum on the Euclidean
(or Wick-rotated) contour, initially where \({\rm Re}(-i\Delta_0)>0\).
Here \(\Delta_0=\Omega_L-\Omega_R\), with right periods conjugated on
the physical diagonal. Away from the diagonal, require both sets of
coefficients to admit holomorphic continuation from it on the same
marked domain.

Define \(B\) by the unnormalized free-field Schiffer prescription,
using the reduced single-valued scalar Gaussian, the fixed-spin
fermion blocks and their Ramond OPE, and the canonical ghost domains
and Faddeev--Popov insertions of Section~\ref{sec:chiral-moving}.
The left and right source disks have mutually disjoint supports above
the reduced diagonal. Lift the even coordinates \(m\) by holding the
split exterior curve fixed while regluing the disks with independent
left and right odd parameters \(\zeta,\eta\). For variations of the
reduced pointed spin curves, assume the ordinary unnormalized
stress-tensor Ward identity.

Use common period, oriented residue and Kodaira--Spencer frames with
a unit reduced test coefficient in the unprojected fixed-spin block.
Choose a point \(s_0\in U_{\rm red}\) and a reference polarization
\(*\) of that block with nonzero reduced coefficient at \(s_0\).
In Theorem~\ref{thm:paired-scalar}, \(G\) denotes the measure of
\cite{I} expressed in the ordered Clifford frame via
\eqref{eq:right-charge-conversion}.

\begin{theorem}[Calibrated equality of the paired Ramond tensors]\label{thm:paired-scalar}
Calibrating one reduced amplitude gives the equality
\[
 \boxed{\displaystyle
 \frac{B_{\mathbf u}}{B_*(s_0)}=\frac{G_{\mathbf u}}{G_*(s_0)}}
\]
throughout \(U\), for every external polarization \(\mathbf u\) and to
every order in the left and right odd moduli. The same nonzero constant
\(C_{g,r}^{LR}=B_*(s_0)/G_*(s_0)\) relates the two tensors before
and after each fixed external GSO projection.
\end{theorem}

\paragraph{Choice of reference amplitude.}
Both sides of the displayed equality are sections of the common
coefficient line bundle tensored with the dual of its fiber at \(s_0\).
Only the reference amplitude is inverted, so the equality also applies
when the coefficient of \(\mathbf u\) vanishes at \(s_0\).

On the reduction each target plane contributes \(r\) right residue
vectors, so the total right charge is \(5r\). A uniform GSO projection
on the right gives all \(2r\) Ramond slots the same exterior parity.
Their total degree is therefore even. For odd \(r\) the entire reduced
projection vanishes, although the transverse unprojected coefficient
used in the theorem is a unit. Once \(B=C_{g,r}^{LR}G\) with
\(C_{g,r}^{LR}\) constant has been proved, a projected Taylor
coefficient can also fix the scale. In fixed coordinates and common
frames, let \(\lambda\) extract one such coefficient in a fixed external
state at \(s_0\). If \(\lambda(G)\ne0\), then
\(C_{g,r}^{LR}=\lambda(B)/\lambda(G)\), a ratio of ordinary numbers.
For two Ramond points the coefficient of \(\xi_L\xi_R\) in
\eqref{eq:elliptic-complete} provides an example when
\(J_L\cdot J_R\ne0\). Agreement in two independently prescribed
absolute normalizations requires evaluating their conversion.

In the puncture frames of \cite{I}, the conversion from the published
charge phase to the single-mode Clifford phase is \(1\) for even right
charge and \(-i\) for odd right charge, up to one balanced normalization,
as in \eqref{eq:right-charge-conversion}.

A distribution supported where the two source points coincide
pairs to zero against the disjoint left and right profiles of the
theorem. Its value for a gauge with conjugate supports requires a
separate contact or change-of-slice calculation.

The residue Ward identities give \(B=fG\), so one transverse Ramond
state with nonzero reduced coefficient determines \(f\).
Section~\ref{sec:paired-scalar} compares that coefficient in common
antighost frames. After division by the respective reduced values,
the chiral coefficients agree, and the loop integral gives the same
factor as geometric period matching. Thus in the chosen Schiffer lift
\(f(m,\zeta,\eta)=f(m,0,0)=f_{\rm red}(m)\).

Under the coordinate change \(m'=m+v\zeta_1\zeta_2\), this pullback
reads \(f_{\rm red}(m')-v\zeta_1\zeta_2\,\partial_m f_{\rm red}(m')\).
The ordinary unnormalized stress-tensor Ward identity makes
\(f_{\rm red}\) constant on the chart. Hence wherever the unprojected
coefficient \(G_\nu\) is invertible, we have the intrinsic equality
\begin{equation}\label{eq:scalar-variation}
       \Xi=d\log(B_\nu/G_\nu)=f^{-1}df=0 .
\end{equation}

The three-point coupling in Section~\ref{sec:tree} fixes the physical
Clifford normalization. Section~\ref{sec:line} identifies the common
spinor line bundle, and Section~\ref{sec:endpoints} constructs the
two matching determinants. The genus-two calculation in
Section~\ref{sec:projected-test} checks the scalar comparison directly
in a projected component whose reduction vanishes. After the first
mixed normalization this top coefficient tests precisely one linear
combination of the possible scalar corrections of bidegree \((2,2)\).
The neutral chiral tests exhaust the even odd-parameter degrees for
two Ramond points in genera two and three. In genus four the seven
odd parameters already admit a degree-six term; the proof in general
genus uses the framed determinant identity.
Using the local matter OPE and the period and residue maps,
Proposition~\ref{prop:separated-ns-currents} reconstructs from the
unprojected Ramond tensor the block with any finite number of separated
zero-momentum NS matter currents on either sheet. The reconstruction
is linear in the Ramond tensor, so the comparison constant
\(C_{g,r}^{LR}\) of Theorem~\ref{thm:paired-scalar} is independent
of the number of insertions.
Section~\ref{sec:questions} discusses descent across gauges, absolute
normalization and extensions to other vertices. We work at fixed spin.
On each sheet the roots of \(K_C(D)\) form a torsor under
\(\operatorname{Jac}(C)[2]\). Moving one Ramond puncture once around
a cycle translates the root by the corresponding half-period. These
translations act transitively on the \(2^{2g}\) roots
\cite[p.~19]{ClosedSFT}. Continuation thus relates the chiral blocks
in their transported determinant and external-state frames.
We suppress the target translation volume and the momentum delta
function and use \(\kappa=\alpha'/2\) for the momentum exponents.

\subsection{Worldsheet conventions for geometers}\label{sec:guide}
The worldsheet is the surface swept out by the string. A state at a
marked point prescribes a local field to insert there. The expectation
of a product of such fields is a \emph{correlator}, multilinear in the
states. A \emph{chiral block} is such a functional for one
holomorphic sector, before integration over moduli. The closed
string pairs a left block with a right block.
As the coordinates at the markings and the curve itself vary, the
result takes values in the fibers of coefficient line bundles.

\paragraph{Fields, vectors and spinors.}
In the Ramond--Neveu--Schwarz (RNS) description, write \(V\) for
complexified ten-dimensional spacetime.
The ten scalar fields \(X^\mu\), \(\mu=0,\ldots,9\), are the
components of the map from the worldsheet to spacetime. They occur
below through their derivatives \(\partial X^\mu\) and the momentum
exponentials \(e^{ik\cdot X}\). The fields \(\psi^\mu\) are their
anticommuting partners. A dot contracts target indices with the
metric \(\eta_{\mu\nu}\), whose inverse is \(\eta^{\mu\nu}\).
For example \(e\) is a fixed vector specifying a polarization, and
\(e\cdot\psi=\sum_\mu e_\mu\psi^\mu\) is the field it selects.

In a cylinder coordinate around a marking, a worldsheet fermion is
antiperiodic in the Neveu--Schwarz (NS) sector and periodic in the
Ramond (R) sector. In the latter it has a constant Fourier mode
\(\psi_0(e)\). At a Ramond divisor \(D\) the half-differentials
may have half-poles, encoded by the spin line bundle \(L\) with
\(L^2=K_C(D)\). The zero modes act on the ground states by the Clifford
algebra. For target vectors \(e,f\) the normalization is
\(\psi_0(e)=\Gamma(e)/\sqrt2\) and
\(\Gamma(e)\Gamma(f)+\Gamma(f)\Gamma(e)=2(e\cdot f)\,\mathrm{id}\).
The matrices \(\Gamma^\mu\) are the components of this action.
To realize it, choose a maximal isotropic splitting
\(V=U\oplus U^\vee\). A vector \(e=a+\alpha\), with \(a\in U\) and
\(\alpha\in U^\vee\), acts on \(S=\bigwedge^\bullet U\) by
\(\Gamma(e)=\sqrt2(a\wedge{}+\iota_\alpha)\). The \emph{spin field}
\(S_u(z)\) creates the Ramond state labelled by the spinor \(u\in S\)
at \(z\) and depends linearly on \(u\).
The even and odd exterior powers give the two 16-dimensional
half-spin modules \(S^\pm\). In the canonical Ramond picture the
external GSO (Gliozzi--Scherk--Olive) projection selects one of
these exterior parities at each slot. This choice is the spacetime
chirality. An R--R state carries a spinor index on each sheet.

\paragraph{Bosonization and the operator product.}
A primary field of weight \(h\) changes coordinates as a local
coefficient of \((dz)^h\). The fermion has weight \(1/2\).
\emph{Bosonization} represents a pair of real fermions, in a
complex basis \(\psi_a^\pm\), by the exponentials \(e^{\pm iH_a}\)
of one auxiliary free scalar. There are five such planes.
The normalization \(H_a(z)H_b(w)\sim-\delta_{ab}\log(z-w)\)
gives the two-point function of \(e^{iqH_a(z)}\) and
\(e^{-iqH_a(w)}\) proportional to \((z-w)^{-q^2}\).
For two fields of weight \(h\) this power is \(-2h\), so the
contribution of plane \(a\) is \(h=q_a^2/2\). A spin field in a
weight basis is represented, up to phase factors, by
\(\prod_{a=1}^5 e^{iq_a H_a}\) with \(q_a=\pm\tfrac12\).
Its five contributions of \(1/8\) give conformal weight \(5/8\).
Invariance under rotations in each plane requires
the sum of its charges over all insertions to vanish (Cartan charge
neutrality). The scalar exponentials for different planes commute.
To reproduce fermion statistics one attaches charge-dependent phases
called \emph{cocycles}. In the ordered exterior basis, for instance,
inserting the generator of plane \(a\) gives a minus sign for each
occupied earlier plane.

An \emph{operator product expansion} (OPE) describes the collision
of two insertions inside any correlator. The leading term here is
\[
 (e\cdot\psi)(z)\,S_u(w)\ \sim\
       \frac{S_{\Gamma(e)u}(w)}{\sqrt2\,(z-w)^{1/2}} .
\]
Choose a branch of the square root and keep every other insertion
away from \(w\). Multiplying the correlator by \((z-w)^{1/2}\) and
taking \(z\to w\) replaces the two insertions by the single spin
field \(S_{\Gamma(e)u}(w)/\sqrt2\). The exponent is the output weight
minus the two input weights, \(5/8-1/2-5/8=-1/2\). The coefficient
is the zero-mode action above \cite[(2.1)--(2.4)]{HS}.

\paragraph{Ghosts and the tangent to moduli.}
Coordinate changes describe equivalent worldsheets. Fixing coordinates
introduces auxiliary fields, the \emph{ghosts}, whose integral supplies
the Jacobian for this quotient. Even changes have an anticommuting
ghost \(c\) and conjugate antighost \(b\). Odd superconformal changes
have a commuting ghost \(\gamma\) and antighost \(\beta\).
The \emph{canonical ghost domains} specify the allowed behavior of
these fields at the markings. At a Ramond vertex in picture \(-1/2\),
\(c\) vanishes and \(b\) may have a simple pole. A local frame
\((dz/z)^{1/2}\) for \(L\) at \(z=0\) accounts for the half-order
zero of \(\gamma\) and the allowed half-order pole of \(\beta\).
The holomorphic \emph{zero modes} are the kernels of \(\bar\partial\)
on these domains. For a split curve \(C\) with only Ramond markings
at \(D\), the table lists these spaces, with \(K=K_C\) \cite{WSRS,WittenII}.
\begin{center}
\begin{tabular}{@{}llcll@{}}
\toprule
Field & Statistics & Weight & Holomorphic zero modes & Geometric role\\
\midrule
\(c\)      & Anticommuting & \(-1\)   & \(H^0(C,T_C(-D))\) & Even infinitesimal automorphisms\\
\(b\)      & Anticommuting & \(2\)    & \(H^0(C,K^2(D))\)  & Dual to even deformations\\
\(\gamma\) & Commuting     & \(-1/2\) & \(H^0(C,L^{-1})\)  & Odd infinitesimal automorphisms\\
\(\beta\)  & Commuting     & \(3/2\)  & \(H^0(C,K L)\)     & Dual to odd deformations\\
\bottomrule
\end{tabular}
\end{center}
For instance, the simple poles allowed in \(K^2(D)\) detect motion
of the Ramond points. Differentiating the family along a local basis
of even and odd tangent vectors on moduli gives a basis of first-order
deformation classes, the \emph{Kodaira--Spencer frame}. We evaluate
both measures on this frame. On the split curve the
even and odd classes lie in \(H^1(C,T_C(-D))\) and \(H^1(C,L^{-1})\),
respectively. Write \(\mu_i,\chi_\alpha\) for their representatives.
The \emph{Faddeev--Popov insertions} supply the zero-mode part of the
gauge-fixing Jacobian. Each even direction contributes its Serre pairing
with \(b\), and each odd direction a delta function of its pairing
with \(\beta\), giving
\[
     \prod_i\langle\mu_i,b\rangle\;
     \prod_\alpha\delta\bigl(\langle\chi_\alpha,\beta\rangle\bigr).
\]
The linear pairings in this formula are the antighost \emph{rows}. In
bases \(b_j,\beta_\lambda\) of zero modes, let \(t_\lambda\) be the
commuting coefficients of the \(\beta\) zero modes. The \(\alpha\)-th
delta function sets \(\langle\chi_\alpha,\beta\rangle=0\), a linear
equation in the \(t_\lambda\) with coefficients
\(\langle\chi_\alpha,\beta_\lambda\rangle\). Integrating over them gives
\(\det(\langle\chi_\alpha,\beta_\lambda\rangle)^{-1}\).
Integration over the anticommuting \(b\) coefficients extracts their
top exterior coefficient, \(\det(\langle\mu_i,b_j\rangle)\).
Thus changing the even tangent frame by \(A\) and the odd frame by
\(D_0\) multiplies the value by \(\det A/\det D_0\). For a general
change of superframe the multiplier is its Berezinian. If the value
on a coordinate tangent frame is \(F\), the measure in the dual
frame is \(F[dm^1\cdots dm^m\mid d\zeta^1\cdots d\zeta^n]\).
The dual frame transforms inversely. This makes the measure a section
of the Berezinian of the cotangent bundle, with the other coefficient
line bundles understood. Lemma~\ref{lem:augmented} gives the change
of rows away from the split curve.

\paragraph{Schiffer variations.}
A Schiffer variation changes the superconformal map \(g\) gluing a
coordinate disk to a fixed exterior. On the overlap annulus the
vector field \((\delta g)\circ g^{-1}\) represents the
Kodaira--Spencer class. The Ward identities differentiate the block
by pairing this vector field with the stress tensor for an even
variation or the supercurrent for an odd one.
In the \emph{free-field Schiffer prescription} we evaluate these
current insertions using the two-point kernels of the free matter
and ghost fields and the prescribed Ramond operator products. The
unnormalized block retains its determinant factors
(Section~\ref{sec:chiral-moving}).

\paragraph{Pictures, pairings and physical states.}
The \emph{picture} specifies which Laurent modes of the commuting
\(\beta,\gamma\) system annihilate its vacuum at a puncture.
For example, the conjugate Ramond zero modes act like a derivative
and a coordinate. The mode \(\beta_0\) kills the picture \(-1/2\)
vacuum, and \(\gamma_0\) kills its picture \(-3/2\)
dual. Bosonizing \(\beta,\gamma\) introduces a scalar \(\phi\) and
an auxiliary pair of anticommuting fields. The factor \(e^{p\phi}\)
creates the picture-\(p\) vacuum. For instance \(e^{-\phi(z)}\)
represents the local insertion \(\delta(\gamma(z))\) at an NS point.
The stress tensor of \(\phi\),
which generates coordinate changes, is
\(T_\phi=-\tfrac12:(\partial\phi)^2:-\partial^2\phi\).
The colons omit contractions at the same point. Using~\(\phi(z)\phi(w)
\sim-\log(z-w)\), the two terms contribute
\(-p^2/2\) and \(-p\) to the coefficient of
\(e^{p\phi(w)}/(z-w)^2\) in \(T_\phi(z)e^{p\phi(w)}\).
This coefficient is the conformal weight, hence \(h=-p(p+2)/2\).
In the canonical pictures the
unintegrated massless vertices on one sheet are
\[
     c\,e^{-\phi/2}S_u\,e^{ik\cdot X}\quad(\mathrm{R}),
     \qquad
     c\,e^{-\phi}(e\cdot\psi)\,e^{ik\cdot X}\quad(\mathrm{NS}).
\]
For \(k^2=0\) the momentum exponential has weight zero. The remaining
weights add to \(-1+3/8+5/8=0\) and \(-1+1/2+1/2=0\), respectively.
The required total picture on a genus-\(g\) sheet is \(2g-2\),
including any picture-changing insertions, which raise the picture
by one. In Section~\ref{sec:ns} the odd integral at the moving NS
point gives its picture-zero representative \cite{WittenII,ClosedSFT}.

The sphere BPZ (Belavin--Polyakov--Zamolodchikov) pairing uses the
coordinates \(z,1/z\) at zero and infinity and complementary Ramond
pictures \(-1/2,-3/2\). In finite coordinates the two-point function
factors as \(G_{\rm gh}(z,w)(z-w)^{-5/4}B(u,v)\), where \(G_{\rm gh}\)
is the ghost correlator with its zero modes saturated. Dividing out
the ghost factor and this coordinate power leaves the invariant pairing
\(B:S^+\otimes S^-\to\CC\), the identity matrix in dual bases.
At three points the \(c\)-ghost factor is the
Vandermonde determinant of the infinitesimal projectivities of
\(\PP^1\) evaluated at the markings (Section~\ref{sec:three-point}).

The BRST operator \(Q\) (Becchi--Rouet--Stora--Tyutin) imposes the
coordinate and supersymmetry constraints by cohomology. At fixed
momentum \(k\) and picture \(p\), let \(\mathcal H_p^j(k)\) consist of
the states of ghost number \(j\) obtained by acting with matter and
ghost creation modes on the chosen vacua. This grading increases by
one for \(c,\gamma\) and decreases by one for \(b,\beta\). We use the
original \(\beta,\gamma\) state space. In bosonized variables this
means omitting the extra constant mode of the auxiliary weight-zero
fermion (the \emph{small Hilbert space}). The chiral complex includes
\[
 \mathcal H_p^0(k)\ \xrightarrow{\ Q\ }\ \mathcal H_p^1(k)\
       \xrightarrow{\ Q\ }\ \mathcal H_p^2(k),\qquad Q^2=0 .
\]
An on-shell unintegrated chiral vertex represents a ghost-number-one
class. Its representative \(\mathcal V\) satisfies \(Q\mathcal V=0\),
and adding \(Q\Lambda\) gives the same state. The displayed vertices
give representatives for transverse vectors \(k\cdot e=0\) and
spinors satisfying \(\Gamma(k)u=0\). In a family the form on moduli
uses these representatives together with the antighost rows. When
a moving row meets a field insertion, their singular contraction
can contribute a local \emph{contact term}. Equation~\eqref{eq:contact-D}
computes one such finite contribution.

\paragraph{Four-point tensors and momentum factors.}
For four spinors of the same chirality, a pair of spinors defines a
vector \(J_{ij}^\mu=B(u_i,\Gamma^\mu u_j)\). Pairing two such vectors
gives \(T_{ij|kl}=J_{ij}\cdot J_{kl}\). The ten-dimensional chiral
\emph{Fierz identity} is the linear relation
\(T_{12|34}+T_{23|14}+T_{13|24}=0\) among the three ways to pair the
four spinors. In Theorem~\ref{four} these three tensors, with a common
normalization, are the residues of a single differential at the three
boundary points of \(\overline{M}_{0,4}\simeq\PP^1\). Their sum vanishes
by the residue theorem.

Contracting the momentum exponentials in the vertices gives the
sphere \emph{Koba--Nielsen factor}
\(\KN=\prod_{i<j}(z_i-z_j)^{\kappa k_i\cdot k_j}\). Each power
comes from the chiral contraction
\(-\kappa\eta^{\mu\nu}\log(z_i-z_j)\) of two \(X\) fields.
Taking \(z_i\) once around
\(z_j\) multiplies a branch by \(e^{2\pi i\kappa k_i\cdot k_j}\).
These branches span the rank-one momentum local system.
Replacing a massless vector polarization by its momentum is a
longitudinal, or pure gauge, insertion. In Proposition~\ref{mixed}
the resulting differential is a constant multiple of \(d\KN\).
In the frame \(\KN\) this is a twisted-exact form, since
\(d(\KN f)=\KN\nabla f\) with \(\nabla=d+d\log\KN\wedge\).
Its periods on closed twisted cycles therefore vanish.
Appendix~\ref{app:beta} evaluates the complex beta integral over the
cross-ratio using Schwinger parameters (Laplace integrals for inverse
powers). Local Mellin integrals at collisions give the continuation
to resonant momenta, where a boundary monodromy becomes trivial.

\paragraph{Acknowledgments}
I am very grateful to Mauricio Corr\^ea for suggesting
a significant strengthening of the result in section \ref{sec:ns}.
I am also grateful to Sergio Cacciatori, Sam Grushevsky, and
Sasha Voronov for sharing an advance copy of their preprint
on tree-level Ramond amplitudes~\cite{CGV}.
Their geometric construction of polarized Ramond insertions on the
sphere gives explicitly the evaluation determinant that governs the
dependence on the external spinors in Section~\ref{sec:many-sphere}.
Their global coordinates also allow them to follow the measure beyond
the reduced locus, as their formulas for the Kodaira--Spencer
Berezinian with eight and ten Ramond punctures illustrate.

The research presented here was partially supported by NSF grant DMS–2401422: Geometry and Strings, 
and by NSF grant DMS–2244978, FRG: New Birational Invariants. 
Part of this work was done while the author was in residence at the Simons Laufer Math Sci Inst in Berkeley. 
That part of the work was supported also by NSF grant DMS-2424139.

This work benefited from extensive discussions with ChatGPT.

\section{Sphere normalization and the four-Ramond differential}\label{sec:tree}
\subsection{The mixed three-point coupling}\label{sec:three-point}

Work first with one chiral sector of the flat ten-dimensional RNS
string, complexifying momenta. Put Ramond ground states $u_1,u_2$ at
$z_1,z_2$ in picture $-1/2$ and an NS vector $e$ at $z_3$ in picture
$-1$. The sphere has supermoduli dimension $(0|0)$ and total picture
$-2$. Write $z_{ij}=z_i-z_j$ and use $\{\Gamma^\mu,\Gamma^\nu\}
=2\eta^{\mu\nu}$. Let $B$ be the invariant pairing between the two
opposite half-spin representations. The external Ramond spinors have
the same chirality within this chiral sector. In compatible OPE and
spin-field conventions the matter correlator is
\[
 \langle S_{u_1}(z_1)S_{u_2}(z_2)\,e\!\cdot\!\psi(z_3)\rangle
 =\frac{B(u_1,\Gamma(e)u_2)}
 {\sqrt{2}\,z_{12}^{3/4}z_{13}^{1/2}z_{23}^{1/2}} .
\]
The powers follow from weights $(5/8,5/8,1/2)$, and the coefficient
from the fermion--spin-field OPE in \cite[(2.1)--(2.4)]{HS}.
The superghost block contributes
$z_{12}^{-1/4}z_{13}^{-1/2}z_{23}^{-1/2}$, and the three $c$ ghosts
give $z_{12}z_{13}z_{23}$. All position dependence cancels.
For conserved massless three-point momenta all $k_i\cdot k_j$ vanish,
so the exponential vertices contribute no Koba--Nielsen factor beyond
momentum conservation. For $e=k_3$, the result vanishes by
$k_3=-k_1-k_2$, the Dirac equations and invariance of the spin pairing.
For closed strings take a left and a right copy and extend multilinearly
to R--R bispinor polarizations and NS--NS tensor polarizations.

The geometric construction of \cite{I} gives an independent way to locate this tensor. Here
$L^2=K_{\PP^1}(z_1+z_2)\simeq\cO$ and $L\simeq\cO$.
The chiral evaluation determinant has total exterior degree five.
It pairs degrees $j$ and $5-j$. In fixed Ramond frames this is, on
each nonzero pair of opposite half-spin sectors, a multiple of $B$ by
spin invariance and Schur's lemma. Nonvanishing follows by taking
complementary coordinate quotients in the evaluation of the constant
sections. For two equal chiralities its projection is zero. Choosing a basis in the fiber of the NS insertion line bundle
at this three-pointed sphere preserves this zero.
Insertion of $\Gamma(e)$ in one external spin slot before evaluating
the opposite-chirality pairing gives precisely the physical invariant
tensor above, up to the chiral normalization. Equivariance also fixes
this tensor up to scale: $S^+\otimes S^+=\mathbf{10}\oplus
\mathbf{120}\oplus\mathbf{126}$, with the analogous decomposition
for $S^-$. Throughout the present work we take $B$ in the standard BPZ
two-point frame and use the physical OPE normalization
$\psi_0(e)=\Gamma(e)/\sqrt 2$. Thus the chiral sphere coupling is
$B(u_1,\Gamma(e)u_2)/\sqrt 2$ in the stated vertex conventions.
The geometric pairing comes from \cite{I}. The zero-mode coefficient comes from the Ramond--NS OPE. This identifies the required state
operation at three points. Section~\ref{sec:one-ns} constructs the
zero-momentum one-current operation over the smooth good locus. The
full BRST insertion also involves its ghosts and its prescription at
coincident insertions.

\subsection{The four-Ramond determinant}

Write $z_{ij}=z_i-z_j$, $P(z)=\prod_{i=1}^4(z-z_i)$ and
$\Delta=\prod_{i<j}z_{ij}$. All four points are finite for now.
The supermoduli space has dimension $(1|0)$. Its reduced spin stack is
a $\mu_2$-gerbe over $M_{0,4}$ since $L^2=K(D)$ and $L=\cO(1)$.
There are no NS insertion line bundles. Fix a volume of the target
polarization and write $s^2=dz/P(z)$ on the affine chart. In the
split curve convention of \cite{I},
\[
 \lambda=\operatorname{Ber} R\Gamma(\cO_X)
 = \det H^0(\cO_{\PP^1})\,(\det H^0(L))^{-1},
 \qquad e_z=(s\wedge zs)^{-1}.
\]
We use the constant $1$ in the first factor. The sign of $s$
does not affect $e_z$. The algebraic punctured super Mumford isomorphism
of \cite[Theorem B]{FKP} restricts to $\lambda^5\simeq K_{M_{0,4}}$.

\begin{proposition}\label{mum}
Let $\Omega$ be the contraction of $dz_1\wedge\cdots\wedge dz_4$
with the three vector fields on configuration space induced by
$\partial_z,z\partial_z,z^2\partial_z$, in this order.
The Mumford image of $e_z^5$ is $c\,\Delta\Omega$ for one nonzero
constant $c$.
\end{proposition}
\begin{proof}
For $w=(az+b)/(cz+d)$ put $d_0=ad-bc$ and
$J=\prod_i(cz_i+d)/d_0^2$. Then
\[
 s_w^2=\frac{\prod_i(cz_i+d)}{d_0^3}(cz+d)^2s_z^2,\qquad
 s_w\wedge ws_w=J\,s_z\wedge zs_z .
\]
We also have $\Delta_w=J^{-3}\Delta_z$ and $\Omega_w=J^{-2}\Omega_z$.
For the latter formula take the product of the four derivatives $dw_i/dz_i$;
changing the basis of infinitesimal projectivities has determinant one.
Thus the prescription $e_z^5\mapsto\Delta\Omega$ descends under changes
of coordinate, including to charts with a point at infinity.
Both $\Delta$ and $\Omega$ alternate under relabelling. Their product
is invariant, like $e_z^5$. The points are distinct and a projectivity
fixing three of them is trivial, so the resulting map is an algebraic
isomorphism on the open moduli space. The ratio to the functorial
Mumford isomorphism is an invariant algebraic unit on $M_{0,4}$.
Its divisor on $\overline M_{0,4}=\PP^1$ is supported at $0,1,\infty$.
The label permutations act transitively on these three points, so their
orders agree. Their sum is zero, hence all three orders vanish.
The ratio is constant. The argument also works if relabelling changes
an ordering convention by a constant sign. The central spin automorphism
acts trivially on the fibers of both line bundles, so the unit descends from the spin gerbe.
\end{proof}

\subsection{Spin components and channel residues}
Let $W=\CC^{10}$ with its quadratic form. For four external ground-state
weights choose in each of five complex directions a subset $S_a$ of
punctures with positive half-charge. Write $q_{ia}=\pm1/2$ for the
charges at $p_i$. The determinant vanishes unless $|S_a|=2$ for every
$a$: in each direction there are two evaluation columns. Equivalently,
the chiral matter block satisfies Cartan charge neutrality. For a neutral
component put $j_i=\#\{a:i\in S_a\}$. In residue frames
\[
 d_{ij}=(z_j-z_i)\big(P'(z_i)P'(z_j)\big)^{-1/2},\qquad
 D_{\boldsymbol S}=\pm\prod_{a=1}^5d_{S_a}.
\]
Here the square roots at individual points are fixed once; the sign orders
the determinant rows by puncture as in \cite{I}.

\paragraph{A genus-zero check in residue frames.}
Take $S_1=(1,2)$, $S_2=(1,3)$, $S_3=(1,4)$, $S_4=(1,2)$,
and $S_5=(3,4)$. The puncture degrees are $(4,2,2,2)$.
In each target direction evaluation on the indicated pair is an
isomorphism on $H^0(\PP^1,\cO(1))$, so this uniform even component
is nonzero for every configuration of four distinct points. Taking
the five complementary pairs gives a nonzero uniform odd component
of degrees $(1,3,3,3)$. The choices on the two chiral sides are
independent.

Order the source columns by target direction and then by the basis
$(1,z)$. Order the quotient rows by puncture and then by target
direction. The permutation from direction order to puncture order
has nine inversions for the five displayed pairs, giving
$D_{\boldsymbol S}=-\prod_a d_{S_a}$. Replacing only $S_4$ by
$(1,3)$ gives eight inversions and $D_{\boldsymbol S}=+\prod_a d_{S_a}$
for the new pairs. This second component has degrees $(4,1,3,2)$ in the
unprojected tensor. In both cases the ordered exterior product gives the
same sign as the evaluation determinant. Comparison with vertex-operator
cocycles also requires a choice of physical spin-field frames.

\smallskip
In each direction the
exponent of $z_{ij}$ is $q_{ia}q_{ja}-1/4$. Proposition~\ref{mum}
therefore gives, up to a position-independent component phase and a
common normalization,
\begin{equation}\label{component}
 \Omega\prod_{i<j} z_{ij}^{\,q_i\cdot q_j-1/4}.
\end{equation}
The free matter spin fields contribute $q_i\cdot q_j$ and the four
picture $-1/2$ superghosts contribute $-1/4$. Fixing three positions
changes $\Omega$ into the three-$c$-ghost Vandermonde times the differential
of the fourth position. This compares full differentials. In particular it
fixes the common function of the positions that a comparison of component
ratios would miss.

In either uniform chirality, let $h_{ij}$ be the Hamming distance between
the two sign vectors. The exponent is $1-h_{ij}/2$, and $h_{ij}=0,2,4$.
Each channel has at most a simple pole. A component of the residue in
the $ij$ channel can be nonzero only if $h_{ij}=4$, in which case
$q_i+q_j$ is a vector weight $\pm e_a$.

\begin{theorem}\label{four}
Fix one chirality at all four punctures in a chiral sector. Identify the
geometric and RNS half-spin modules equivariantly, respecting the
target Cartan. Their four-point ground-state differentials on $M_{0,4}$
are proportional by a single nonzero constant independent of positions
and polarizations. The comparison is made before multiplying by the
Koba--Nielsen factor. It applies independently on both sides of the
closed string.
\end{theorem}
\begin{proof}
For uniform even degrees the puncture sign factors of \cite{I} are
canonically trivial. For uniform odd degrees their product is
$\bigotimes_i\ell_i=\det E$ in puncture order, where
$E=\bigoplus_i\ell_i$. It has a flat trivialization up to an overall
constant: the maximal isotropic evaluation plane $K$ gives
$0\to K\to E\to K^\vee\to0$. Wedge a basis of $K$ with lifts of the
dual basis. The result is independent of basis and lifts and has constant
nonzero quadratic norm. In either case the tensor can thus be treated as
a meromorphic one-form with values in a fixed space of multilinear
invariants. The chiral geometric tensor is separately spin invariant by
the reduced evaluation theorem of \cite{I}; the chiral RNS tensor is
invariant by covariance of the free-fermion OPE. In a common spin
module their apparent component phases cannot be assigned independently.

For example, group the legs as $12|34$. For a fixed half-spin module $S$,
the summands of $S\otimes S$ are $W$, $\bigwedge^3 W$, and one
half of $\bigwedge^5 W$, each with multiplicity one. The last summand
is dual to the other half of $\bigwedge^5W$, which does not occur here.
Thus the only invariant bilinear channels are the vector and the
three-form. A nonzero three-form channel pairs its weight
$e_1+e_2+e_3$ nontrivially with its negative. Such a weight can be made
from two spin weights only at Hamming distance two; this follows by
adding their five half-integral coordinates. In that entire weight
space the residue vanishes by \eqref{component}. The vector channel
has no such weight and cannot cancel the three-form contribution.
Consequently the $12|34$ residue is a multiple of
\[
 T_{12|34}=B(u_1,\Gamma^\mu u_2)\,B(u_3,\Gamma_\mu u_4)
\]
with inverse vector metric understood. Complementing all weights in an exterior-dual convention preserves
both neutrality and Hamming distance. The same argument applies to the
other channels and to either tensor. The RNS statement also follows
directly from the OPE in \cite[(2.4b)]{HS}.

All three channel residues are nonzero. For the even-chirality sector choose the five positive subsets
\[
 (S_1,S_2,S_3,S_4,S_5)=(13,13,14,13,34).
\]
These subsets give degrees $(4,0,4,2)$ and $h_{12}=4$, so
\eqref{component} has a nonzero simple-pole coefficient.
Complementing all five subsets gives the odd-chirality example.
Relabel to obtain the other poles. At least two channel tensors are
linearly independent: for the displayed configuration $h_{13}=2$,
so the $13|24$ vector coupling is zero, whereas the $12|34$ residue
is nonzero. Permuting legs gives the converse. The three channel tensors
span at most a two-dimensional space by the decomposition above.
Their relation is therefore unique up to scale. By the residue theorem
each of our tensor-valued differentials furnishes such a relation, so
their three residues agree up to a common nonzero constant. After that
rescaling the difference is a holomorphic one-form on $\PP^1$, hence
zero.
\end{proof}

In the conventional gamma-matrix normalization the three symmetric vector
contractions satisfy $T_{12|34}+T_{23|14}+T_{13|24}=0$, the ten-dimensional
chiral Fierz identity. It also follows here by permuting the legs in
their unique relation: the permutations act by permuting the three
contractions, and the only invariant line in the permutation representation
on three letters is spanned by $(1,1,1)$. (The permutation action factors
through $S_3$, whose standard two-dimensional representation is
irreducible.) With $(z_1,z_2,z_3,z_4)=(0,x,1,\infty)$ the answer is
therefore a common constant times
\[
 T_{12|34}\frac{dx}{x}+T_{23|14}\frac{dx}{x-1}.
\]
The theorem fixes relative signs in equivariantly identified spin modules.
Transcribing that invariant answer into a preassigned table of bosonized
vertex cocycles still requires specifying the basis of each module.

\subsection{Twisted periods and the closed integral}\label{sec:twisted-periods}
Put $a=\kappa k_1\cdot k_2$, $b=\kappa k_2\cdot k_3$ and
$\KN=x^a(1-x)^b$ for conserved massless momenta. Set
$\omega_0=\KN\,dx/[x(1-x)]$. Since
$d\KN=(a-(a+b)x)\omega_0$, the chiral class for generic $a,b$ is
\[
 [\omega_L]=\frac{bT_{12|34}^L-aT_{23|14}^L}{a+b}\,[\omega_0].
\]
In particular the ordered interval period of $\omega_0$ is
$\mathrm B(a,b)$. The independent right chiral sector gives the
analogous class. With the plane area measure $d^2x$, the master
closed integral is the complex beta integral
\[
 I_0(a,b)=\pi\,\frac{\Gamma(a)\Gamma(b)\Gamma(1-a-b)}
 {\Gamma(1-a)\Gamma(1-b)\Gamma(a+b)} .
\]

Appendix~\ref{app:beta} evaluates this integral and its first moments.
With both chiral classes expressed in the master basis, the integrated
closed kinematic tensor is

\[
 I_0(a,b)\prod_{\sigma=L,R}
 \frac{bT_{12|34}^\sigma-aT_{23|14}^\sigma}{a+b}
\]
up to the common sphere and vertex normalizations. These formulas use
the same continued invariants in both sectors. Contract the two pairs of
spin indices of each R--R vertex with its on-shell bispinor wavefunction.
This gives the usual product of two chiral kinematic factors
\cite[Sec.~4]{BG}. Resonant momenta are taken by meromorphic continuation.

\section{The spinor line bundle determined by Ramond residues}\label{sec:line}

On a fixed split curve in the good locus the allowed residues of a single
fermion form a maximal isotropic subspace. Isotropy says which Clifford
operators annihilate a correlator. By maximality their common kernel is
a line in the spin module at that curve. As the curve varies, these kernels form the
spinor line bundle.
On a paired surface the ordinary periods must first be matched to
obtain the corresponding residue plane.

\subsection{The split polarized operator}

Let $C$ be a compact smooth curve of genus $g\geq1$ with ordered
$D=\sum_{i=1}^{2r}p_i$, $r>0$, and $L^2=K_C(D)$. Use
one complex fermion, with conjugate fields $\psi^+,\psi^-$ in the
charge convention $\psi^\pm=e^{\pm iH}$. Work at zero odd moduli
and insert only Ramond matter ground states. A positive subset $S$
has charge $q_i=+1/2$ on $S$ and $-1/2$ off $S$.
Write $D_S=\sum_{i\in S}p_i$. Neutrality is $|S|=r$.

The OPE of $\psi^+$ with the spin field at $p_i$ has leading allowed
power $t^{q_i}$ in a local parameter $t$. In the frame $(dt/t)^{1/2}$
of $L$, a positive spin insertion therefore imposes one zero on $\psi^+$;
a negative insertion permits a nonzero constant. The analogous rule for
$\psi^-$ reverses the subsets. With the monodromy of $L$ fixed,
the two line bundles are consequently
\begin{equation}\label{pair}
 M_S=L(-D_S),\qquad L(-D_{S^c})=K_C M_S^{-1}.
\end{equation}
The kinetic operator for the first-order fermionic Gaussian is
$\bar\partial_{M_S}$, with its dual field in the second bundle of
\eqref{pair}. For neutral $S$, $\deg M_S=g-1$. Its determinant section
is the pullback of the theta section on $\operatorname{Pic}^{g-1} C$
in determinant-of-cohomology conventions. On $H^1(L)=0$ the evaluation
sequence gives the presentation
\[
 R\Gamma(M_S)\simeq
 [\,H^0(L)\longrightarrow\bigoplus_{i\in S}L_{p_i}\,].
\]
Its determinant section is precisely the minor $d_S$ of \cite{I}.
To turn it into a numerical vertex correlator one chooses bases in the
puncture fibers and a local frame for the conformal block line bundle.

For any $L$ the vanishing criterion is $h^0(M_S)>0$, by the theta
divisor theorem. If $H^1(L)\ne0$, Serre duality gives a section of
$L(-D)$ and thus one of every $M_S$. This explains the simultaneous
vanishing of all neutral unnormalized matter blocks on the bad reduced
locus. This assertion concerns their values there.

\subsection{The unsquared matter tensor on the reduced good locus}
\label{sec:unsquared}
We now use the free-fermion Ward identity with a single additional
fermion. This fixes relative phases intrinsically. Work chirally,
before GSO projection, at a smooth pointed spin curve $(C,D,L)$ on
the good locus. There are no further matter insertions. Use orthonormal
Ramond frames, order the markings, and identify the full Dirac
ground-state modules by the fermion zero modes
$\psi_0(v)=\Gamma(v)/\sqrt2$ for target vectors $v$ in the
ten-dimensional complex quadratic space $T$. In the ordered graded
tensor product the action at marking $i$ includes fermion parity on
each preceding factor. This is a fixed cocycle prescription for the
local modes. It is essential to use the full modules here: an individual
odd mode interchanges the two chiralities. Use the dual actions when
writing a correlator as a multilinear functional. An identification of
irreducible full Clifford modules intertwining all the indicated modes
is unique up to one scalar per factor, hence up to one scalar on the
tensor product.

\begin{theorem}\label{thm:unsquared}
In these conventions, on the reduced good locus the chiral geometric
Ramond ground-state tensor and the unnormalized physical chiral matter
tensor locally generate the same spinor line bundle, before taking any
powers of their components.
Consequently a nonzero GSO projection on either side gives proportional
projected tensors with the same factor.
\end{theorem}
\begin{proof}
Put $E=\bigoplus_i L_{p_i}$ and $K=\mathrm{ev}_D H^0(C,L)\subset E$.
For $s,s'\in H^0(L)$, the sum of residues of $ss'$ gives isotropy of
$K$ for the residue form. The good-locus hypothesis gives $\dim K=r$,
so $K^\perp=K$ in the $2r$-dimensional $E$.

For any tuple of ground states, insert one more chiral matter fermion
$\psi(v,z)$ in the physical block. As a function of $z$ it is a
half-differential with the spin monodromy specified by $L$ and the
Ramond square-root singularities at $D$. This is the fermion on the
fixed spin curve; equivalently, in the spin-field description the
OPE has powers $t_i^{-1/2},t_i^{1/2},\ldots$ at a ground-state
insertion \cite{HS}. Its continuation uses the same spin structure
and Ramond frames as the ground states. Multiplication by a test
section $s\in H^0(L)$ therefore gives a single-valued meromorphic
one-form in $K_C(D)$ with coefficients in the fiber of the conformal
block line bundle at the fixed pointed spin curve. In a coordinate $t_i$ write
$s=(s_i+O(t_i))(dt_i/t_i)^{1/2}$. The coefficient of $dt_i/t_i$
is $s_i$ times the block with $\psi_0(v)$ applied to the $i$th
state, with the graded ordering sign. Higher terms of the local
expansion have zero residue. Thus the physical functional $B$ obeys
\[
                 B\circ\sum_i s_i\psi^{(i)}_0(v)=0
                 \qquad(s\in H^0(L),\ v\in T)
\]
by the residue theorem. In the coefficient module these equations
say precisely that $K\otimes T$ annihilates $B$.

This isotropic space has dimension $10r$, half the dimension of
$E\otimes T$. At this fixed curve its common Clifford kernel in the irreducible spin
module is a line. To see this, choose an isotropic complement and use the
exterior-algebra realization, in which annihilation by all
contractions characterizes the degree-zero line. To identify the
geometric generator in the polarization of \cite{I}, write
$T=W\oplus W^\vee$. In $\bigwedge(E\otimes W)$ the chiral
Pl\"ucker vector spans $\det(K\otimes W)$. Exterior multiplication
by $K\otimes W$ kills this vector; contraction by $K\otimes W^\vee$
kills it because $K=K^\perp$. The complementary-duality convention
gives the same statement in the dual coefficient module: it
interchanges wedge and contraction and replaces $K$ by $K^\perp$.
The geometric tensor thus spans precisely the kernel just found.

The physical tensor is nonzero on the good locus. Choose an invertible evaluation minor \(d_S\). Then \(M_S=L(-D_S)\)
is acyclic by \eqref{pair} and its evaluation sequence. The
unnormalized complex-fermion determinant for this weight is nonzero.
Using the same subset in all five planes gives a nonzero weight of the
matter block; the change to vertex cocycles multiplies it by a unit.
In local frames of their coefficient line bundles the two generators
therefore differ by a single nowhere-zero factor. Projection onto chosen external
chiralities can now be applied to the equality.
\end{proof}
The factor can depend on the pointed spin curve. The theorem identifies
the projective matter tensors and their relative phases in common
Clifford frames. In a separately prescribed bosonized weight basis,
the change of frame must also be applied to the vertex cocycles;
assigning unit cocycles to all charge exponentials need not give the
components in the ordered Clifford frame \cite[Section~3.1]{LS}.
This argument fixes the relative phases of the reduced matter components.
The paired comparison in Theorem~\ref{thm:paired-scalar} also includes
the oscillator determinants, ghost insertions and harmonic modes.

Appendix~\ref{app:fay} gives two checks in theta and prime-form
coordinates: fourth powers for all neutral subsets and a four-point
elliptic ratio which detects the chosen spin root.

\subsection{Any even number of Ramond points on the sphere}

\label{sec:many-sphere}
On the bosonic reduction of the sphere calculation the common scalar in
the projective comparison can be determined as a function of the marked
points. For $2r\geq4$ the odd dimension is $r-2$. Restriction to the
reduction here means the restriction of the Berezinian line bundle and the
coefficient of odd degree zero in it. Odd integration, if $r>2$, selects
a different coefficient.

\begin{theorem}\label{thm:sphere-reduced}
Fix ordered distinct Ramond points on a smooth rational curve, canonical
pictures, zero external momenta, and no NS insertions. In compatible
Clifford frames the reduced chiral ground-state differentials, including
the ghost determinant, are proportional by one nonzero scalar
independent of the positions and external spinors (for fixed $r$ and
normalizations). This holds before applying the external chirality
projectors.
\end{theorem}
\begin{proof}
Take an affine coordinate containing all marked points. Write
$P(z)=\prod_i(z-z_i)$, $s^2=dz/P(z)$,
$\Delta=\prod_{i<j}(z_j-z_i)$ and
$e=(s\wedge zs\wedge\cdots\wedge z^{r-1}s)^{-1}$.
The odd cotangent $H^0(KL)$ has basis $\beta_j=z^j s\,dz$ for
$0\leq j<r-2$. Let $\beta$ denote its ordered determinant, with the
empty determinant equal to one. Contract $\bigwedge_i dz_i$ with the
three fixed infinitesimal projectivities to obtain $\Omega$ as above.
The reduced Mumford map is
\begin{equation}\label{eq:sphere-mum-all}
              e^5\ \longmapsto\ c_r\,\Delta\,\Omega/\beta .
\end{equation}
Indeed for $w=(az+b)/(cz+d)$, put $d_0=ad-bc$ and
$J=\prod_i(cz_i+d)/d_0^r$. Taking the determinant of the changes
of polynomial basis of degrees $r-1$ and $r-3$ gives
$e_w=J^{-r/2}e_z$ and $\beta_w=J^{(r-2)/2}\beta_z$ in consistent
square-root frames. The latter formula is immediate for $r=2$.
The Vandermonde and orbit form transform by $J^{-(2r-1)}$ and
$J^{-2}$. These weights give \eqref{eq:sphere-mum-all} on every
chart. The prescription is invariant under relabelling since both
$\Delta$ and $\Omega$ alternate. Its ratio to the algebraic Mumford
isomorphism is a unit. On the affine configuration space every unit
has the form $c\prod_{i<j}(z_i-z_j)^{m_{ij}}$: localizing the
polynomial ring at the Vandermonde inverts precisely its distinct
linear factors. Label symmetry makes all $m_{ij}$ equal and dilation
invariance makes their common value zero. Any finite sign character
is removed by squaring the ratio. This proves constancy.

In the affine spin frame whose square is $dz/P(z)$, the residue-normalized
evaluation row at $z_i$ is $P'(z_i)^{-1/2}(1,z_i,\ldots,z_i^{r-1})$.
For one target species and an $r$-element subset $S$ in puncture order,
the minor is $d_S=\Delta_S\prod_{i\in S}P'(z_i)^{-1/2}$, where
$\Delta_S=\prod_{i<j,\ i,j\in S}(z_j-z_i)$. With $\varepsilon_i=+1$
on $S$ and $-1$ elsewhere, its absolute value is
\[
 |d_S|=\prod_{i<j}|z_i-z_j|^{(\varepsilon_i\varepsilon_j-1)/4}.
\]
Relative to the absolute value of the neutral spin-field correlator of
one complex fermion, the minor thus carries the factor
$\prod_{i<j}|z_i-z_j|^{-1/4}$, independent of $S$.
For five species let $q_i$ denote the vector of their five half-charges
at $p_i$. Multiplying the five minors by \eqref{eq:sphere-mum-all}
gives the component
\begin{equation}\label{eq:sphere-ghost-all}
        \frac{\Omega}{\beta}
        \prod_{i<j}(z_i-z_j)^{q_i\cdot q_j-1/4}
\end{equation}
up to its constant and ordered Fock signs. The exponent follows by
expanding $q_{ia}=\mathbf1_{i\in S_a}-1/2$ for each species.

For the worldsheet calculation choose distinct test points
$w_\alpha$ disjoint from the markings for the $r-2$ odd antighost
insertions. At odd degree zero only their $\delta(\beta(w_\alpha))$
parts are used, in fixed local coordinate frames. The free spin
fields contribute the exponents $q_i\cdot q_j$. Bosonization of the
superghosts with charges $-1/2$ at the punctures and $+1$ at the test
points contributes the remaining $-1/4$ and the extra factor
\[
 \frac{\prod_\alpha P(w_\alpha)^{1/2}}
      {\prod_{\alpha<\gamma}(w_\gamma-w_\alpha)} .
\]
The total superghost charge is $-2$. The change from these evaluations
to the $\beta_j$ frame multiplies the component by
$\det[\beta_j(w_\alpha)]=
\prod_{\alpha<\gamma}(w_\gamma-w_\alpha)\prod_\alpha P(w_\alpha)^{-1/2}$
in the same local frames. All test-point factors cancel. The remaining
ordinary ghosts and integrated vertex coordinates give $\Omega$.
This yields \eqref{eq:sphere-ghost-all} with a position-independent
factor for each weight. The residue argument of
Theorem~\ref{thm:unsquared} applies verbatim on the sphere: $H^1(L)=0$,
and a nonzero evaluation minor exists by the Vandermonde formula.
Thus in matched Clifford frames the component factors agree up to
one common scalar. Any neutral product of five minors is nowhere
zero on this chart, so comparison in one such component proves the
asserted independence of the positions.
\end{proof}

Cacciatori, Grushevsky, and Voronov~\cite{CGV} give explicit formulas
in global coordinates for the super Mumford form and the Kodaira--Spencer
Berezinian in genus zero with only Ramond punctures. For coordinate
polarizations on the reduced sphere, their evaluation determinant is,
up to the ordering sign, the product of the five Vandermonde factors
\(\Delta_{S_a}\) appearing above. The factors \(P'(z_i)^{-1/2}\) in
our minors come from our choice of Ramond residue frames. The theorem
of this section identifies the resulting chiral differential with the
zero-momentum RNS ground-state block, including the ghost determinant,
up to a common scalar independent of the marked points and polarizations.

\subsection{Odd deformations of the sphere}
\label{sec:exact-current}
For the flat chiral matter theory the projective statement has a
separate proof on a family of rational supercurves, including all
its odd parameters. The scalar assertion of
Theorem~\ref{thm:sphere-reduced} concerns the reduction.

\begin{proposition}\label{prop:exact-sphere}
For the zero-momentum Ramond ground-state block on such a family
the geometric and free chiral matter tensors locally generate the same
line bundle on the base before integration over the odd moduli.
\end{proposition}
\begin{proof}
Work locally on the base. Every global relative closed holomorphic
one-form on the supercurve is $df$ for a global relative holomorphic
function: local primitives differ by locally constant functions with
values in the base ring, and their obstruction lies in
$H^1(\PP^1,\mathbb C)\otimes\mathcal O_{\rm base}=0$. Here one may
first work on a super Artin base; the primitive is equally obtained by
integrating on simply connected patches in a local family. The Ramond
points are included in the curve for this argument.
In a Ramond chart $z|\theta$, with $D_*=\partial_\theta+
\theta z\partial_z$, write $f=f_0(z)+\theta f_1(z)$.
The raw period of $df$ at this divisor is $f_1(0)$.

Pair $f$ with the free supertranslation current
$D_*{\bf X}^\mu$ and take the chiral contour integral. In cylinder
coordinates its density is $[dz\mid d\theta]\,fD_*{\bf X}^\mu/z$.
Away from the markings this is the usual Berezinian current: in a
superconformal coordinate the transformation of $D{\bf X}$ cancels
that of the Berezinian. Equivalently this is the Ward identity for
a holomorphic test superfunction in the free scalar multiplet.
Near a Ramond ground state the two contributions to the residue
come from $f_0(0)\alpha_0^\mu$ and $f_1(0)\psi_0^\mu$ (with the
common superfield normalizations and the graded order). Higher modes
annihilate a ground state and $\alpha_0$ is its zero momentum.
The sum of residues is zero on the compact curve, so the tensor is
annihilated by $w(df)\otimes T$ for every $df$. The residue formula
is relative and is linear over the base, with the usual parity signs;
see \cite{WSRS} for Berezinian integration and Ramond coordinates.

On the sphere all ordinary periods vanish, so the chiral Ramond
period image is a maximal isotropic direct summand of rank $r$,
by the good-locus period sequence of \cite{I}. Its full Clifford
annihilator singles out the geometric spinor line bundle on the local base.
Indeed in a hyperbolic frame only the vacuum coefficient survives all
contractions, a coefficientwise calculation also over rings with
nilpotents. The split free matter block has a nonzero component by
the preceding theorem, so the proportionality factor is a unit.
\end{proof}

\begin{proposition}\label{prop:six-full}
For six ordered Ramond ground states at zero momentum the
proportionality of Theorem~\ref{thm:sphere-reduced}, with the same
constant, holds for the full chiral differential on smooth
supermoduli before odd integration. The unprojected tensor is nonzero;
its uniform external GSO projection at these momenta vanishes.

\end{proposition}
\begin{proof}
The moduli dimension is $(3|1)$. On a complex supermanifold of odd
dimension one the even structure sheaf maps isomorphically to that of
the reduction. Work on an atlas of the spin stack. By
Proposition~\ref{prop:exact-sphere}, an unprojected component nonzero
on the reduction determines the common scalar. Multiplying by the
ghost differential preserves proportionality in every component, since
the canonical pictures and ghost insertions are independent of the
external spin indices. After identifying the Berezinian and external line bundles, the
ratio is an even unit. It is determined by its reduction, which is the
constant of Theorem~\ref{thm:sphere-reduced}. The assertion descends
and is compatible with pullback to test families. The proof uses odd
dimension one on the \emph{chiral} moduli space. On a product with two
odd coordinates an even mixed coefficient would also be possible.

Finally, in the zero-momentum chiral block on a sphere the raw
Pl\"ucker vector has degree $5r$ for every odd deformation, and
complementary duality preserves that degree here. Uniform GSO
chirality on $2r$ external slots has even total degree. Thus for
odd $r$, in particular for six points, this physical projection
vanishes at zero momentum.

\end{proof}

\subsection{Matched periods of the nonchiral matter current}

\label{sec:matched-current}
We work with the paired surface, remove the target translation
volume, and take zero external momenta and no NS insertions. We keep
all Ramond ground states before the external GSO projection. The odd
parameters of the two chiral geometries are retained. The target is
flat and noncompact, with the loop momenta integrated. A block at
fixed chiral loop momentum has different period conditions.

\paragraph{The criterion.}

Use the homology identification on the neighborhood of the diagonal of
\cite{I}. Put $E=E_L\oplus E_R$ and let
\[
 K_{\rm raw}=\{(w_L^{\rm raw}\alpha,w_R^{\rm raw}\beta):
                      p_L\alpha=p_R\beta\}\subset E .
\]
Here the forms are globally regular relative closed forms
and their Ramond coefficients use $d\theta$ in the chosen orientation
frames. We suppress the parity shift in the residue coordinates. On
the good locus this is a maximal isotropic direct summand for
$q_L\oplus q_R$. In the common topological orientation the two raw
bilinear relations have opposite signs, and the matched kernel has
rank $2r$ after parity reversal \cite[Sections 4 and 8]{I}.
Use the full external Clifford modules in the order left, then right,
with the compact conjugate target frame on the right.

\begin{proposition}\label{prop:matched-criterion}
Let $B$ be an even functional in the ordered graded product of these
modules, taking values in a common coefficient line bundle on the local superbase.
For each external tuple $\mathbf u$ and target vector $v$ form the list
$b$ of values of $B$ after insertion of $\psi_0(v)$ in each of the
$4r$ slots, with the Koszul signs for the preceding slots.
Suppose that $b\in K_{\rm raw}$ for every $\mathbf u,v$. Then $B$ is a
multiple of the raw Pl\"ucker spinor in the full Clifford frame. For
each fixed right charge parity its image in the puncture frames of
\cite{I} is proportional to the corresponding completed geometric
tensor, with a common factor within that parity. This conclusion
holds over nilpotent bases. The raw multiple is a unit wherever a
component of $B$ has nonzero reduction in a local frame of the coefficient line bundle.
\end{proposition}
\begin{proof}
For every $k\in K_{\rm raw}$, isotropy gives
$0=q(k,b)=B(c(k\otimes v)\mathbf u)$, where $c$ denotes the ordered
zero-mode Clifford action. These equations for $v\in T$ are the
annihilation equations for $K_{\rm raw}\otimes T$. In the target
polarization $T=W\oplus W^\vee$ the top wedge
$F_{\rm raw}$ of $K_{\rm raw}\otimes W$ is killed both by exterior
multiplication and by contraction in those directions. The line bundle
locally generated by $F_{\rm raw}$ is the entire common kernel. Indeed extend a local basis of the
isotropic direct summand to a hyperbolic basis. In the associated
exterior module the equations are contractions by the coordinate
covectors. Every nonvacuum coefficient is zero, also over a local
superalgebra. We identify the coefficient spin module of a correlator
with this Fock module using the dual actions on external states.

To compare the two degree-sign conventions, we use the exterior duality of \cite{I}. Write
$N=10r$, $a$ for the left exterior degree and $j=N-a$. Suppressing
the fixed determinant factors, complementary duality is
$d_a(x)(\lambda)=\lambda\wedge x$. Moving a single vector past its
$j-1$ test factors gives
$d_{a+1}\varepsilon=(-1)^{j-1}\iota d_a$.
Contracting the identically zero wedge of degree $N+1$ gives
$d_{a-1}\iota=(-1)^j\varepsilon d_a$. Thus the single-mode
intertwiner is $\widetilde d_a=(-1)^{j(j-1)/2}d_a$. The right
Koszul convention is preserved because $N$ is even. On the raw top
wedge $j=q$ is the right exterior degree. The conventions of \cite{I} use $d_a$ and the right residue phase $i^{q-5r}$. Up to the common balanced normalization
the ratio of the two factors is
\begin{equation}\label{eq:right-charge-conversion}
 \frac{(-1)^{q(q-1)/2}}{i^q}
   =\begin{cases}1,&q\ {\rm even},\\-i,&q\ {\rm odd}.\end{cases}
\end{equation}
In particular all physical charges for a uniform chirality at $2r$
points on the right have the same factor. This computation keeps the
two exterior parities distinct. Spacetime spin covariance by itself
allows independent multiples of the two invariants.
\end{proof}

\phantomsection\label{lem:inserted-field}
\begin{framedlemma}[One field inserted in the Schiffer block]
Use the disjoint left and right Schiffer disks of
Section~\ref{sec:paired-scalar} on the reduced diagonal. Take the reduced
single-valued noncompact Gaussian scalar and the fixed-spin fermion
blocks with their ordinary fermion and Ramond OPEs. For every external
tuple \(\mathbf u\), insert the scalar multiplet difference at \(P,P_*\)
in the same unnormalized current expansion that defines \(B_{\mathbf u}\).
In the deformed filling coordinates its expectation is locally a sum of
left and right primitives. Their differentials are regular at the Ramond
divisors, their signed periods match, and their raw Ramond values are
the ordered zero-mode matrix elements of \(B\), up to one common scalar.
\end{framedlemma}
\begin{proof}
Place the independent odd source parameters to the left of the fields on both sheets. Write \(x=X/\sqrt\kappa\), with scalar pole \(-\log(z-w)\) on a sheet,
and denote the source fermion by \(\Psi\).
Its propagator has pole \(-1/(z-w)\) and its matter supercurrent is
\(-\Psi\cdot\partial x/2\) \cite[(4.7)--(4.8)]{DPchiral}.
If \(f\) is the Clifford-normalized fermion with positive pole, use
\[
       \Psi_L=-i f_L,\qquad \Psi_R=+i f_R .
\]
Thus \(x+\vartheta_{\rm phys}\Psi\) has the scalar superfield pole
\(-\log(z-w-\vartheta_{\rm phys}\vartheta'_{\rm phys})\).
In the positive disk pullback of Lemma~\ref{lem:augmented},
\(\vartheta=-\vartheta_{\rm phys}\); the component of this scalar is
\(h=-\Psi\). This is the same change of odd frame used for the ghost
fields in Section~\ref{sec:chiral-moving}. The homology marking is
unchanged. We first compute with \(x\) and restore \(\sqrt\kappa\)
at the Ramond endpoint.

Fix \(P_*\) in the exterior with zero odd coordinates.
In each coefficient of the Schiffer expansion insert \(x(P)-x(P_*)\)
in the reduced expectation with exactly the same sources and ground
states. For a contraction with a left bosonic current at \(w\) the
additional edge is
\[
 \partial_w\!\left(G_0(P,w)-G_0(P_*,w)\right),
\]
with the conjugate derivative for a right current. Here \(G_0\) is
the full split scalar covariance of Section~\ref{sec:paired-scalar}.
All remaining currents have their original contractions. This rule
follows by Wick contraction of one extra scalar in that Gaussian:
the zero-momentum ground states have no scalar exponential.
Differentiating the edge in \(P\) gives the oscillator and harmonic
current contractions of the same shared-loop integral, including its
opposite-sheet harmonic covariance. The mixed derivative also has a
delta term at coincidence. Distinct opposite-sheet source disks exclude
a source--source delta term; the probe can enter a disk and its contact
is computed below. Equivalently the harmonic terms
come from moments of the same \(p\) in that integral. Additive
one-point ambiguities in \(G_0\) disappear after subtraction and
differentiation. For the two fermion components insert one additional
fermion in the reduced fixed-spin block for \(\mathbf u\). Only its
ordinary local OPE and its spin-bundle transformation law are needed.
There is no division by \(B_{\mathbf u}\). The ghost integral, including
its moving rows, is independent of this extra matter insertion and can
be restored as the same multiplicative factor at the end.

Here is the point--source contraction inside a disk. Use a coordinate
\(z\) centered at a left disk \(i\), with source
\(-a\theta_i\int\chi_i(w)\Psi(w)\cdot\partial x(w)\) and
\(a=1/(4\pi)\); the profile has integral one. In this paragraph
every expectation includes \(\mathbf u\) and all sources other than
\(i\). In the disk these spectators are separated from the probe.
The scalar expectation \(u(z,\bar z)\) is harmonic there and
\(h(z)=\langle-\Psi(z)\rangle\) is holomorphic (with the target
polarization understood). Inserting source \(i\), the singular part
of the integrand in the two components \(x,-\Psi\) is
\[
             a\theta_i\,\frac{(h(w),\,\partial_w u(w,\bar w))}
                                  {z-w}.
\]
Indeed \(\partial x(w)x(z)\sim 1/(z-w)\). For the fermionic probe
the minus from passing the source parameter through the probe and
the negative \(\Psi\Psi\) pole must both be retained.
After subtraction of these poles the scalar integrand is harmonic in
the probe and the fermion integrand holomorphic there. This follows
directly from the split contractions off the diagonal and the regular
OPE remainder across the diagonal. The opposite-sheet fermionic
probe has regular OPE with this source and stays antiholomorphic.
In particular, differentiating the scalar pole as a distribution
retains the point--source contact when the probe meets the bump.

For any holomorphic coefficient \(F\) in this disk, radial integration
gives, writing \(m_i(r)\) for the mass enclosed inside radius \(r\),
\[
 \int \frac{\chi_i(w)F(w)}{z-w}
   =\frac{m_i(|z|)}{z}F(z)+\frac{F(0)-F(z)}{z}.
\]
The second summand extends holomorphically across zero. The formula
follows by angular integration of \(1/(z-w)\) and of
\((F(w)-F(z))/(z-w)\). Consequently the smooth scalar and spinor differ
from regular filling components by
\(\theta_i\widetilde q_i(h,\partial_z u)\), with
\(\widetilde q_i=a m_i(|z|)/z\). A regular addition to \(q_i\) amounts
to a regular change of filling coordinates. In the positive pullback
frame this is precisely the change on a scalar
\(u+\vartheta h\) induced by \(1+\theta_i\widetilde q_i Q_i\), where
\(Q_i=\partial_\vartheta-\vartheta\partial_z\).
Applying its inverse leaves a harmonic scalar and a holomorphic
left spinor; split the harmonic scalar locally into its holomorphic
and antiholomorphic parts. On the collar the smooth pullback is the
meromorphic gluing \(g_i=1+\theta_i q_iQ_i\). The same computation
in the conjugate coordinate gives the right filling. It is exact:
a disk has only one generator, while the spectator coefficients
in \(h,\partial u\) retain every other generator. This proves the
local gluing for arbitrary external states to every odd order.

Let \(H=h_L+h_R\) denote the resulting local primitive of the
inserted scalar multiplet, restoring \(X\) and contracting with
\(v\). The ambiguity in splitting the even component is a pair of
opposite constants. Thus \(\alpha=dh_L,\ \beta=-dh_R\) glue on the
deformed sheets. Represent a homology basis by cycles outside all disks
and markings. Each scalar edge displayed above is single-valued in
\(P\) on the reduced surface. This uses the harmonic part of \(G_0\)
and holds coefficientwise after the common loop integral. Hence
\(\int_\gamma(dh_L+dh_R)=0\) on the exterior, and the regular fillings
give \(p_L\alpha=p_R\beta\) on the marked deformed surface.

On the unchanged Ramond cylinders there is no momentum logarithm.
Positive oscillator modes annihilate the ground state, so the scalar
and fermionic expansions of each primitive have only regular terms
in cylinder coordinates. Taking its odd constant term applies the
Ramond zero mode of \(f\) to that slot of \(\mathbf u\) in the
\emph{same} Schiffer series, with the sign for preceding odd slots.
In the physical odd coordinate the coefficients of \(f_L,f_R\) in
the \(X\) multiplet are \(-i\sqrt\kappa,+i\sqrt\kappa\).
In the positive pullback frames they are their negatives. The minus
in \(\beta=-dh_R\) therefore gives the common raw multiplier
\(A_{\rm raw}=+i\sqrt\kappa\) on the ordered residue list. Reflecting
both odd frames changes this common multiplier by a sign. Cancelling
it gives \(b\in K_{\rm raw}\) for each tuple. This calculation takes
place on the reduced diagonal with independent odd sources. The
resulting finite coefficient identities continue wherever the two
sides have a common holomorphic continuation from that diagonal.
\end{proof}

Applying Proposition~\ref{prop:matched-criterion} to the Schiffer
block now gives \(B=fG\) for the entire raw tensor. The nonzero
reduced component makes \(f\) a unit. We determine it below with
one transverse state.

\section{Period and cotangent determinant frames}\label{sec:endpoints}
Fix one sheet of a marked good chart as in Theorem~\ref{thm:paired-scalar}.
Write \(K=K_C\), \(D=\sum_{j=1}^{2r}p_j\) and \(L^2=K(D)\). By
Riemann--Roch \(h^0(L)=r\). The residue evaluation \(\mathrm{ev}_D\)
on \(H^0(L)\) is injective since \(L(-D)=KL^{-1}\) has no sections.
Its image \(K_0\) in the oriented rank-\(2r\) residue bundle
\(E\) is maximal isotropic by the residue theorem.
On a split curve, the evaluation
\(H^0(C,L)\to L|_D\) is the odd part of the super period map
of~\cite{DO24}. In families, the odd period map is defined by taking
the Ramond residues of sections of the relative extended Berezinian.
Choose a maximal
isotropic subspace \(F\) transverse to \(K_0\) at the chosen point,
and keep \(F\) fixed in the residue frames. On a sufficiently small
chart the projection \(\alpha:E\to E/F\) gives an isomorphism
\(\alpha\,\mathrm{ev}_D:H^0(L)\to E/F\). Fix a basis of \(E/F\)
to specify the fermionic \(A\)-periods.

Write \(M_{g,r}^Y\) for the geometric chiral Mumford coefficient in
the ordinary and fermionic \(A\)-period frames and the auxiliary
cotangent rows \(Y\). The even and odd cotangents on the reduction are
\(H^0(K^2(D))\) and \(H^0(KL)\), of dimensions
\(m=3g-3+2r\) and \(n=2g-2+r\). We choose independent evaluations
outside the active Schiffer disks and then transport them to the
actual tangent representatives. A positive-degree coefficient of
\(\log Z\) means the corresponding coefficient of
\(\log(Z/Z_{\rm red})\) at fixed split even coordinates.

\subsection{The two augmented matching determinants}
\begin{lemma}[Period and cotangent augmentations]\label{lem:augmented}
Give each disk \(i\) its own odd parameter \(\theta_i\). Glue its
sections to the split exterior by the pullback
\(g_i=1+\theta_i q_iQ_i\), where
\(Q_i=\partial_{\vartheta_i}-\vartheta_i\partial_{z_i}\) and \(q_i\)
has a prescribed simple pole. Fix the exterior, including the homology
cuts, Ramond disks and auxiliary evaluations. The following augmented
even matching maps are square and invertible.
\begin{enumerate}
\item For scalar primitives, \(\widehat D_0\) has \(g\) even additive
\(B\)-jump columns, zero ordinary \(A\)-jumps, a row fixing the
additive constant, and \(r\) rows fixing the fermionic \(A\)-periods.
\item For the punctured cotangent, \(\widehat D_Y\) has \(m\) even
and \(n\) odd rows \(Y\) fixing its holomorphic zero modes.
\end{enumerate}
In the associated endpoint frames, for every set \(I\) of at least
two distinct disks, with \(\theta_I\) in increasing order,
\begin{equation}\label{eq:two-augmentations}
 [\theta_I]\log M_{g,r}^Y
 =[\theta_I]\bigl(\log\operatorname{Ber}\widehat D_Y
                  -5\log\operatorname{Ber}\widehat D_0\bigr).
\end{equation}
The right side is independent of sufficiently large jet cutoffs.
For two choices \(Y,Y'\) of independent rows on the same deformed
curve, in the same parity order, one has the exact formula
\begin{equation}\label{eq:row-change}
 \frac{\operatorname{Ber}\widehat D_{Y'}}
      {\operatorname{Ber}\widehat D_Y}
 =\operatorname{Ber}\bigl((Y'|_{\ker D})(Y|_{\ker D})^{-1}\bigr),
\end{equation}
where \(D\) is the unaugmented cotangent matching map.
\end{lemma}

\begin{proof}
Work over the exterior algebra of the \(\theta_i\) at the chosen split
curve. For each line bundle \(\mathcal B\) in the construction let \(\Lambda_i\)
be its Taylor lattice in a split disk frame, and \(X_0\) the sum of
the center divisors on the split surface. Choose positive integers
\(d,N\) with \(z_i^N\Lambda_i\subset g_i\Lambda_i\subset
z_i^{-d}\Lambda_i\) and \(H^1(\mathcal B(dX_0))=0\) on the split curve.
Both inclusions hold for large bounds since \(g_i\) and its inverse
have bounded pole-order increase. Define
\[
 V=H^0(\mathcal B(dX_0)),\qquad I_i=g_i\Lambda_i/z_i^N\Lambda_i,\qquad
 J_i=z_i^{-d}\Lambda_i/z_i^N\Lambda_i.
\]
Extend the split spaces by scalars. With the exterior first and the
disks ordered, a complex for \(R\pi_*\mathcal B\), in degrees zero and one, is
\begin{equation}\label{eq:jet-complex}
 \left[V\oplus\bigoplus_i I_i
 \xrightarrow{\ D_{\mathcal B}\ }\bigoplus_i J_i\right],\qquad
 (v,(h_i))\longmapsto(v|_i-h_i)_i .
\end{equation}
Indeed the enlarged exterior lattice is the constant positive twist
and has zero first cohomology. Imposing the deformed lattices maps
its sections to \(\bigoplus_i J_i/I_i\). Restoring the \(I_i\)'s
in both degrees gives \eqref{eq:jet-complex}. Positive Laurent
projection exhibits each truncated interior lattice as a graph over
its regular jets: the projection is the identity modulo \(\theta_i\)
and its nilpotent perturbation has an inverse. Increasing \(d\) adds
the same higher polar coefficients to \(V\) and the boundary jets,
by the exact principal-parts sequence and \(H^1\)-vanishing.
Increasing \(N\) adds identical Taylor tails to the interior and
boundary, matched by minus the identity. Each change stabilizes
the complex by an acyclic block of constant ordered determinant.
Fix bases of \(V,J_i\) and lift a basis of each \(I_i\) over its
single parameter. These are the term frames.

The parity shift \(\mathcal P=\Pi\omega\) of the dualizing line bundle
has rank \(1|0\). Write \(b_k=\operatorname{Ber}R\pi_*\mathcal P^k\).
Choose a meromorphic section \(s\) of \(\mathcal P\) on the split
surface with simple zeros at the centers and all other zeros and poles
in the exterior, away from the markings. Indeed a sufficiently
positive auxiliary twist of \(KL^{-1}\) allows independent first jets
there and separates first jets away from these points. Take a general
section with the prescribed zeros. Write \(s=f_i(z_i)[dz_i|d\vartheta_i]\)
in the parity-shifted disk frame. Replacing \(q_i\) by a constant
multiple of \(1/f_i\) with the same principal part is a regular
disk reparametrization since \(\theta_i^2=0\). The odd Lie derivative
of this section is proportional to \((q_i f_i)'\). It follows that
the new gluing preserves \(s\). Write \(Z,A\) for its zero and pole
divisors. Multiplication by \(s\) and inclusion give
\[
\begin{aligned}
0&\longrightarrow\mathcal P^{k-1}\longrightarrow\mathcal P^k(A)
       \longrightarrow\mathcal P^k(A)|_Z\longrightarrow0,\\
0&\longrightarrow\mathcal P^k\longrightarrow\mathcal P^k(A)
       \longrightarrow\mathcal P^k(A)|_A\longrightarrow0 .
\end{aligned}
\]
On a simple \(0|1\) divisor multiplication by an even unit has equal
diagonal entries on \(1,\vartheta\) and Berezinian one. These sequences
give maps \(t_k:b_k b_{k-1}^{-1}\to
\operatorname{Ber}\pi_*\cO_Z\,(\operatorname{Ber}\pi_*\cO_A)^{-1}\).
Writing \(T_k\) for their coefficients in common frames,
\(T_2T_3/T_1^2\) represents \(b_3\to b_1^3b_0^{-2}\).
Super Serre duality identifies \(b_1\simeq b_0^{-1}\). This is the
multiplication construction of \cite[Section~8.2, (8.2)--(8.4)]{FKP}.

\smallskip\noindent\emph{The determinant diagram.}
Fix the split even parameters and put
\(R=\bigwedge_{\mathbb C}(\theta_1,\ldots,\theta_n)\).
The regular disk reparametrization used to preserve \(s\) changes
the choice of filling coordinates. It gives the same lattice \(g_i\Lambda_i\)
in exterior Laurent coordinates. In this calculation we use exterior
evaluation rows; a functional in a filling is pulled back by the disk
isomorphism. All determinant comparisons below are made over \(R\).

Denote the complex \eqref{eq:jet-complex} by \(C(\mathcal B)\) and
write \(I=\bigoplus I_i,\ J=\bigoplus J_i\).
Choose \(N_0\) sufficiently large, \(d_0=N_0+1\), and use
\[
                    d_k=d_0-k,\qquad N_k=N_0+k
\]
for both \(\mathcal P^k\) and \(E_k=\mathcal P^k(A)\),
\(0\leq k\leq3\). Increase \(N_0\) so that every exterior twist used
here has vanishing first cohomology and its restriction to the indicated
jets is injective. These are ordinary positive-twist vanishing and
negative-twist vanishing on the split curve. Write \(Z_i\) for the
zero at disk \(i\), and \(Z_e\) for the remaining zeros.

For \(1\leq k\leq3\) give the source \(\mathcal P^{k-1}\) the subscript
\(-\) and the target \(E_k\) the subscript \(+\).
Multiplication by \(s\) gives the following diagram with exact rows:
\[
\begin{array}{ccccccccc}
0&\to& V_-\oplus I_-&\xrightarrow{\ s\ }&V_+\oplus I_+
 &\longrightarrow& Q_e\oplus\bigoplus_i Q_i &\to&0\\
 &&\downarrow D_-&&\downarrow D_+&&\downarrow&&\\
0&\to&J_-&\xrightarrow[\sim]{\ s\ }&J_+
 &\longrightarrow&0&\to&0 .
\end{array}
\]
Here \(Q_e=\Gamma(E_k|_{Z_e})\), \(Q_i=\Gamma(E_k|_{Z_i})\).
Indeed \(s=z_i u_i\) in each filling for an invertible local coefficient
\(u_i\). Multiplication identifies both boundary cutoffs, sending
\(z_i^{-d_{k-1}}\Lambda\) onto \(z_i^{-d_k}\Lambda\) and
\(z_i^{N_{k-1}}\Lambda\) onto \(z_i^{N_k}\Lambda\) in the target
frames. On the exterior the decrease in the pole allowance absorbs
the prescribed zero at every center; the cokernel on global sections
is \(Q_e\) by the positive-twist vanishing. On the interior the quotient
map takes \(h_i\) to the restriction of \(g_i^{-1}h_i\) at \(Z_i\).
For large \(N_0\) the discarded Taylor tail is contained in \(s g_i\Lambda_{k-1,i}\), where \(\Lambda_{k-1,i}\) is the source Taylor lattice. Hence this restriction is independent of its lift.
Its kernel is precisely the image of multiplication, since \(s\)
is preserved on the collar. Thus the right-hand complex is the actual
restriction to \(Z\) in degree zero. The inclusion
\(\mathcal P^k\hookrightarrow E_k\) gives the same diagram with the
same \(k\)-windows on both sides, identity on \(I,J\), and the one
exterior quotient \(\Gamma(E_k|_A)\) in degree zero.

Take determinants of these short exact sequences of complexes, using
the exterior basis first and each filling basis lifted over
\(\bigwedge(\theta_i)\). All maps on exterior terms are defined on
the split curve. The remaining maps on terms and quotient frames are
direct sums of maps defined on individual disks. The identifications
of the divisor determinants for the three values of \(k\) are the
restriction identifications in \cite[(8.2)--(8.4)]{FKP}: changing a
local generator of the twisting bundle multiplies both parities on
a simple divisor by the same diagonal coefficient and has Berezinian one. The three
comparisons use the same windows on each repeated term. Their
composite therefore has coefficient \(c\prod_i u'_i(\theta_i)\)
in term frames, where \(c\) is fixed at these even parameters.

\smallskip\noindent\emph{The residue trace in the same frames.}
For a bundle \(\mathcal B\) put
\(\mathcal B^\dagger=\omega\otimes\mathcal B^\vee\).
Summing superresidues gives a perfect pairing between boundary windows
with exponents \([-d,N)\) and \([-N,d)\). For the dual of \(\cO\)
the latter is exactly the \(k=1\) window, with the parity change
from \(\omega\) to \(\mathcal P\). Write \(A_0\subset J\) for the image
of the exterior term and \(B_0=\bigoplus_i I_i\subset J\) for the
interior term. In the dual window the exterior image is \(A_0^\perp\):
the residue theorem gives inclusion and the split dual principal-parts
exact sequence gives equality. Equivalently the two exterior images
have complementary ranks by Serre duality and Riemann--Roch with
the chosen cutoffs. The interior image is \(B_0^\perp\). Regular
lattices are mutual annihilators before gluing, and a change of filling
coordinates preserves the superresidue.

Here is the chain comparison, including the trace. Abbreviate
\(A_0,B_0\) by \(A',B'\) in this display. The matching complex is
\([A'\oplus B'\to J]\), with differential \(a-b\).
A common complex for the dual-window resolution and the shifted dual
resolution is
\[
 {\cal E}=\bigl[(A')^\perp\oplus(B')^\perp\oplus J^\vee
 \longrightarrow J^\vee\oplus J^\vee\bigr],\qquad
 (p,q,z)\longmapsto(z+p,-z-q).
\]
Its two quotient maps are
\[
\begin{array}{c|cc}
 &\text{degree zero}&\text{degree one}\\ \hline
 \bigl[(A')^\perp\oplus(B')^\perp\xrightarrow{\,p-q\,}J^\vee\bigr]
     &(p,q)&x+y\\
 \bigl[J^\vee\xrightarrow{\,(-{\rm res}_{A'},{\rm res}_{B'})\,}
                     (A')^\vee\oplus(B')^\vee\bigr]
     &-z&(x|_{A'},y|_{B'}).
\end{array}
\]
The respective kernels have differentials \(z\mapsto(z,-z)\) onto the
antidiagonal and \((p,q)\mapsto(p,-q)\) onto the two annihilators.
Both are contractible. The section of the first quotient given by
\(z=-q\) and \(j'\mapsto(j',0)\) exhibits the induced pairing.
In complementary cochain degrees it pairs \((a,b)\) with \(j'\) by
\(\langle a,j'\rangle\), and \(j\) with \((p,q)\) by
\(\langle j,q\rangle\), using the sum of local superresidues and
the graded evaluation convention. Their boundary terms cancel by
\(\langle a,p\rangle=\langle b,q\rangle=0\).
These products use the exterior representative of the first section
and the interior representative of the second on the overlap.
They are the two-chart \v Cech cup product followed by the residue
trace on the dualizing sheaf. Thus the roof induces the Serre map
used in the Mumford construction. In its term determinant the only
restriction sequences are
\[
 0\to U^\perp\to J^\vee\to U^\vee\to0,\qquad U=A',B'.
\]
The first is fixed and the second splits over the individual disks.
The identity blocks and the permutations in the roof have fixed signs.
This proves the same factorization of its coefficient without choosing
bases of the cohomology of the deformed curve.

Finally \(F_{\rm cot}=\omega^3(2\mathcal R)\), with \(\mathcal R\)
the sum of the Ramond divisors. The inclusion from \(\omega^3\) is
the exterior-quotient diagram above. At each \(R_j\) the quotient
has layers \(\omega^3(R_j)|_{R_j}\) and
\(\omega^3(2R_j)|_{R_j}\). Their product has the canonical
\(\Phi_j^2\) trivialization of \cite[Lemma~8.11]{FKP}, evaluated in
the fixed Ramond cylinders. Applying the same residue roof to the
dual tangent bundle \(\omega^{-2}(-2\mathcal R)\) gives precisely the
cotangent endpoint. For these two windows one can enlarge the bounds
in complementary pairs. Stabilization adds the matching tail to
both degrees. Consequently the entire canonical comparison in term
frames is a fixed exterior determinant times a product of even units,
each over \(\bigwedge(\theta_i)\). Each such unit equals its reduction.
Division by the value at zero odd parameters removes the exterior
factor and all fixed ordering constants. This proves that transport
from term frames introduces no positive-degree scalar common to all
choices of endpoint rows.

To specify the maps on the terms, write \(J_B\) for the jump columns,
\(e_{t_0}\) for the constant row and \(\rho_A d\) for the \(r\) fermionic
period rows, where \(\rho_A=\alpha w\) and \(w\) takes the Ramond
residues of a differential. If \(w\) is a matching cochain and \(t\) a column of jump
parameters, their ordered action is
\[
\begin{aligned}
 \widehat D_0(w,t)&=\bigl(D_{\cO}w+J_Bt,\ e_{t_0}(w,t),\
                                      \rho_A d(w,t)\bigr),\\
 \widehat D_Y(w)&=\bigl(D_{F_{\rm cot}}w,\ Yw\bigr).
\end{aligned}
\]
The rows in the first line evaluate the primitive with its chosen
jump lifts. Changing lifts together with these rows is a triangular
column operation. For \(\cO\) the columns are primitives with additive
\(B\)-jumps and zero \(A\)-jumps. They may be realized by representatives
of their additive cocycles with cuts in the exterior, or by principal
parts after increasing the upper bound. Their split pairing with an
\(A\)-normalized differential is the corresponding \(A\)-period
by the bilinear relation, with the fixed cut orientation. The jump map
therefore covers \(H^1(\cO_C)\) isomorphically, and \(H^1(L)=0\).
Evaluation of the primitive at a fixed even base point and of the
fermionic \(A\)-periods of its differential identifies the remaining
\(1|r\) kernel with \(\mathbb C\oplus\Pi(E/F)\),
since \(\alpha\,\mathrm{ev}_D\) is invertible on \(H^0(L)\). Conversely
integration from the base point recovers from a closed form with zero
ordinary \(A\)-periods a primitive with exactly these allowed jumps.
In these normalized bases the projection of the \(r\) odd residue
vectors to \(E/F\) is the identity. Its determinant supplies the
projected residue frame in each of the five target planes. When \(r=1\),
the two residues of the odd mode have ratio \(+i\) or \(-i\) in the
oriented frames by isotropy. The two simple roots persist over the
odd base. Hence a nonzero residue selected by a neutral weight is a
fixed multiple of the fermionic period in that case.

For \(F_{\rm cot}=\omega^3(2\mathcal R)\) the reduced \(b,\beta\) summands, in that order,
are \(K^2(D),KL\). Both \(H^1\)'s vanish. The evaluation map \(Y\)
is an isomorphism on their \(m|n\) holomorphic modes. Both augmented
maps are therefore invertible on the reduction and hence over the
odd base. In the convention
\(\operatorname{Ber}[V^0\to V^1]=\operatorname{Ber}V^0/
\operatorname{Ber}V^1\), the endpoint basis selected by an acyclic
augmentation is the term basis divided by its matrix Berezinian.
The section is in the cotangent determinant times \(b_0^{-5}\).
The parity of \(F_{\rm cot}\) accounts for the factor \(b_3^{-1}\)
at that endpoint. Its coefficient in normalized bases thus acquires
\(\operatorname{Ber}\widehat D_Y/(\operatorname{Ber}\widehat D_0)^5\),
giving \eqref{eq:two-augmentations}. In particular the normalized
identity in these endpoint frames is
\[
 \frac{M^Y_{g,r}(\theta)}{M^Y_{g,r}(0)}
 =\frac{\operatorname{Ber}\widehat D_Y(\theta)}
        {\operatorname{Ber}\widehat D_Y(0)}
   \left(\frac{\operatorname{Ber}\widehat D_0(\theta)}
              {\operatorname{Ber}\widehat D_0(0)}\right)^{-5}.
\]
Splitting the domain of the
surjection \(D\) as kernel plus complement and eliminating its
invertible complementary block proves \eqref{eq:row-change}.
Changing the extension of an evaluation off the kernel adds a multiple
of the mismatch rows and has unit Berezinian.
\end{proof}

\subsection{Two Ramond points and the reduced chiral ratio}\label{sec:separated}
For the low-genus neutral comparisons take \(r=1\), \(D=u+v\) and
\(1\leq g\leq3\). Then \(h^0(L)=1\), \(m=3g-1\) and \(n=2g-1\).
Choose opposite weights at \(u,v\) in each complex fermion plane,
before external GSO projection. Let \(P_g\) and \(M_g\) denote this
physical and geometric chiral coefficient at zero external and loop
momenta, in the same period and Kodaira--Spencer frames. The physical
coefficient includes the canonical pictures and the oscillator and
ghost factors. The preceding identification for \(r=1\) allows the
normalized period frame in Lemma~\ref{lem:augmented} to be used
for this neutral component. We write \(M_g^Y\) for its coefficient
in the auxiliary rows \(Y\). Work where the reductions are units.

Write \(a=1/(4\pi)\) for the unit-bump Schiffer coupling in the
convention \(\mathcal S_m=-\psi\cdot\partial X/2\). The pole in the
centered disk is \(q_i=a/z_i+O(1)\), and \(2a=1/(2\pi)\) is the
supercurrent coupling. For distinct centers \(i,j\), put
\(W_{ij}=\partial_i\partial_j\log E(x_i,x_j)\), with \(E\) the prime
form in the disk frames, and let \(S_{ij}=-S_{ji}\) be the
two-Ramond kernel with the fermionic \(A\)-normalization
\cite[Section~2.4]{DP}. Let \(G_b,G_\beta^Y\) be the positive-residue
Cauchy kernels annihilated by the respective auxiliary evaluation rows.
Subscripts on \(\partial\) specify the differentiated argument. Set
\[
 H_{ij}=(3\partial_2G_b(x_i,x_j),\,2G_b(x_i,x_j)),\qquad
 V_{ij}=\bigl(G_\beta^Y(x_i,x_j),
                    \partial_1G_\beta^Y(x_i,x_j)\bigr)^{\mathsf t}.
\]
For \(i<j\) the auxiliary-frame coefficient is
\begin{align}
 [\theta_i\theta_j]\log M_g^Y
 &=-10a^2 S_{ij}W_{ij}+a^2(H_{ji}V_{ij}-H_{ij}V_{ji})\notag\\
 &=-(2a)^2\langle\mathcal S(x_i)\mathcal S(x_j)
                          \rangle_{P_{g,0}^Y} .\label{eq:pair-aux}
\end{align}
Here the bracket is insertion in the full neutral block divided by
its reduced value. The subscript \(0\) denotes reduction.

To see this, invert the split augmented matrix on a prescribed
principal part. Its solution and the meromorphic continuation with
the prescribed periods or evaluations agree: their difference solves
the homogeneous invertible system of Lemma~\ref{lem:augmented}. On
another disk a simple pole gives the corresponding Cauchy kernel,
a double pole its derivative in the source. Expanding
\(\operatorname{str}\log(1+\widehat D_{\rm red}^{-1}
(\widehat D-\widehat D_{\rm red}))\) therefore gives traces of successive
transfers between disks. In local quotient bases the principal-part
condition is the vanishing of the polar part of \(g_i^{-1}v\); its
variation uses only \(\theta_i\). Each surviving cycle has distinct
labels. This argument uses finite jet spaces.

For primitives the two transfers on the derivative of the even
component and value of the odd component are \(-aW\Theta\) and
\(aS\Theta\), with \(\Theta=\operatorname{diag}(\theta_i)\).
Indeed the scalar Cauchy primitive is
\(-\partial_z\log(E(t,z)/E(t_0,z))\), where \(t_0\) fixes its
constant. Its \(t\)-derivative is \(-W(t,z)\).
Eliminating the odd block gives the matter factor
\(\det(1+a^2 W\Theta S\Theta)^{-5}\) for the mixed logarithmic
coefficients. The ordered pair in the linear trace is \(2S_{ij}W_{ij}\)
before multiplication by \(-5a^2\). Physically, the two real fermions
in each complex plane give
\(S^{uv}(x_i,x_j)-S^{uv}(x_j,x_i)=2S_{ij}\) in the metric trace.
The five planes give the same factor ten \cite[(2.14)--(2.18)]{DP}.

For the cotangent, the polar part of \(q\beta'+3q'\beta\) at
\(q=1/z\) is \(-3\beta(0)/z^2-2\beta'(0)/z\), and the reverse transfer
uses the value of \(b\). With \(\Theta_2=\operatorname{diag}(\theta_i I_2)\)
the transfers are \(-aH\Theta_2\) and \(aV\Theta\).
Their determinant is \(\det(1+a^2 H\Theta_2V\Theta)\), whose ordered
trace gives the ghost term in \eqref{eq:pair-aux}. In the physical
ghost current the vertices are \(b\gamma/2\) and
\(-3\beta\,\partial c/2-(\partial\beta)c\). Their cross contractions
differentiate those same kernel legs with coefficients \(3,2\);
reversing \(i,j\) reverses the odd product
\cite[(4.7)--(4.11)]{DPchiral}. The overall sign in the last
equality of \eqref{eq:pair-aux} orders both parameters before the
currents. With all evaluations outside the disks, smooth radial
sources give these same center values by holomorphy.

\begin{lemma}[Constancy on the reduction]\label{lem:reduced-constant}
Assume the ordinary conformal Ward identity for the unnormalized
neutral chiral block in the marked exterior frames above. Where both
reduced coefficients are units, \(d\log(P_{g,0}/M_{g,0})=0\) on
the pointed spin chart.
\end{lemma}
\begin{proof}
Place the evaluations and the Ramond points outside an ordinary
coordinate disk. For distinct \(x,y\) inside, let \(B_M(x,y)\) be
the mixed log coefficient for two independent odd parameters carried
by smaller disks at \(x,y\). Equation~\eqref{eq:pair-aux} computes
this meromorphic kernel. This construction evaluates a framed section
on a test family. It requires independent parameters on the test base,
even when their Kodaira--Spencer classes in moduli are dependent.

To compute its residue geometrically, use pullbacks from filling
disks to exterior Laurent germs. Put $U_p=aQ/(z-p)$,
$g_x=1+\alpha U_x$, $g_y=1+\beta U_y$ and
$V_f=f\partial_z+\tfrac12f'\vartheta\partial_\vartheta$.
Direct composition gives
$\{U_x,U_y\}=V_{-2a^2/((z-x)(z-y))}$.
The transition on one outer annulus for the two separate holes is
\[
 H=g_x g_y(1+\alpha\beta E_y),\qquad
 E_y=V_{2a^2/((x-y)(z-y))}.
\]
Indeed $g_x^{-1}H$ is regular at $x$, and the mixed term of
$g_y^{-1}H$ is $E_y-\{U_x,U_y\}$, regular at $y$.
The family given by $g_xg_y$ on the outer annulus extends across
$x=y$, as do the period and auxiliary evaluation frames by
invertibility on the reduction. Its log coefficient is bounded.
Only $E_y$ contributes to the residue. If $D_y$ denotes the even
Schiffer derivative for $1+tV_{1/(z-y)}$ with fixed exterior frames,
this proves
\[
 \lim_{x\to y}(x-y)B_M(x,y)=2a^2 D_y\log M_{g,0}.
\]
On the physical side the total central charge is zero. In the same
supercurrent normalization the simple pole is $T_{\rm ws}(y)/2$
\cite[(4.12)]{DPchiral}. Apply the ordinary Ward identity to the
unnormalized block \(P_{g,0}\) and divide by its value. For the
pullback from the filling disk with the exterior fixed, the Schiffer
contour \(\Gamma_{\rm ext}\) is the inner boundary of the exterior,
oriented clockwise. In the disk coordinate the Ward pairing of
\cite[Section~7.2, (7.5)--(7.6)]{FrenkelWard} therefore gives
\[
 D_y\log P_{g,0}
   =\frac{1}{2\pi i}\oint_{\Gamma_{\rm ext}}
       \frac{\langle T_{\rm ws}(z)\rangle_{P_{g,0}}}{z-y}\,dz
   =-\langle T_{\rm ws}(y)\rangle_{P_{g,0}} .
\]
The stress-tensor expectation is regular in this disk since all
insertions and evaluations lie in the exterior.
The physical residue is therefore
$-(2a)^2\langle T_{\rm ws}(y)\rangle_{P_{g,0}}/2=2a^2D_y\log P_{g,0}$.

It follows that $D_y\log(P_{g,0}/M_{g,0})=0$ for every $y$ in the ordinary
disk. The ratio is a scalar in the common frames. Changes of
auxiliary rows cancel in it. The complete Ramond vertices have
weight $5/8+3/8-1=0$, and the Ramond signs and homology marking
are fixed locally. The square root has unique infinitesimal lift
over the pointed curve since multiplication by two on the Jacobian
is \'{e}tale. The even cotangent space is therefore $H^0(K_C^2(D))$.
Schiffer pairing with $D_y$ evaluates a quadratic differential at
$y$ up to the common nonzero residue convention. Vanishing throughout
one ordinary disk forces that differential to be zero.

This tests all \(3g-1\) even directions, including variation of the
two marked points. Hence the reduced ratio is constant on a connected
marked chart in the common frames.
\end{proof}

\section{The scalar of the full paired tensor}\label{sec:paired-scalar}

We prove Theorem~\ref{thm:paired-scalar} on the regular marked
good charts of Section~\ref{sec:endpoints}, with \(g\geq1\) and
\(2r\geq2\) Ramond points on each sheet. The unnormalized disjoint-disk
insertions, reduced single-valued Gaussian boson, Ramond fermion OPE
and moving antighost rows specify the local free RNS block. The
ordinary-disk couplings are those of \cite[Sections~3--4]{DPchiral}.
We use a common vacuum and vertex normalization for all external
states in the ordered Clifford module. The \hyperref[lem:inserted-field]{one-field insertion lemma} of Section~\ref{sec:matched-current}
applies to this expansion for every tuple of external states.
Proposition~\ref{prop:matched-criterion} therefore gives \(B=fG\) in
this module. A test state on which
\(G\) has nonzero reduction determines the entire even unit \(f\).

\subsection{A Ramond test state and its fermion correlators}
On each sheet use the fixed transverse \(F\subset E\) and
\(\alpha:E\to E/F\) of Section~\ref{sec:endpoints}.
Take \(T=W\oplus W^\vee\), \(\dim W=5\), for a target polarization.
In the external module use the pure test state \(v_F\) annihilated
by \(c(F\otimes T)\). Its scale is fixed once in the ordered frames.
In the coefficient exterior module its pairing extracts the
determinant of the projection to \((E/F)\otimes W\) at degree \(5r\).
For example, the pairing with the reduced residue wedge is
\(\det(\alpha|_{K_0})^5\) in the corresponding bases. This follows
by taking a hyperbolic basis adapted to \(F\), or by expanding the
top exterior projection in minors. It is a unit on this chart.
Use independent choices on the two sheets and write \(*\) for the
product test. By transversality and Theorem~\ref{thm:unsquared} the physical
coefficient in this state is also a unit.

\begin{lemma}[Fermion correlators in the test state]\label{lem:probe-pfaffian}
In the reduced fermion block paired with \(v_F\), correlators of
additional fermions, divided by the zero-insertion coefficient, are
Pfaffians of the metric times the skew Cauchy kernel \(S_F\) normalized
by \(\alpha\). Odd correlators vanish.
\end{lemma}
\begin{proof}
In one variable a fermion insertion is a meromorphic section of \(L\).
Its Ramond values are the ordered Clifford zero-mode matrix elements.
Pairing their vector with any \(f\in F\) gives insertion of
\(c(f\otimes t)v_F=0\), also in the presence of other fermions at
ordinary marked points. In moving the zero modes to the external
slots one uses the same graded order for each spectator. Consequently
the Ramond values belong to \(F^\perp=F\). At each spectator the
ordinary OPE gives a simple pole whose residue is the corresponding
metric pairing times the correlator with those two entries deleted.

Existence of a Cauchy section with each specified pole follows from
\(H^1(L)=0\). Subtracting a unique element of \(H^0(L)\) enforces the
\(r\) linear period conditions since \(\alpha\mathrm{ev}\) is an isomorphism.
For sections with poles at two different points the residue theorem
applied to their product gives skew symmetry because the sum of their Ramond
residues is zero by isotropy of \(F\). Expand the Pfaffian in the first
variable. It has the prescribed OPE residues and the homogeneous
period condition. The difference is a holomorphic section killed by
\(\alpha\mathrm{ev}\), hence zero. This also proves the odd assertion starting
with one insertion. The overall fermion propagator sign below is the
one paired with the chosen supercurrent convention.
\end{proof}

\subsection{The common harmonic Gaussian}

Choose \(n=2g-2+r\) disjoint ordinary disks on each sheet with evaluations
spanning \(H^0(KL)^\vee\). Successively choosing points in any open
coordinate region supplies such a basis since a section vanishing on
an open set vanishes identically. All active left and right supports
on the physical diagonal can therefore be chosen mutually disjoint.
Choose even representatives for \(d=3g-3+2r\) even coordinates and
auxiliary antighost evaluations away from them. Use one independent odd
generator per disk and a smooth radial unit bump. This gives a full
odd coordinate system by the Kodaira--Spencer pairing. Holding the
split even coordinates fixed gives a local calculation also for
\(g\geq4\), where the ordinary--ordinary super period block can leave
the classical period locus \cite[Section~3.8]{DP}.

At zero external momentum the Ramond vertices carry no bosonic source.
On the split surface differentiation of the scalar Green function
\cite[(3.24)]{Basu}
\[
 -\log|E_C(z,w)|^2+
 2\pi\,\operatorname{Im}\!\int_w^z\boldsymbol\omega^{\mathsf t}
    (\operatorname{Im}\Omega)^{-1}
       \operatorname{Im}\!\int_w^z\boldsymbol\omega
\]
gives the chiral oscillator contraction \(-\partial_z\partial_w\log
E_C(z,w)\) and the harmonic contractions. Here \(E_C\) is the prime
form and \(\boldsymbol\omega\) denotes the column of normalized
differentials. Equivalently, generate the latter contractions with
a single \(p\in\mathbb R^{10g}\) of weight
\(\exp(i\pi\sum_\mu (p^\mu)^{\mathsf t}\Delta_0p^\mu)\),
where \(\Delta_0=\Omega_L-\Omega_R\). On the diagonal the covariance
of \(p\) is \((4\pi\operatorname{Im}\Omega)^{-1}\) per target
coordinate. The left mean is \(2\pi\boldsymbol\omega^{\mathsf t}p\) per target direction, and the
right mean is its negative conjugate. Their products reproduce the harmonic parts of both
the same-sheet and opposite-sheet contractions. The mixed delta
contact integrates to zero on these supports, as does the local term
bilinear in left and right gravitinos. This establishes the common-loop representation
for all the required Taylor coefficients by the ordinary Gaussian
moment identity. An overall reduced partition factor cancels on
normalizing by the reduced coefficient. Fermion and ghost contractions
at fixed \(p\) are chiral. This argument starts on the real diagonal
with the two independent sets of odd sources, and continues on the
marked neighborhood wherever the coefficients admit the usual analytic
continuation.

On one sheet write \(\Theta=\operatorname{diag}(\theta_i)\),
\(U_{iI}=\omega_I(x_i)\), \(S_{ij}=S_F(x_i,x_j)\), and
\(W_{ij}=\partial_i\partial_j\log E_C(x_i,x_j)\) for \(i\ne j\).
Here \(W_{ij}\) denotes a kernel entry and is unrelated to the target
polarization \(W\). Put
\[
 a=\frac1{4\pi},\qquad Q=\Theta S\Theta,\qquad K_m=1+a^2WQ.
\]
The odd signs make \(Q\) an ordinary symmetric matrix with even nilpotent
entries. In every surviving product all source labels are distinct.
Smooth integrals between distinct disks are center evaluations by
holomorphy and radial averaging. Diagonal kernel values drop out.

For one real target direction let \(Y\) be the oscillator current with
mean \(2\pi Up\) and covariance \(-W\). Integrating the fermions in
the Schiffer insertion \(\exp(-a\sum_i\theta_i\psi_iY_i)\) gives
\(\exp(a^2Y^{\mathsf t}QY/2)\) by Lemma~\ref{lem:probe-pfaffian}. The sign from
moving the second source past the first fermion accompanies the
fermion contraction \(-S\). Completing the bosonic square and taking
ten real target directions yields the normalized matter insertion
\begin{equation}\label{eq:paired-matter-gaussian}
 \det(K_m)^{-5}
 \exp\left(\frac18\sum_{\mu=0}^{9}(p^\mu)^{\mathsf t}
 U^{\mathsf t}QK_m^{-1}U p^\mu\right).
\end{equation}
The coefficient is \(a^2(2\pi)^2/2=1/8\).
Gaussian completion here is a finite identity in the exterior
algebra. It holds for singular oscillator covariance too, by its
polynomial expansion in \(W\). For a check at degree six, take one
target coordinate, zero mean and \(a=1\). In formal kernel matrices
set \(S_{12}=S_{34}=S_{56}=W_{23}=W_{45}=W_{61}=1\), with entries
determined elsewhere by skew symmetry of \(S\), symmetry of \(W\),
and zero on all other pairs. The only fermion and boson pairings give
\(-1\) on \(\theta_1\cdots\theta_6\). In the determinant the first
two traces vanish, and this coefficient of
\(\operatorname{tr}((WQ)^3)\) is six. The cubic term in
\(-\tfrac12\operatorname{tr}\log(1+WQ)\) gives the same \(-1\).

We identify this exponent independently. If \(h,\sigma\) are the
even and odd components of the ordinary \(A\)-normalized
superholomorphic differentials at the disks, with zero fermionic
\(A\)-periods, the integral equations and their \(B\)-periods are
\cite[(3.7), (3.45)]{DP}
\[
 \sigma=-aS\Theta h,\qquad h=U+aW\Theta\sigma,\qquad
 \widehat\Omega=\Omega+\tfrac i2 U^{\mathsf t}\Theta\sigma .
\]
Only the values preceded by the corresponding source enter this
formula, so it has the same distinct-disk interpretation as
\eqref{eq:paired-matter-gaussian}. Substitution gives
\begin{equation}\label{eq:period-exponent}
 \widehat\Omega-\Omega=-\frac{i}{8\pi}U^{\mathsf t}QK_m^{-1}U.
\end{equation}
Thus at fixed loop momentum the change in the exponent is exactly
\(i\pi p^{\mathsf t}(\widehat\Omega-\Omega)p\) on the left, with the
conjugate convention on the right. Define
\(\widehat\Delta=\widehat\Omega_L-\widehat\Omega_R\), using the ordinary--ordinary blocks in the
chosen fermionic period polarizations. The shared loop integral, with
Lebesgue measure and \(\operatorname{Re}(-i\Delta_0)>0\), is exactly
\begin{equation}\label{eq:common-loop}
 \int_{\mathbb R^{10g}}\exp\left(i\pi \sum_{\mu=0}^{9}(p^\mu)^{\mathsf t}
                   \widehat\Delta p^\mu\right)\,d^{10g}p
             =\det(-i\widehat\Delta)^{-5}.
\end{equation}
Positivity fixes the ordinary Gaussian on the physical diagonal, and
the nilpotent extension is unique. All mixed-sheet contributions to
the logarithm of the test coefficient come from \eqref{eq:common-loop}.

\subsection{Chiral determinants and the moving ghost rows}\label{sec:chiral-moving}

Let \(P^*\) be the one-sheet coefficient in the test state at zero
loop momentum, including ghosts, and \(M^*\) the corresponding
punctured Mumford coefficient in the same frames. Choose auxiliary
cotangent rows \(Y_0\) off all source disks.

\begin{framedlemma}[Framed chiral comparison]
On the one-sheet chart with the stated free-field prescription, the
zero-loop-momentum test block \(P^*\) and the punctured Mumford
coefficient \(M^*\) have the same quotient by their respective
reduced values in the period and Kodaira--Spencer frames.
\end{framedlemma}
\begin{proof}
Lemma~\ref{lem:augmented} identifies the geometric coefficients of
\(\log M^*\) with the two augmented matching determinants in every
positive degree. Indeed an even coefficient with zero body involves
at least two distinct disk parameters. Inverting the split primitive
map with fermionic period rows \(\alpha w\) gives the Cauchy kernel
of Lemma~\ref{lem:probe-pfaffian}. The transfers \(-aW\Theta\) and \(aS\Theta\)
therefore give \(\det(K_m)^{-5}\), the same matter factor as
\eqref{eq:paired-matter-gaussian} at \(p=0\).

Use the ghost matrices \(H,V\) of Section~\ref{sec:separated} for
the kernels annihilated by the \(m|n\) rows \(Y_0\) on the present
sheet. Their local pole calculation applies on every ordinary disk.
The augmented cotangent determinant in these auxiliary rows gives
\(\det(1+a^2H\Theta_2V\Theta)\), where
\(\Theta_2=\operatorname{diag}(\theta_iI_2)\).
On the physical side the vertices in the ghost current are
\(b\gamma/2\) and \(-3\beta\partial c/2-(\partial\beta)c\)
\cite[(4.7)--(4.11)]{DPchiral}. Fix the auxiliary zero-mode constraints
before inverting. Each closed Wick loop alternates a \(bc\) propagator
with a \(\beta\gamma\) propagator. At each second vertex its two
derivatives act on precisely the two legs in \(H_{ij}V_{jk}\).
Equivalently eliminate the commuting \(\beta,\gamma\) pair from
the quadratic source action. The remaining Grassmann \(b,c\) integral
is a determinant with return matrix \(a^2H\Theta_2V\Theta\). Its
linear trace has ordered coefficient \(a^2(H_{ji}V_{ij}-H_{ij}V_{ji})\)
for \(i<j\), fixing the sign. A connected loop with \(k\) returns
has coefficient \((-1)^{k+1}/k\) in its logarithm. This gives the
full determinant including all disconnected products on exponentiation.

\smallskip\noindent\emph{One-sheet comparison in the moving frame.}
Fix the split point and put \(R=\bigwedge_{\mathbb C}(\theta_1,\ldots,\theta_n)\). The unnormalized Schiffer
prescription inserts the total free supercurrent with its standard
coupling, the canonical picture \(-1/2\) at each Ramond ground
state, and the Faddeev--Popov evaluations of the chosen tangent
representatives. We use the split-metric slice with the even
representatives supported outside the odd disks and the odd profiles
fixed in those disks. Equivalently one can use any homogeneous change
of this tangent frame. We now identify the physical domain and those
evaluations with the ones in Lemma~\ref{lem:augmented}.

Write a section of \(F_{\rm cot}\) on an ordinary disk as
\((\beta+\vartheta b)[dz|d\vartheta]^3\). Use the pullback from
the filling to the exterior, so exterior values are \(g_i\) times
interior values on the collar. The pullback of
\((z,\vartheta)\) is \((z-\theta_i q_i\vartheta,\vartheta+\theta_i q_i)\).
Its Berezinian is \(1-\theta_i q'_i\vartheta\). On the two components
its action is therefore
\[
 (\beta,b)\longmapsto
 (\beta+\theta_i q_i b,\quad
 b+\theta_i(q_i\partial\beta+3(\partial q_i)\beta)).
\]
Here and below \(\partial=\partial_z\) in disk coordinates.
Choose a smooth \(\widetilde q_i\) extending \(q_i\) from the collar.
For the unit radial bump replace its polar term \(a/z_i\) by
\(a m_i(|z_i|)/z_i\), where \(m_i\) is the mass enclosed by the
radius; keep the regular part. In the integration convention
\(\partial_{\bar z}(1/z)=2\pi\delta\), this gives
\(2\partial_{\bar z}\widetilde q_i=\chi_i\) for the unit profile,
since \(a=1/(4\pi)\). Put \(\chi=\sum_i\theta_i\chi_i\).
Let \(T_i\) be the displayed pullback with \(q_i\) replaced by
\(\widetilde q_i\). Apply \(T_i\) to the regular filling section
and keep the exterior section. The two values agree on the collar.
The resulting smooth components satisfy
\[
 \partial_{\bar z}\beta=\tfrac12\chi b,\qquad
 \partial_{\bar z}b=\tfrac12\chi\,\partial\beta
                          +\tfrac32(\partial\chi)\beta .
\]
In a disk these equations follow by differentiating \(T_i\);
\(T_i^{-1}\) gives the converse. Products with a second copy of
\(\theta_i\) vanish on that disk. Different disks have disjoint
supports. Global solutions retain all products of distinct parameters.

In the physical component convention take
\(\Phi_0=-\beta,\ \Phi_+=b\), the fixed change obtained by writing
the same cubic Berezinian differential in the odd coordinate
\(-\vartheta\). Use the transformed frames also on the evaluation
spaces. The two equations become
\[
 \partial_{\bar z}\Phi_0=-\tfrac12\chi\Phi_+,\qquad
 \partial_{\bar z}\Phi_+=-\tfrac12\chi\,\partial\Phi_0
                         -\tfrac32(\partial\chi)\Phi_0 .
\]
These are the physical weight-\(3/2\) zero-mode equations in the
split-metric slice \cite[Appendix~B, (B.9)--(B.12)]{DPchiral}.
Equivalently they follow from the two vertices above: integration
by parts in the \(c\) coupling differentiates
\(3\chi\Phi_0\) and subtracts \(2\chi\partial\Phi_0\).
At a canonical Ramond vertex the \(c\) insertion permits a simple
pole of \(b\), and the OPE with \(e^{-\phi/2}\) permits a half-pole
of the physical \(\beta\) field and a half-zero of \(\gamma\).
Thus the antighost domains on the reduction are \(K^2(D),KL\);
the dual ghost domains are \(T_C(-D),L^{-1}\). Both dual domains
have negative degree here. The smoothing maps are the identity on the
whole Ramond cylinders, with the fixed component sign included in
the split frame identification, so the same boundary conditions hold over
\(R\). This constructs an invertible map from the geometric kernel
(the filling and exterior representatives of \(\ker D_\theta\)) onto
the physical zero modes.

It remains to compare the functionals on this kernel. The geometric
pairing is multiplication of the superconformal tangent Hamiltonian
in \(\omega^{-2}(-2\mathcal R)\) by the cotangent section, followed
by the Serre trace. On an ordinary disk, \(f[dz|d\vartheta]^{-2}\)
for even \(f=f(z)\) represents
\(f\partial_z+\tfrac12 f'\vartheta\partial_\vartheta\), and
\(\vartheta q[dz|d\vartheta]^{-2}\) represents \(-qQ/2\)
\cite[Lemma~2.14]{FKP}. In the smooth trivialization the deformation
operator on sections is \(\partial_{\bar z}-
\sum_i\theta_i{\cal L}_{(\partial_{\bar z}\widetilde q_i)Q_i}\).
The Kodaira--Spencer representative is the variation of \(A\) in \(\partial_{\bar z}-A\). Its Hamiltonian in the \(i\)th odd direction is \(-\vartheta\chi_i\), with the disk-to-exterior convention.
In the separated tangent basis the two Serre evaluations are
\[
 \int\mu_a b,\qquad -\int\chi_i\beta .
\]
They are exactly the physical rows \(\int\mu_a\Phi_+\) and
\(\int\chi_i\Phi_0\) of \cite[(3.22)]{DPchiral}. Any simultaneous
choice of the opposite sign for the odd evaluation basis is carried
in the auxiliary and actual frames. General rows follow by graded
linearity. These identities are evaluated on the \emph{moving}
solutions, including their smooth values on a source disk.

For clarity, the tangent pairing just computed also equals the
one in the jet presentation. Take a first-order variation, multiplying
an odd variation by a fresh odd scalar so that the total variation
\(\delta\) is even. On a collar put
\(t_i=(\delta T_i)T_i^{-1}\); it restricts to
\((\delta g_i)g_i^{-1}\). With
\(A_i=(\partial_{\bar z}T_i)T_i^{-1}\) one has the exact identity
\[
          \delta A_i=\partial_{\bar z}t_i-[A_i,t_i].
\]
In the representation on fields this uses Lie derivatives, and in
the tangent complex it is the Dolbeault differential for the
deformed superconformal structure. Pair with a transported holomorphic
cotangent and integrate over the disk. The Lie derivative of their product
Berezinian is a total derivative in the disk variables, with deformation
coefficient supported away from the collar. Compatibility of Lie
derivative with multiplication and the residue trace gives the
boundary integral of the collar tangent paired with the exterior
section, by Stokes' theorem. Equivalently the smooth representative
and the collar cocycle differ by the coboundary of the chosen filling
trivialization. There is no boundary term from a Ramond marking.
In particular differentiating \(g_i\) involves the full logarithmic
derivative, including its term proportional to \(\theta_i(q_i Q_i)^2\)
in the odd tangent. The coboundary identity retains this term.
It proves agreement of the smooth and jet rows at every order and
justifies retaining the smooth evaluator through the contact calculation.

The auxiliary evaluations are outside the source disks and agree under
this identification. On replacing them by \(Y_{\rm KS}\), integration
of the anticommuting \(b\) modes gives the evaluation determinant and
the commuting \(\beta\) delta functions give the inverse determinant.
In homogeneous bases with general entries their combined change is
the Berezinian, as in \cite[(3.23)--(3.26)]{DPchiral}. One can see
the cancellation of the complementary block by integrating the
conjugate fields first with a fixed complement to their zero-mode
constraints. The auxiliary oscillator determinant has already been
computed by the Wick cycles. Only the finite zero-mode evaluations
change. Hence in the notation of \eqref{eq:row-change} the physical
and geometric multipliers are the same:
\[
 J(\theta)=\operatorname{Ber}\!\left[
 (Y_{\rm KS}|_{\ker D_\theta})(Y_0|_{\ker D_\theta})^{-1}\right],
 \qquad {\cal J}(\theta)=J(\theta)/J(0).
\]
The regular smooth filling associated with an element of the finite
jet kernel is recovered from its exterior Laurent section using
\(g_i^{-1}\) and then \(T_i\). Thus a row on this kernel needs no
choice of smooth extension of an arbitrary truncated jet.

To compute this common factor in the jet
term bases set \(\mathcal D_\theta=(D_\theta,Y_0)\) with the mismatch
rows first, and put
\[
 Z_0=\mathcal D_0^{-1}\binom{0}{I},\qquad
 N=\mathcal D_0^{-1}(\mathcal D_\theta-\mathcal D_0).
\]
The columns of \(Z_\theta=\sum_{s=0}^{n}(-N)^s Z_0\) satisfy
\(D_\theta Z_\theta=0\) and \(Y_0 Z_\theta=I\), since \(N^{n+1}=0\).
In particular
\[
 {\cal J}(\theta)=
 \frac{\operatorname{Ber}\bigl(Y_{\rm KS}(\theta)\sum_{s=0}^{n}(-N)^s Z_0\bigr)}
      {\operatorname{Ber}\bigl(Y_{\rm KS}(0) Z_0\bigr)}.
\]
The rows pair the chosen tangent representatives with the lifted
disk and exterior sections. This gives the frame factor from the
split inverse, the single-disk gluing operators and the prescribed
evaluations, in every odd degree. When
rows overlap source disks one keeps the smooth evaluation until
after this step. For instance if the moving odd block in triangular
frames is \(1+F_2+F_4+\cdots\), its quartic contribution to \(\log J\)
is \(-\operatorname{tr} F_4+\tfrac12\operatorname{tr} F_2^2\), including the product of two
half-contact terms evaluated in Section~\ref{sec:three-neutral}.
Lemma~\ref{lem:augmented} computes the canonical section in the
auxiliary frame. The Wick calculation computes the physical block
there with the same primitive and cotangent determinants. The
identification of the moving rows just proved now gives, on one sheet,
\begin{equation}\label{eq:probe-chiral}
 \frac{P^*(\theta)}{P^*(0)}
 =\det(K_m)^{-5}\det(1+a^2H\Theta_2V\Theta)\,{\cal J}(\theta)
 =\frac{M^*(\theta)}{M^*(0)} .
\end{equation}
Both arguments \(0\) in the denominators denote zero odd parameters.
All four chiral coefficients in \eqref{eq:probe-chiral} are at zero
loop momentum.
\end{proof}

\subsection{The ordinary period-matching determinant}

We pair the geometric coefficient with the test state fixed above.
In the enlarged cone of \cite[Sec.~8]{I} the map is represented by
\[
 (z_L,z_R,\lambda)\ \longmapsto\
 (p_Lz_L-p_Rz_R,\ w_Lz_L-\iota\lambda,\ \alpha_Rw_Rz_R).
\]
Here \(p,w\) are ordinary periods and oriented residues. The first
two entries are written for one target plane, with the fixed
complementary exterior duality on the left. For the test projection
the image of \(\iota\) is \(F_L\). Cancelling this column against its
image leaves \(\alpha_Lw_L\) in the second row.

To see which puncture coefficients these quotient rows select, take
one target plane. After parity reversal let \(Z\) be the \(4r\)-by-\(2r\)
matrix of the matched residue inclusion in \(E_L\oplus E_R\), with
all left rows first. In ordered quotient bases put
\(A=\operatorname{diag}(\alpha_L,\alpha_R)\), where each
\(\alpha_a\) has \(r\) rows and \(2r\) columns. These matrices have
even entries. For increasing \(r\)-element subsets \(I,J\) of
\(\{1,\ldots,2r\}\), write \(\alpha_{a,I}\) for the submatrix
of columns \(I\), and \(Z_{I,\,2r+J}\) for the square submatrix with
rows \(I\) followed by rows \(2r+J\). Cauchy--Binet gives
\[
 \det(AZ)=
 \sum_{|I|=|J|=r}
 \det(\alpha_{L,I})\,\det(\alpha_{R,J})\,\det Z_{I,\,2r+J}.
\]
The block form of \(A\) kills every term with a different number of
rows on either sheet. Thus a general quotient evaluates the same
ordered residue minors as a linear combination of coordinate tests.
On the left the duality \(d_a(x)(\lambda)=\lambda\wedge x\) of
Proposition~\ref{prop:matched-criterion} transports each minor to
its complementary test with its exterior sign. In the product over
the five target planes every term has right charge \(q=5r\). Hence
the residue phase \(i^{q-5r}\) is one throughout the sum, and the
Clifford conversion in \eqref{eq:right-charge-conversion} is common
to all terms.

Normalize a chiral form by its ordinary \(A\)-periods \(u\) and
fermionic \(A\)-periods \(\nu=\alpha w z\). Its ordinary \(B\)-periods
are \(\widehat\Omega u+B_\mathrm{odd}\nu\). The scalar primitive augmentation
in these bases carries \((u,b\mid\nu)\), where \(b\) is the freely
added \(B\)-jump, to \((u,\widehat\Omega u+b+B_\mathrm{odd}\nu\mid\nu)\).
This has Berezinian one. Integration from the fixed base point and
differentiation identify these period coordinates with the primitive
endpoint in \eqref{eq:probe-chiral}. The constant is restored independently
on each sheet. This explicitly relates the two scalar frames.

For one target plane the remaining paired matching matrix is
\[
 \begin{pmatrix}
 I&-I&0&0\\
 \widehat\Omega_L&-\widehat\Omega_R&B_{\mathrm{odd},L}&-B_{\mathrm{odd},R}\\
 0&0&I&0\\
 0&0&0&I
 \end{pmatrix}.
\]
The columns are ordered as \((u_L,u_R\mid\nu_L,\nu_R)\), and the
last two rows are the fermionic \(A\)-projections. The parities are \(2g|2r\) in both source and target. Its Berezinian
is \(\det\widehat\Delta\). Indeed subtracting \(\widehat\Omega_L\) times the first row
from the second gives the even diagonal blocks \(I,\widehat\Delta\), and the
odd diagonal is the identity. For a two-term complex in degrees zero and
one in the source-over-target Berezinian convention, the canonical
acyclic section has coefficient the inverse Berezinian of the
differential. Taking all five planes gives \(\det(\widehat\Delta)^{-5}\).
The change to the enlarged cone uses the ordinary intersection pairing
in fixed homology frames and the exact left Lagrangian sequence.
In this sequence the projection of the left graph onto \((u,\nu)\) is the identity.
The complementary ordinary \(B\)-period and \(F_L\) vectors pair with
these coordinates by the fixed intersection and residue forms. Thus
the extra acyclic blocks have constant determinant in these bases.
The remaining Mumford and cotangent identifications are on the two
individual sheets. In particular the coefficient in the specified
frame is
\begin{equation}\label{eq:probe-geometric}
      G_* = k_{\rm fr}\,M_L^*(\zeta)M_R^*(\eta)\det(\widehat\Delta)^{-5}
\end{equation}
with a fixed ordered-frame factor \(k_{\rm fr}\).

Combining \eqref{eq:common-loop}, \eqref{eq:probe-chiral}, and \eqref{eq:probe-geometric}
gives an explicit normalized answer on both sides. Write \(A_a\)
for the middle expression of \eqref{eq:probe-chiral} on sheet \(a\). Then
\begin{equation}\label{eq:paired-unit}
 \boxed{\quad
 \frac{B_*(m,\zeta,\eta)}{B_*(m,0,0)}
 =A_L(\zeta)A_R(\eta)
       \det\!\left(\Delta_0^{-1}\widehat\Delta\right)^{-5}
 =\frac{G_*(m,\zeta,\eta)}{G_*(m,0,0)} .\quad}
\end{equation}
On sheet \(a=L,R\), write \(e_a=(P_a^*/P_{a,0}^*)/(M_a^*/M_{a,0}^*)\)
for the ratio of the normalized chiral test coefficients at zero loop
momentum. Proposition~\ref{prop:matched-criterion} gives \(B_*=fG_*\),
and \(G_{*,0}\) is a unit. Dividing the two normalized coefficients
in \eqref{eq:paired-unit} cancels the common period factor and gives
\(f(m,\zeta,\eta)/f(m,0,0)=e_L e_R=1\) by \eqref{eq:probe-chiral}.
If the reduced physical partition is in the convention
\(B_{*,0}=P_{L,0}^*P_{R,0}^*\det(-i\Delta_0)^{-5}\), set
\(c_a=P_{a,0}^*/M_{a,0}^*\), with the right conjugation incorporated.
In this convention the remaining raw factor is
\begin{equation}\label{eq:paired-normalization}
 C_{g,r}^{LR}=i^{5g}\,c_Lc_R/k_{\rm fr}.
\end{equation}
The explicit phase converts \(\det\widehat\Delta\) to the Euclidean loop
Gaussian. For another reduced normalization \eqref{eq:paired-unit}
still gives the ratio as its value at a reduced point.

\paragraph{Constancy on the reduced pointed spin chart.}
The reduced paired ratio can be treated directly, without assuming
a factorization of the reduced partition. Fix the right sheet and put
two left sources at \(x,y\) in an ordinary patch, with all evaluations
and Ramond points in the exterior. For \(x\ne y\), give the two disks
the respective generators of \(\bigwedge_{\mathbb C}(\alpha,\beta)\).
Fix the ordinary and fermionic period normalizations and a full set
of \(m|n\) independent exterior cotangent evaluations \(Y_0\). Use
these same rows for the physical antighosts. The split augmented maps
of Lemma~\ref{lem:augmented} are invertible in these frames. Since
\(\alpha^2=\beta^2=0\), only transfers between the two disks enter
the mixed logarithmic coefficient. The primitive and cotangent
determinants contribute \(-10a^2 S_F(x,y)W_{xy}\) and
\(a^2(H_{yx}V_{xy}-H_{xy}V_{yx})\), respectively. At zero loop
momentum the matter and ghost Wick contractions in the proof of
\eqref{eq:probe-chiral} give precisely these two terms relative to
the zero-source coefficient. The common loop integral and the geometric
period matching give the same remaining factor
\(\det(\Delta_0^{-1}\widehat\Delta)^{-5}\). This proves the two-disk
case of \eqref{eq:paired-unit} directly in the exterior frames,
\[
 [\alpha\beta]\log(B_*/B_{*,0})=[\alpha\beta]\log(G_*/G_{*,0}).
\]
This calculation requires independent generators on the test base
and applies even when their odd Kodaira--Spencer classes are dependent,
as they necessarily are for \(g=r=1\).

In the collision calculation in
Lemma~\ref{lem:reduced-constant}, the outer-annulus correction
\(V_{2a^2/((x-y)(z-y))}\) is local to the left sheet. All period
and evaluation frames on the outer patch extend across \(x=y\).
The geometric residue is therefore \(2a^2D_y\log G_{*,0}\).
For the paired physical block the supercurrent OPE has the same
simple pole \(T_{\rm ws}(y)/2\), now with the harmonic contribution
included in the stress-tensor expectation. The unnormalized Ward
identity gives the residue \(2a^2D_y\log B_{*,0}\). Equality of the
mixed coefficients for \(x\ne y\) identifies their residues, so every ordinary
\(D_y\) kills \(\log(B_{*,0}/G_{*,0})\). These variations detect
\(H^0(K^2(D))\) by evaluation, including the puncture directions.
The spin root lifts uniquely infinitesimally. Repeating on the right
gives \(df(m,0,0)=0\). Evaluating the resulting constant at the
single reference point gives \(C_{g,r}^{LR}=B_*(s_0)/G_*(s_0)\).
Cross-multiplication gives the calibrated equality for every
polarization without inverting its own component. Finally the fixed conversion
\eqref{eq:right-charge-conversion} transports the raw Clifford
equality to each external chirality projection. This proves
Theorem~\ref{thm:paired-scalar}.

\paragraph{A mixed coefficient of the reference component.}
For \(i<j\), \(k<l\) put
\(L_{ij}=[\zeta_i\zeta_j]\widehat\Omega_L\) and
\(R_{kl}=[\eta_k\eta_l]\widehat\Omega_R\), defined \emph{before} subtracting
the right period. At fixed split even coordinates \eqref{eq:paired-unit}
gives the explicit connected mixed test
\[
 [\zeta_i\zeta_j\eta_k\eta_l]\log(B_*/B_{*,0})
    =-5\operatorname{tr}(\Delta_0^{-1}L_{ij}\Delta_0^{-1}R_{kl}).
\]
The two possible orders in the quadratic term of the trace logarithm
give equal traces. The minus sign in the right period cancels the
minus sign of that quadratic term, leaving the overall factor \(-5\).
This mixed coefficient thus agrees with its geometric value. The
corresponding projected calculation in Section~\ref{sec:projected-test}
also involves the variation of the spinor itself.

\section{Genus one with two Ramond points}\label{ell-full}
\subsection{Elliptic frames and the one-fermion response}

Fix zero external momenta, two canonical Ramond ground states per chiral
sheet, and a spin sector before summation. The noncompact target
translation volume is removed. Write $E=\mathbb C/(\mathbb Z+\tau\mathbb Z)$
and $\omega=dz$ with $A$-period one. The zero $m$ of the section of the
degree-one line bundle $L$ is a midpoint of the two punctures. Take it as origin;
then $p=u$, $q=-u$, $u\notin E[2]$. Changing the midpoint changes the spin
root. Write $x(z)=\wp_\tau(z)$, $X=x(u)$, $y=\wp'_\tau(u)$ and
$Y=\operatorname{Im}\tau$. Fix the local Ramond signs.

\paragraph{Common frames.}
Choose the section $s$ of $L$ with $s^2=dz/(x-X)$ under the square
map, and the chiral matter determinant frame $\lambda=dz/s$ (constant
function and Serre-dual differential for the determinant of $\mathcal O_E$).
Let $\xi$ have linear cotangent $dz\,s$ and put
$\mathfrak b=[d\tau\,du\mid d\xi]$. On the physical side fix translation
by the $c$ zero mode at $q$, use the modular $b$ insertion dual to
$d\tau$, and integrate $p$ in the coordinate $v=p-q=2u$.
Thus $d\tau\wedge dv=2\,d\tau\wedge du$. For the odd ghost take
$\delta(\langle\chi_0,\beta\rangle)$ with
$\langle\chi_0,dz\,s\rangle=1$, and the matter insertion
$\langle\chi_0,T_F\rangle$. Rescaling $\chi_0$ scales these two
insertions reciprocally. With $\int d\xi\,\xi=1$, odd integration
takes $\xi\mathfrak b$ to the specified ordinary form
$d\tau\wedge du$. Order the paired integrations to give $+1$ on
$\xi_L\xi_R$. Use \(J^\mu=B(u_1,\Gamma^\mu u_2)\) on each chiral sheet for the vector response.

\paragraph{Geometric coefficient.}
The two evaluations of $s$ square to $1/y$ and $-1/y$ in residue frames.
The five-species reduced tensor contributes $y^{-5/2}$ in the
$\lambda^5$ frame. Its vector excitation supplies
$c_\beta\sqrt y\,\xi$: the section with first Ramond residue one is
$\sqrt y\,s$, and the linear period is its Serre pairing with
$\chi_0 dz$ \cite[(3.45)--(3.46)]{DP}. This leaves $y^{-2}\xi$
times a constant tensor before applying the Mumford isomorphism.

In these same frames the chiral Mumford map takes
$\lambda^5$ to $c_M y\,\mathfrak b$. To see the dependence on $u$,
fix $\tau$. The split supercurve with odd ideal $\Pi L$ is fixed
and the distribution varies with $(x-X)s^2\partial_z$. Write
$M=\omega_{\mathcal X}^{-2}$ and let $R$ be its Ramond divisor.
In the quotient $M/M(-2R)$ multiplication by $s$ identifies the
two parities. The raw determinant of this exact sequence in fixed
cohomology frames and the resulting quotient frame is constant in $X$:
it is an algebraic unit on the affine $X$-line, since the finite Cartier
quotient remains flat and disjoint from $m$ even at a branch value.
The two quotient layers at each puncture convert the raw frame to
the canonical inverse residue factor. The product for $p,q$ is
$-y^2$ \cite[Lemma~8.11]{FKP}. For Kodaira--Spencer the even cotangent
basis can be taken as $(dz)^2/(x-X),(dz)^2$; replacing
$x(dz)^2/(x-X)$ by $(dz)^2$ has determinant one. The first differential
pairs with the two point velocities as $2\,du/y$, and the second pairs
with $d/d\tau$ by a universal constant. The odd cotangent is $dz\,s$.
The Berezinian Jacobian therefore contributes $1/y$ up to a constant.
The residual unit is constant in $\tau$ as well: use Hodge
Kodaira--Spencer for $d\tau$; both $\lambda^5$ and $y\mathfrak b$ have
weight $-5/2$ under $dz\mapsto k\,dz$, $s\mapsto k^{3/2}s$.
A finite power killing the sign choices descends to a nowhere-zero
algebraic unit on the coarse $j$-line, hence is constant.
We obtain the geometric chiral coefficient
$C_{\rm geom}\,d\tau\wedge du/y$, with ordinary-period and vector
factors extracted.

\paragraph{Physical coefficient.}
Choose disjoint left and right gravitino supports away from the vertices
and spurious zeros; the mixed gravitino contact has empty support.
A ghost-only variation leaves a vanishing same-chirality two-spin block
on that sheet. At the physical supercurrent, one complex fermion has
charges $(-1/2,-1/2,+1)$ at $(p,q,w)$, with four spectator species of
opposite charges at the punctures. In the midpoint trivialization the
active theta function cancels the superghost theta denominator, and
the powers of $E(w,p)$ and $E(w,q)$ cancel. The remaining prime-form
power is $-3/4-1/4=-1$. In the oscillator convention of
\cite[(2.11)--(2.15), (3.8)]{LS}, strip off the constant vector and
supercurrent normalizations. The unit-weight component is
\[
 H(u)=\frac{\theta_1(u)^4}{\theta'_1(0)^4 E(2u)}
     =\frac{\theta_1(u)^4}{\theta'_1(0)^3\theta_1(2u)}
     =-\frac1y.
\]
The two elliptic functions have the same divisor and the same leading
term $u^3/2$ at the origin. The physical chiral form in our common
frame is consequently $-2\,d\tau\wedge du/y$. The oscillator convention
already includes the nonzero-mode partition factors.

\subsection{Recovering the neutral coefficient}\label{sec:one-neutral}
\begin{proposition}\label{prop:one-neutral}
In a connected marked good elliptic chart, with the Ramond, determinant
and ghost frames just specified, the unprojected neutral chiral scalar
at zero external and loop momenta satisfies \(P_1=c_1M_1\). Both
reduced coefficients in the \(\mathfrak b\) frame are constant
multiples of \(y^{-3/2}\), with the branch fixed by the Ramond frames.
\end{proposition}
\begin{proof}
The five geometric evaluations of the chosen section \(s\) give
\(y^{-5/2}\) times a fixed phase. The Mumford image of \(\lambda^5\)
is \(c_My\,\mathfrak b\) by the calculation above. Consequently
\(M_{1,0}=C_M y^{-3/2}\mathfrak b\) for a nonzero constant \(C_M\).

On the physical side select one complex fermion plane and reverse
one spin weight in it. In the local spin-field OPE frames of
\cite[(2.17)--(2.18)]{DP},
\[
 h(z)=\frac{\langle\psi(z)\Sigma^-(u)\Sigma^-(-u)\rangle}
            {\langle\Sigma^+(u)\Sigma^-(-u)\rangle},\qquad
 \lim_{z\to u}(z-u)^{1/2}h(z)=1 .
\]
Both \(h\) and \(s\) are sections of the same degree-one line bundle.
Since \(s^2=dz/(\wp(z)-\wp(u))\), its first residue squares to
\(1/y\), so \(h=\sqrt y\,s\) in these frames. The other four spin
correlators and the reduced oscillator and ghost factors are the
same in the numerator and denominator. The single \(\partial X\)
in the first odd vector response at zero external momenta has only
its harmonic expectation. After removing its loop momentum and the
constant Clifford and supercurrent factors, the ratio of this response
to \(P_{1,0}\) is \(\langle\chi_0,dz\,h\rangle=\sqrt y\).
The ghost-only response vanishes by the unexcited same-chirality
pairing. The response includes the common even conversion \(dv=2\,du\)
and is \(-2/y\) in the frame above. Dividing by \(\sqrt y\) gives
\(P_{1,0}=C_P y^{-3/2}\mathfrak b\), with the constant \(C_P\)
set by the stated physical normalizations. This division uses the
coefficient of the harmonic source; the neutral scalar itself is
evaluated at zero loop momentum.

There is one chiral odd coordinate. An even unit over a complex
\(2|1\) chart is determined by its reduction. Hence the ratio on the
full chart is \(c_1=C_P/C_M\). Independently,
Lemma~\ref{lem:reduced-constant} detects the two reduced elliptic
directions under the ordinary Ward identity.
\end{proof}

\subsection{The paired block after external GSO projection}\label{sec:elliptic-spin-sum}

On the physical diagonal use $d^{10}\ell\,e^{-2\pi Y\ell^2}$ and normalize
the stripped chiral current to $\ell^\mu$. Its unnormalized second
moment is $(2Y)^{-5}\delta^{\mu\nu}/(4\pi Y)$. For a fixed pair of
matching spin roots, multiplying the two chiral forms gives the
stripped worldsheet block
\begin{equation}\label{eq:elliptic-complete}
 \frac{1}{32\pi}\,
 \frac{(J_L\cdot J_R)\,\xi_L\xi_R\mathfrak b_L\mathfrak b_R}
      {Y^6|\wp'_\tau(u)|^2}.
\end{equation}
On odd integration the numerator frame becomes $|d\tau\wedge du|^2$.
In the smooth zero-momentum two-Ramond problem, the geometric block
and the physical block are proportional by a moduli-independent scalar
in each fixed spin and GSO sector. This includes the full dependence
on the two punctures and the external spinors. The two physical
charge components share that scalar. Each sheet has just one odd coordinate; the split and
one-sided terms vanish by same-chirality pairing on an unexcited
sheet. This exhausts the odd expansion on the smooth fixed-spin locus.

\paragraph{The chiral spin sum and the matched-root sum.}
Fix the puncture separation \(v=p-q=2u\). Its four lifts
\(u+a\), \(a\in E[2]\), give the four spin roots. In the continued
chiral frames, after removing the common factors, the equal-weight
sum over the roots is
\[
                 F(u)=\sum_{a\in E[2]}\frac{1}{\wp'_\tau(u+a)}=0 .
\]
Indeed \(F\) is odd and invariant under \(E[2]\), so it descends
through \(u\mapsto 2u\) to an odd elliptic function of \(v\).
The zeros of \(\wp'_\tau\) at the three nonzero half-periods are
simple. Thus the descended function has at most a simple pole at
\(v=0\) and is regular elsewhere. Its residue there must vanish.
It is therefore constant, and oddness gives zero.

After odd integration the chiral differential \(d\tau\wedge du\)
is common to all four lifts, since \(d\tau\wedge du=
\tfrac12 d\tau\wedge dv\). Summing the two roots independently with
equal chiral weights on the physical diagonal gives the factor
\(F(u)\overline{F(u)}=0\). Summing \eqref{eq:elliptic-complete}
over matching roots instead gives the factor
\[
                    \sum_{a\in E[2]}
                        \frac{1}{|\wp'_\tau(u+a)|^2}.
\]
This sum is strictly positive for distinct punctures. Both statements
concern the scalar factors multiplying the common external tensor
\(J_L\cdot J_R\).

\paragraph{Independent collision check.}
At $u=1/2$ use $v'=2u-1$. The coefficient of
$d\tau\wedge dv'/v'$ in the stripped physical form is
\[
 -\frac{2}{\wp''(1/2)}
 =-\frac1{(e_1-e_2)(e_1-e_3)}
 =-\frac{\theta_2(0)^4}{\theta'_1(0)^4},
 \qquad e_1=\wp(1/2),
\]
where $e_2,e_3$ are the other two branch values, and the theta
arguments have period one. The direct spin-field collision gives the
same signed even-spin oscillator factor: $\theta_1(1/2)=\theta_2(0)$
and $\theta_1(1+v')=-\theta'_1(0)v'+O(v'^3)$. The geometric form has
coefficient $C_{\rm geom}/\wp''(1/2)$. Hence the collision checks
the Jacobian, sign and spin dependence but leaves the same overall
comparison. An independent absolute calibration requires, for instance,
the normalized two-Ramond--one-NS sphere vertex and the one-loop NS
current trace contracted with the inverse intermediate-state metric,
together with their identification in the algebraic sewing frame.
The NS Mumford clutching theorem compares maps of algebraic line bundles up to
sign \cite[Theorem~C]{FKP}. It supplies no physical vertex normalization.
We fix the physical sphere vertex by the BPZ and OPE conventions
above. Comparing the resulting sewn normalization with the
independently inherited algebraic determinant frame would require a
numerical identification of the sewing maps in those frames.
The numerical factor in
\eqref{eq:elliptic-complete} is therefore fixed for the stripped
conventions above. Equality to that absolute factor in the inherited
geometric conventions has not been established.

\section{Genus two with two Ramond points}\label{sec:two}
\subsection{The neutral chiral scalar}\label{sec:two-neutral}
\begin{theorem}\label{thm:two-neutral}
On a connected marked good genus-two chart with the period, Ramond and
antighost frames of Section~\ref{sec:endpoints}, let \(P_2,M_2\) be
the neutral unprojected chiral coefficients at zero external and loop
momenta. Assume the ordinary unnormalized conformal Ward identity.
Then \(P_2=c_2M_2\) for a single nonzero complex constant. This holds
on the full chiral chart, also in even super-period coordinates with
the same lifts of the two punctures.
\end{theorem}
\begin{proof}
Here \(h^0(K^2(D))=5\) and \(h^0(KL)=3\). Choose three ordinary
centers \(x_i\) whose evaluations are independent on \(H^0(KL)\)
and smooth radial unit gravitinos \(\chi_i\) in disjoint disks about
them. Choose five even Schiffer representatives outside the disks.
There are enough such representatives because a quadratic differential
vanishing throughout an open set vanishes identically. Hold the
reduced metric independent of \(\theta\) and the odd profiles fixed
as the even coordinates vary on their supports. Thus the physical
antighost frame is
\(\prod_{a=1}^5\langle\mu_a,b\rangle\,
\prod_{i=1}^3\delta(\langle\chi_i,\beta\rangle)\).
The two-disk calculation \eqref{eq:pair-aux} already includes the
oscillators, the period rows and all auxiliary ghost rows. We evaluate
the change to these three actual odd rows.

Let \(h_p\in H^0(KL)\) satisfy \(h_p(x_i)=\delta_{pi}\). Write
\(L_\chi\) for the three smooth rows and
\(G_\beta^x=(1-h\,\mathrm{ev}_x)G_\beta^Y\).
Equation~\eqref{eq:row-change} requires the matrix of \(L_\chi\) on
the moving auxiliary-normalized modes. Concretely, one can extend
a smooth row to a trial exterior section by taking the regular part
of \(g_i^{-1}w\) and transporting it into the smooth gravitino gauge
on that disk. The smooth primitive of the radial bump has the specified
Schiffer principal part on the outer annulus. On matched sections
this prescription evaluates the actual cotangent; any change of
extension factors through the mismatch map \(D\) and leaves the
augmented Berezinian unchanged. To quadratic order, if \(U\)
takes \(\beta\) to \(b\) and \(T\) takes \(b\) to \(\beta\), these
columns have \(b=Uh\) to first order and \(\beta=h+TUh\) to second
order. The even rows are held fixed. The odd block of the evaluation
Berezinian therefore contributes \(-\operatorname{tr}(L_\chi TUh)\).
Equivalently this replaces \(G_\beta^Y\) on a return by
\((1-h L_\chi)G_\beta^Y\). The same elimination of commuting ghost
zero modes changes the physical contraction.

In disk \(i\) write \(z=x_i+\xi\) and let \(m_i(r)\) be the mass of
\(\chi_i\) inside radius \(r\). Angular integration of the Cauchy
pole gives \(-m_i(|\xi|)/\xi\) for its smooth row and \(-1/\xi\)
for its center row. For \(t\) in a distinct disk this gives
\[
 ((1-h L_\chi)G_\beta^Y)(t,z)
       =G_\beta^x(t,z)-h_i(t)(1-m_i(|\xi|))/\xi .
\]
At \(t=x_j\), \(j\ne i\), the value is zero. Its \(t\)-derivative
has pole \(h_i'(x_j)m_i(|\xi|)/\xi\). For a multiplier holomorphic
in \(z\), the constant term of the regular part gives the center value,
and the first derivative of the multiplier gives the average
\(\int_0^1m\,dm=1/2\). More generally, for \(l\ne i,\ j\ne i\)
define in these coordinate frames
\begin{equation}\label{eq:contact-D}
 D_{lij}=G_b(x_i,x_j)\operatorname{FP}_{z=x_i}
             \partial_1G_\beta^x(x_l,z)
       +\tfrac12\partial_1G_b(x_i,x_j)h_i'(x_l).
\end{equation}
The finite part is taken on the kernel before multiplication. Only
the derivative leg in \(H_{ij}V_{ji}\) survives the smooth projection,
with coefficient \(2\). In the actual Kodaira--Spencer frame
Lemma~\ref{lem:augmented} and the ordered Wick contraction now give
\begin{align}
 Q_{ij}
 &=[\theta_i\theta_j]\bigl(\log T_2+\log T_3-2\log T_1\bigr)_{\rm endpoints}
   =[\theta_i\theta_j]\log P_2 \notag\\
 &=-10a^2 S_{ij}W_{ij}-2a^2(D_{jij}-D_{iji}),\qquad i<j .
 \label{eq:quadratic-neutral}
\end{align}
Here the logarithm of the torsion product is taken after the period
and cotangent identifications of Lemma~\ref{lem:augmented}. The second
summand in \eqref{eq:contact-D} is the finite antighost contact.

All three pairs have now been tested in a single frame. The ratio is
even and three odd generators support only degrees zero and two in
an even function. Consequently \(P_2/M_2=P_{2,0}/M_{2,0}\) at fixed
even coordinates. Lemma~\ref{lem:reduced-constant} says that this
body is constant in all five even directions, including the two
puncture directions. Finally, if
\(\widehat m^a=m^a+\sum_{i<j}A^a_{ij}\theta_i\theta_j\), the Jacobian
of the common density cancels in the ratio. The only possible shift
of its log coefficient is
\(-\sum_a A^a_{ij}\partial_a\log(P_{2,0}/M_{2,0})=0\).
This proves the assertion in both indicated slices.
\end{proof}

\subsection{Loop momentum and the first mixed response}\label{sec:harmonic}

Consider two R punctures, no NS punctures, and a good reduced matched
pair in genus $g\geq1$. With zero external momenta we isolate the term
from one matter supercurrent $\psi^\mu\partial X_\mu$ on each side
and the shared bosonic loop momentum. This is a contribution to a
fixed-spin integrand, before the physical spin sum.

Choose normalized holomorphic one-forms $\omega_{a,I}$ and a generator
$s_a$ of $H^0(L_a)$ on side $a=L,R$. The latter space has dimension
one by Riemann--Roch. Write
\[
 b_{a,I}=\langle\chi_a,\omega_{a,I}s_a\rangle,\qquad
 \chi_a\in H^1(L_a^{-1})
\]
for Serre pairing with the odd deformation, including its Grassmann
parameter. It is important to use a frame for $s_a$ consistently on
both the period and the spin-field sides. The variation of the ordinary
$B$-period of the $A$-normalized odd form is proportional to this
vector by the two-Ramond cup-product calculation of \cite{I}. The constants include the chosen normalizations of the
supercurrent, odd coordinates and right Ramond residue.

Here is the independent matter calculation. As a function of the extra
insertion $z$, the fixed-spin chiral block
$\langle\psi^\mu(z)S_{u_1}(p_1)S_{u_2}(p_2)\rangle$
is a section of $L$ tensored with the fixed fibers of the external line bundles. The fermion
has weight $1/2$, the chosen spin monodromy off $D$, and at most the
allowed half-pole at each R puncture by its OPE. Equivalently this
follows from the two-spin, one-fermion formula of \cite{HS}. For two
equal-chirality external states the unique vector intertwiner therefore
makes this section a scalar multiple of
$s(z)B(u_1,\Gamma^\mu u_2)$. The scalar can depend on the fixed spin
curve and trivializations, but is independent of $z,\chi$ and the loop
momentum. At fixed loop momentum the harmonic part of $\partial X^\mu$
is proportional to $\sum_I p_I^\mu\omega_I$. The resulting source is
proportional to $\sum_I b_I p_I^\mu J_\mu$, with $J_\mu=B(u_1,\Gamma_\mu u_2)$.

Write $\Delta=\Omega_L-\Omega_R$ including conjugation in the right
period matrix. With Gaussian density
$\exp(i\pi\sum_{I,J}\Delta_{IJ}p_I\cdot p_J)$ use a Euclidean target
contour and $\operatorname{Im}\Delta>0$ initially, as in chiral
splitting \cite{DH}. Integration by parts gives the normalized covariance
\[
 \langle p_I^\mu p_J^\nu\rangle=
 -\frac{1}{2\pi i}(\Delta^{-1})_{IJ}\eta^{\mu\nu}.
\]
In particular it is positive on the real diagonal. Thus with sources
written in left-before-right order the scalar and target contractions
in this term are
\[
 -\frac{1}{2\pi i}(b_L^t\Delta^{-1}b_R)\,J_L\cdot J_R
\]
times the two chiral source normalizations (including their ordering
convention). At genus one the entire dependence on the two odd parameters
in this contraction is $b_Lb_R/(\tau_L-\tau_R)$. On the real diagonal
the denominator is $2i\,\operatorname{Im}\tau$. This supplies a
worldsheet calculation of the dependence on the odd directions in the geometric parameter $t$ of \cite{I}.

One can also check the target contraction without choosing physical
chiralities. In the exterior basis of \cite{I} the geometric tensor is
$F_t=\bigwedge_a(x_a+t w_a)\wedge\bigwedge_a(z_a+t y_a)$, where
$x_a,z_a$ span the two occupied five-planes and $y_a,w_a$ are their
hyperbolic partners. If $x^a,z^a$ are the coordinate duals, then
\[
 F'_0=\sum_a(\varepsilon_{w_a}\iota_{x^a}
                 +\varepsilon_{y_a}\iota_{z^a})F_0 .
\]
Indeed differentiating the exterior power extends the one-particle
replacement $x_a\mapsto w_a,\ z_a\mapsto y_a$ as a derivation.
Its two terms are the two polarized parts of a vector contraction.
For example take the left Clifford operators in the complementary
residue direction to be $\varepsilon_{y_a},\iota_{x^a}$ and the
right ones to be $\varepsilon_{w_a},-\iota_{z^a}$, the minus sign
coming from the difference quadratic form. Pair the two vector
indices, placing the right operator first, and use odd anticommutation.
The resulting operator is the displayed derivative. Thus this calculation
checks both neighboring charge components and the inverse-period
matrix in the Gaussian contribution. The calculation of the
normalized projected coefficient in Section~\ref{sec:projected-test}
also includes the superghosts and transports their evaluations to
the same cotangent frame.

\subsection{The quartic harmonic contribution}
The shared-momentum calculation can be done to every order in these
linear sources. Write $U^\mu=\sum_I b_{L,I}p_I^\mu$,
$V^\nu=\sum_I b_{R,I}p_I^\nu$, $t_b=b_L^t\Delta^{-1}b_R$ and
$c_0=-1/(2\pi i)$. For Grassmann-valued $b_L,b_R$ keep the external
source order as displayed. Wick's rule gives
\[
 \left\langle U^{\mu_1}\cdots U^{\mu_j}
                 V^{\nu_1}\cdots V^{\nu_k}\right\rangle
 =
 \begin{cases}
  0,& j\ne k,\\[2pt]
  (-1)^{k(k-1)/2}(c_0t_b)^k
       \det\big(\eta^{\mu_i\nu_l}\big)_{i,l=1}^k,&j=k .
 \end{cases}
\]
Indeed a pairing internal to either side contains
$b_a^t\Delta^{-1}b_a=0$ by symmetry of $\Delta^{-1}$.
In a fully cross-paired term, interleaving the right sources with the
left ones gives $(-1)^{k(k-1)/2}$ and matching them by a permutation
gives its sign. In particular the $(2,2)$ harmonic moment is exactly
\[
 -(c_0 t_b)^2
    (\eta^{\mu_1\nu_1}\eta^{\mu_2\nu_2}
     -\eta^{\mu_1\nu_2}\eta^{\mu_2\nu_1}).
\]
It vanishes identically in genus one and can be nonzero from genus
two onward if both period-source vectors have two independent odd
components. For instance in a diagonal two-dimensional period block,
$t_b=d_1\eta_1\widetilde\eta_1+d_2\eta_2\widetilde\eta_2$ gives
$t_b^2=-2d_1d_2\eta_1\eta_2\widetilde\eta_1\widetilde\eta_2$.
This predicts the antisymmetric target contraction and the same genus
threshold as the quartic term of \cite{I}. These harmonic moments are contributions to the expansion of the
full block. Section~\ref{sec:paired-scalar} includes the fermionic
nonzero modes, ghost terms and the moving evaluation frames. We next
isolate a quartic relation that also admits a direct product proof.

\subsection{A genus-two comparison independent of the common scalar}
Corr\^ea--Donagi--Noja \cite[Theorem~A and Section~5.1]{CDN} determine
the charge support and its initial odd bidegrees. For two Ramond punctures,
a sector of charge $q$ occurs precisely when $d=|q-5|\leq\min(g,5)$.
Its initial class in bidegree $(d,d)$ is then nonzero at every good
reduced pair. In genus two the charges are $3,4,5,6,7$. Both extreme
sectors are therefore accessible on a slice with two odd parameters on
each side.

To specify a coefficient for comparison with the physical correlator,
use the exterior frame of $F_t$ above. When reading a spinor coefficient,
first undo the complementary exterior duality and charge phases of
\cite{I}. For $I\subset\{1,2\}$ let $A_I$ be the coefficient of the
ordered wedge obtained from $x_1\wedge\cdots\wedge x_5\wedge
z_1\wedge\cdots\wedge z_5$ by replacing $x_a$ in its original position
by $w_a$ precisely for $a\in I$. The order of these slots fixes the
exterior signs. By the two-Ramond normal form
\cite[Section~5.1]{CDN}, $A_I=A_\varnothing t^{|I|}$ as sections of the
common determinant line bundle in these frames. In particular,
\begin{equation}\label{eq:quartic-coefficient-test}
 A_\varnothing A_{\{1,2\}}=A_{\{1\}}A_{\{2\}} .
\end{equation}
In the specified residue frames this is an equality of sections of the
tensor square of the common scalar line bundle. On a detecting slice of \cite[Corollary~9.3]{CDN}
write $t_{1,1}=\sum_{i,j=1}^2 M_{ij}\zeta_i\eta_j$ with $\det M\ne0$.
Then $A_\varnothing$ is a unit in a local frame and
\[
 \frac{A_{\{1,2\}}}{A_\varnothing}
     =-2\det(M)\,\zeta_1\zeta_2\eta_1\eta_2 .
\]
The minus sign comes from interchanging $\eta_j$ and $\zeta_2$.
This specialization uses the initial $(1,1)$ part of $t$ because all
higher terms in $t^2$ vanish on the four-parameter slice.

\paragraph{The two invariant tensors.}
The Ward identities of \cite{I} preserve the parity of total exterior
degree. Here the balanced charge is five. The no-replacement and
double-replacement coefficients have odd charges five and seven.
The two single replacements both have even charge six. In the
two-Ramond normal form the first invariant contains the even powers
of $t$ and the second contains the odd powers. Multiplying the
odd-charge tensor by $u$ and the even-charge tensor by $v$ multiplies
the two sides of \eqref{eq:quartic-coefficient-test} by $u^2$ and
$v^2$, respectively. Thus the identity tests a relative normalization
whenever the two species of coefficient are compared. It is invariant
under a common unit and under reversing the sign of either tensor.

\paragraph{The product calculation before the GSO projection.}
Fix the worldsheet supergeometry, the spin structure on each side,
and the ghost insertion prescription. Work locally at zero external
momentum in the flat ten-dimensional theory, before odd integration
and spin summation. In a gauge in which the background and antighost
insertions are independent of the matter fields, group the ten free
matter superfields into five orthogonal real two-planes. In a
graded product frame for the Ramond ground states, choose two planes,
labelled 1 and 2, with an unchanged or a replaced external component
in each. Order the tensor factors by planes and include the corresponding
Koszul signs in the definition of the external components. This is
the product of spin systems used on the reduction in \cite{HS}.
The change of residue direction in the exterior description above
acts one target basis vector at a time.

The flat matter action on a fixed background is a sum of five actions:
the target metric contracts two fields in the same plane. This also
applies to the term bilinear in the two gravitinos in the component
Type II action \cite[Section~3]{WittenII}. With the same
regularization in each plane, the generating functional of product
insertions is the product of the five generating functionals. This
is a statement at fixed odd parameters. Its expansion automatically
includes products of supercurrent insertions in distinct planes.
A connected supercurrent collision from contracting fields requires
both contracted fields to belong to one plane. Supercurrent insertions
from different planes have regular mutual OPE. Ghost contributions
belong to the common ghost functional for these canonical ground-state
vertices in the same picture.

Let $h_a$ and $k_a$ denote the full one-plane matrix elements in the
unchanged and replaced components of plane $a$, respectively.
They include oscillator contractions, determinant factors, and local
contact terms. Let $G$ include the three spectator planes and ghosts.
For coefficients $B_I$ in this ordered product frame the path integral
gives
\[
 B_\varnothing=G h_1h_2,\quad B_1=G k_1h_2,\quad
 B_2=G h_1k_2,\quad B_{12}=G k_1k_2 .
\]
The entries here are even: a replacement changes a left and a right
degree together. Consequently
\[
 B_\varnothing B_{12}-B_1B_2=0
\]
over the local superbase. No value of a one-plane Green function or
ghost determinant is needed to compute this difference.
This gives the quartic relation directly for the complete product-frame
matrix elements. The comparison with \(A_I\) uses the Ramond vertex
cocycles, residue frames and parity conversion of
Proposition~\ref{prop:matched-criterion}. Under separate rescalings
\(u,v\) of the two parities, the four-odd test detects
\(u_{\rm red}^2-v_{\rm red}^2\) wherever the quartic coefficient is
nonzero. Theorem~\ref{thm:paired-scalar} controls the common scalar
in every odd degree under its local hypotheses.

\paragraph{Physical external states.}
In the standard $-1/2$ picture the two physical Ramond ground states
on a given chiral sheet have the chirality selected by its GSO
projection \cite{HS,WittenII}. Thus the two exterior degrees at the
punctures have the same parity and their sum $q$ is even. This reasoning
applies separately on the two sheets, including when their chosen
chiralities differ. For the two-Ramond genus-two tensor, the surviving
candidate charges from \cite{CDN} are four and six. The projectors
remove both the charge-five and the charge-seven entries of
\eqref{eq:quartic-coefficient-test}. This external-state restriction
applies with the full worldsheet action. The product identity before
projection consequently gives no quartic identity of the four stated
coefficients within a single physical GSO block. In particular one
cannot set the projected-out coefficients to zero in that identity
and infer that the product of the physical charge-six coefficients
vanishes. A comparison internal to the physical block can use the
mixed $(1,1)$ response in charges four and six with the same external
vertex and ghost conventions.

\subsection{The physical charge-four and charge-six responses}
Fix a good split genus-two surface, two Ramond ground states in the
canonical picture on each sheet, zero external momenta, and fixed spin
structures before the spin sum. Work on the reduced diagonal with
independent chiral odd tangent vectors. In this paragraph $[\,]_{1,1}$
means the initial coefficient, prior to odd integration. The two physical
charges allowed here by \cite[Section~5.1]{CDN} belong to the same
even-charge invariant. Choose the same target Clifford and Ramond frames
on the two sides of the comparison, including the right residue phase
of \cite{I}.

For external spinors $u_{a,1},u_{a,2}$ of the selected chirality, set
$J_a^\mu=B_a(u_{a,1},\Gamma^\mu u_{a,2})$.
The split two-spin block on either sheet is zero: the dual of a
half-spin representation in dimension ten has the opposite chirality.
The block with one matter fermion has the unique vector intertwiner
$J_a^\mu$, times $s_a(z)$ and a scalar in the external determinant
frames \cite[(3.13), $n=1$]{HS}. In particular the scalar is common
to all ten vector components. This uses the fixed GSO chirality at
each vertex, so the two scalar normalizations available to the
unprojected parity tensors do not enter this comparison separately.

For the mixed derivative take gravitino representatives on disjoint
disks on opposite sheets of the reduced diagonal, away from the
vertices and in a regular local ghost gauge. One can represent any
given odd tangent class in an open disk: by Serre duality the
annihilator of the image of the supported representatives consists of
holomorphic dual sections vanishing on that disk, hence is zero.
The local mixed gravitino contact term has empty support in this
calculation. Ghost-only variations, and a ghost variation on one side
with a matter insertion on the other, leave a vanishing split two-spin
block on at least one sheet. Nilpotent variations of a common scalar
prefactor multiply zero lower-order physical blocks. The surviving
term has one matter supercurrent on each sheet. For distinct insertion
points the prime-form part of the scalar Green function has zero
mixed derivative $\partial_z\bar\partial_w$; its distributional
contact is supported on $z=w$. The remaining harmonic pairing is
precisely the loop-momentum covariance above, in the same current
normalization. This follows equivalently by differentiating the
prime-form and Abel-integral expression for the Green function
\cite[(3.24)]{Basu}. The chiral fermion nonzero modes are already
included in the two-spin, one-fermion correlator. The source phases can be followed in this mixed coefficient. Write
\(f=\psi_{\rm OPE}\) and \(Y=\partial x\) (with the right derivative
on the right sheet). For a disk on either side the two insertions
\(-a\theta\Psi Y\), expressed in the positive-pole Clifford fields,
are \(+ia\zeta f_LY_L\) and \(-ia\eta f_RY_R\).
Putting both odd parameters first gives
\(-a^2\zeta\eta\, f_L f_RY_LY_R\).
The two harmonic means in Section~\ref{sec:paired-scalar} have
opposite signs, so their contraction gives
\(-(2\pi)^2c_p\,\omega_L^{\mathsf t}\Delta_0^{-1}\omega_R\)
per matched target index, where \(c_p=-1/(2\pi i)\).
Consequently the signed multiplier of the ordered, positive-pole
two-fermion matrix element is
\(+(2\pi a)^2c_p\,\omega_L^{\mathsf t}\Delta_0^{-1}\omega_R\).
The same multiplier accompanies the charge-four and charge-six
terms. On a single left sheet the two \(+ia\)'s and the source
interchange instead give \(+a^2S_{ij}Y_iY_j\) in the transverse
test. Contracting the oscillators gives \(-10a^2S_{ij}W_{ij}\)
in ten dimensions, with the sign in \eqref{eq:pair-aux}.
In the reduced frames the full first mixed response is
\[
 [\mathcal A_{\rm GSO}]_{1,1}
 =\mathcal N\left(-\frac{1}{2\pi i}\right)
    (b_L^t\Delta_0^{-1}b_R)\,J_L\cdot J_R ,
 \qquad \Delta_0=\Omega_L-\Omega_R
\]
in the reduced frames, with the conjugation convention above.
Here $\mathcal N$ includes the two spin-field and supercurrent
normalizations and the common scalar measure and ghosts. It may
depend on the reduced moduli. The statement concerns the fixed-spin
block on this good locus.

To read off the two charges, write the target vector space as
$V\oplus V^\vee$ with dual isotropic frames $e_j,e^j$. The vector
contraction is
\[
 \sum_{j=1}^5
 \bigl(J_L(e_j)J_R(e^j)+J_L(e^j)J_R(e_j)\bigr).
\]
In the ordered exterior convention used for $F'_0$, the corresponding
two operators are
\[
 D_4=\sum_j\varepsilon_{y_j}\iota_{z^j},
 \qquad D_6=\sum_j\varepsilon_{w_j}\iota_{x^j}.
\]
Indeed $D_4$ removes a right slot and $D_6$ adds one. In the first
term the minus from the right contraction is canceled when it is
moved past the left exterior multiplication. Applying complementary
duality and the fixed GSO projector gives the charge tensors from
$D_4F_0$ and $D_6F_0$ with the same coefficient, exactly as in the
linear term of $F_t$. Equivalently, in the selected chiralities each
chiral geometric insertion is a vector intertwiner acting on the
split chiral singlet. Its single normalization multiplies both
polarized components. This proves equality of the relative sign and
magnitude at bidegree $(1,1)$. It compares the completed charge
components, with the factors $i^{q-5}$ of \cite{I} included.
The first mixed entry calibrates one common factor in this parity.
Section~\ref{sec:projected-test} tests the same calibration at the
top odd coefficient.

\subsection{The physical top coefficient in the period frame}\label{sec:physical-top}
For a projected polarization choose opposite weights in four planes
and two weights \(-1/2\) in the active plane on one sheet. On the
other sheet choose dual vector components with \(J_L\cdot J_R\ne0\).
At fixed spin a single chiral sheet then starts in odd degree one.
Use three radial source disks on each sheet as in the proof of
Theorem~\ref{thm:two-neutral}, with disjoint supports for the two sets
on the reduced diagonal. This removes the local left--right gravitino
contact in this slice. Write \(d_{iI}=s(x_i)\omega_I(x_i)\), where
\(\omega_I\), \(I=1,2\), have unit \(A\)-periods. The linear chiral
coefficient of \(J\cdot p_I\) in the reduced density is \(N d_{iI}\).
The one-fermion section \(s\) and density \(N\) must use reciprocal
frames; their product is the observed first response. An explicit
choice for both is given in Appendix~\ref{app:top-density}.

For each \(i<j\), let \(k\) be the complementary index,
\(\epsilon_{ijk}=\operatorname{sgn}(i,j,k)\),
\(d^S_{ij}=\epsilon_{ijk}S_{ij}s(x_k)\), and
\(d^S_*=\sum_{i<j}d^S_{ij}\). At cubic odd order, strip the harmonic
Gaussian and let \(U_I\) be the coefficient of \(J\cdot p_I\) at
fixed \((\widehat\Omega_{11},\widehat\Omega_{12},\widehat\Omega_{22},
u^*,v^*)\), using identical split lifts for the two puncture coordinates.
The physical Wick calculation gives
\begin{align}
 M_I^{\rm osc}&=-a^2\sum_{i<j}W_{ij}\omega_I(x_k)(d^S_*+9d^S_{ij}),
 \notag\\
 Q_I^{\rm gh}&=-2a^2\sum_{i<j}\epsilon_{ijk}(D_{jij}-D_{iji})d_{kI},
 \notag\\
 U_I&=N(M_I^{\rm osc}+Q_I^{\rm gh})
 -\sum_{i<j}\epsilon_{ijk}\sum_{b=11,12,22}
                \partial_b(A^b_{ij}N d_{kI}),\label{eq:physical-U}\\
 A^{IJ}_{ij}&=-\frac{i}{8\pi}S_{ij}
   \bigl(\omega_I(x_i)\omega_J(x_j)+\omega_J(x_i)\omega_I(x_j)\bigr).
 \notag
\end{align}
Here \(a=1/(4\pi)\) as in \eqref{eq:pair-aux} and \(D_{lij}\) is
\eqref{eq:contact-D}. To see the first line, the vector part of
the three-fermion block is
\(-\sum_{i<j}d^S_{ij}\eta^{\mu_i\mu_j}J^{\mu_k}\) in units of
the one-fermion normalization. Subtract its OPE poles. The remainder
is holomorphic in each variable and hence is a multiple of
\(s(x_1)s(x_2)s(x_3)\) with an alternating target tensor. Its
metric traces vanish, as does its contraction with three harmonic
currents in the span of \(p_1,p_2\). An oscillator pair at \(i,j\)
therefore sees one trace ten and two traces one, giving \(d^S_*+9d^S_{ij}\).
The ghost pair leaves the third linear source and has precisely the
smooth contact of \eqref{eq:quadratic-neutral}.

The last line of \eqref{eq:physical-U} is the coefficient of
\(\theta_i\theta_j\) in \(\widehat\Omega-\Omega\)
\cite[(3.46)]{DP}. Its contribution to \(i\pi p\widehat\Omega p\)
accounts for the otherwise cubic polynomial in the harmonic momenta.
Changing even coordinates in the density gives both
\(-A^b_{ij}\partial_b(Nd_{kI})\) and
\(-(\partial_b A^b_{ij})Nd_{kI}\) in the displayed divergence.
The \(12\) derivative is taken once, at fixed puncture lifts.
In particular, it differentiates the ghost evaluation determinant as
well as the matter factor.

Put \(c_p=-1/(2\pi i)\), \(Z_p=\det(-i\Delta_0)^{-5}\),
\(\Delta_0=\Omega_L-\Omega_R\) with physical right conjugation, and
\(V_{R,jI}=N_Rd_{R,jI}\). With left odd generators first, Gaussian
contraction gives
\begin{align}
 \binom{B_{123,1}}{B_{123,2}}
 &=Z_p c_p(J_L\cdot J_R)
 \begin{pmatrix}V_{R,11}&V_{R,12}\\V_{R,21}&V_{R,22}\end{pmatrix}
 \Delta_0^{-1}\binom{U_{L,1}}{U_{L,2}},\label{eq:physical-entries}\\
 B_{123,123}
 &=Z_p c_p(J_L\cdot J_R)\,U_L^{\mathsf t}\Delta_0^{-1}U_R .
 \label{eq:physical-top}
\end{align}
The subscripts record the ordered odd directions on each sheet.
The extracted Gaussian contributes only its second moment to these
entries. We now compute the projected geometric minor with the same
five even coordinates, ghost rows and polarization.

\subsection{Direct comparison of the projected top coefficient}
\label{sec:projected-test}

We compute \(G_{123,123}\) independently of
Theorem~\ref{thm:paired-scalar}. We use the bidegree-\((1,1)\)
normalization and the reduced neutral comparison of
Theorem~\ref{thm:two-neutral}. Order the odd parameters as
\(\zeta_1,\zeta_2,\zeta_3,\eta_1,\eta_2,\eta_3\) and keep the
nonzero vector contraction of Section~\ref{sec:physical-top}.

\paragraph{The projected residue minor.}
Write \(\beta_a\) for the two-entry column of ordinary \(B\)-periods
of the fermionic \(A\)-normalized form on sheet \(a=L,R\).
Use the hyperbolic frames of Corr\^ea--Donagi--Noja
\cite[(2.3)--(2.4) and Section~5.1]{CDN}, with \(q_a(e_a,f_a)=1\)
and \(w_R=iw_R^{\rm raw}\). With the right residue basis held fixed,
the generator normalized by \(w_R\) has period column
\(\beta_R=-i\beta_R^{\rm raw}\). A form with \(A\)-coordinates
\((x,\nu_a)\) has ordinary \(B\)-periods
\(\widehat\Omega_a x+\beta_a\nu_a\) and residues
\[
 w_a(x,\nu_a)=e_a\nu_a+\gamma_{\rm res}f_a\beta_a^{\mathsf t}x,
 \qquad \gamma_{\rm res}=(2\pi i)^{-1}.
\]
The factor \(\gamma_{\rm res}\) comes from the ordinary intersection
pairing on both sheets. For one residue pair the
isotropic direction has slope \(+i\) or \(-i\) in oriented frames.
The roots are simple so the normalized hyperbolic frame can be
held fixed. Matching ordinary periods gives
\[
 x=\widehat\Delta^{-1}(\beta_R\nu_R-\beta_L\nu_L),\qquad
 t=\gamma_{\rm res}\,\beta_L^{\mathsf t}\widehat\Delta^{-1}\beta_R .
\]
In particular the \(f_R\) row of the matched residues is \(t\nu_L\).
Indeed \(\beta_R^{\mathsf t}\widehat\Delta^{-1}\beta_R=0\) and
\(\gamma_{\rm res}\beta_R^{\mathsf t}\widehat\Delta^{-1}\beta_L=-t\). The \(f_L\) row
is \(t\nu_R\). Keeping the original exterior slot order, replacing
one occupied row by the corresponding opposite-sheet row therefore
multiplies the projected minor by \(t\). The unreplaced ordinary
block gives \(\det(\widehat\Delta)^{-5}\) by the geometric elimination in
\eqref{eq:probe-geometric}. An even physical right charge requires an odd number
of replacements from balanced charge five. Since \(t\) belongs to
the ideal generated by the two odd entries of \(\beta_L\), \(t^3=0\)
on the whole chart. Only the single replacements survive. Their
vector contraction is \(J_L\cdot J_R\) in the chosen polarization,
including the fixed right residue phase.

Let \(\kappa_0\) be the fixed ordered-frame factor multiplying
\((J_L\cdot J_R)M_L^*M_R^*\det(\widehat\Delta)^{-5}t\) in this
polarization. Substituting the ordinary-period expression for \(t\)
gives \(\kappa_{\rm ord}=\gamma_{\rm res}\kappa_0\) and
\begin{equation}\label{eq:g2-minor}
 G_{\rm pol}=\kappa_{\rm ord}(J_L\cdot J_R)
 \det(\widehat\Delta)^{-5}\,{\cal F}_L^{\mathsf t}\widehat\Delta^{-1}{\cal F}_R,
 \qquad {\cal F}_a=M_a^*\beta_a .
\end{equation}
Here \({\cal F}_a\) is an odd column of chiral densities. The cohomology and ghost frames in \(M_a^*\) are those of the neutral
geometric determinant. Formula~\eqref{eq:g2-minor} computes the
projected coefficient throughout the chart, including on its zero locus.

\paragraph{The reduced density in the first source.}
Use the theta and prime-form frames of Appendix~\ref{app:top-density}.
To differentiate \(F_{iI}=Nd_{iI}\) in period coordinates we need
the same identification on the reduced family. Put \(d=(u-v)/2\)
in Abel coordinates. For
\[
 s(z)=\frac{\vartheta[\delta](z-(u+v)/2)}
               {\sqrt{E(z,u)E(z,v)}},\qquad
 \lambda=\frac{\sqrt{E(u,v)}}{\vartheta[\delta](d)},
\]
the reduced fermionic-period-normalized section is a fixed multiple of
\(\lambda s\) by \cite[(2.9), (3.22)--(3.25)]{DP}.
Let \({\cal H}\) include the reduced scalar determinants and the five
even and three odd antighost evaluations. A neutral complex fermion
plane contributes \(\vartheta[\delta](d)E(u,v)^{-1/4}\) in these
frames, up to its constant cocycle and the oscillator normalization
in \({\cal H}\). With \(\doteq\) denoting equality up to a nonzero
moduli-independent factor, one finds
\[
 M^*_0 \doteq P_{2,0}
 \doteq {\cal H}\frac{\vartheta[\delta](d)^5}{E(u,v)^{5/4}},
 \qquad M^*_0\lambda \doteq
 {\cal H}\frac{\vartheta[\delta](d)^4}{E(u,v)^{3/4}}\doteq N .
\]
The first equality is the reduced neutral comparison in the normalized
\(e\)-frame, which differs from an opposite-weight neutral minor by
a constant in rank one. The last equality is \eqref{eq:top-density}.
Work where these frames are regular. After including the fixed
period and vertex constants in the first mixed normalization,
\([\theta_i]{\cal F}_I=Ns_i\omega_{iI}\), where
\(s_i=s(x_i)\) and \(\omega_{iI}=\omega_I(x_i)\).

\paragraph{The odd period and the oscillator trace.}
Let \([123]\) extract the coefficient of \(\theta_1\theta_2\theta_3\)
on one sheet. Write \(\omega_I=(\omega_{1I},\omega_{2I},
\omega_{3I})^{\mathsf t}\), and use \(S,W,\Theta,a\) from Section~\ref{sec:paired-scalar}. For this paragraph \(s=(s_1,s_2,s_3)^{\mathsf t}\).
Strip the factor \(\gamma\lambda\) from \(\beta_I\), where
\(\gamma\) includes the fixed \(i/2\) in the \(B\)-period formula and
the constant in the normalized spin section. At fixed split even
coordinates the two components of the fermionic-period-normalized
form obey \(\rho_+=s-aS\Theta\rho_z\), \(\rho_z=aW\Theta\rho_+\).
Thus \cite[(3.9), (3.45)]{DP} give the exact expression on three
odd generators
\begin{equation}\label{eq:g2-betacubic}
 \frac{\beta_I}{\gamma\lambda}
 =\omega_I^{\mathsf t}\Theta s
       -a^2\omega_I^{\mathsf t}\Theta S\Theta W\Theta s .
\end{equation}
All terms with repeated disks vanish. For \(i<j\) let \(k\) denote
the complementary index and \(\epsilon_{ijk}\) the permutation sign.
Set \(d^S_{ij}=\epsilon_{ijk}S_{ij}s_k\) and
\(d^S_*=d^S_{12}+d^S_{13}+d^S_{23}\). In the last product the
coefficient of \(W_{ij}\omega_{kI}\) after extracting \([123]\) is
\(\epsilon_{ijk}(S_{ki}s_j-S_{kj}s_i)=d^S_*-d^S_{ij}\).
For example, the term with \(W_{12}\omega_{3I}\) gives
\(-S_{13}s_2+S_{23}s_1\).

The chiral primitive matching contributes
\[
 \det(1+a^2 W\Theta S\Theta)^{-5}
 =1-10a^2\sum_{i<j}\theta_i\theta_j W_{ij}S_{ij}.
\]
Multiplication by the linear term in \eqref{eq:g2-betacubic}
adds \(10d^S_{ij}\) inside the same signed sum. The cubic matter
coefficient, with \(N\) extracted, is consequently
\begin{equation}\label{eq:g2-osc}
 M_I^{\rm osc}=-a^2\sum_{i<j}W_{ij}\omega_{kI}
             \bigl(d^S_*-d^S_{ij}+10d^S_{ij}\bigr)
             =-a^2\sum_{i<j}W_{ij}\omega_{kI}
             \bigl(d^S_*+9d^S_{ij}\bigr).
\end{equation}
This recovers the signed Wick sum in \eqref{eq:physical-U}.
An oscillator contraction has multiplicity ten for its matching
fermion pair and multiplicity one for each of the other two pairs.

\paragraph{Ghost and period-coordinate terms.}
The other quadratic factor of \(M^*\) is the cotangent determinant
on the three smooth odd rows. On changing to those rows the inverse
on a return is projected by \(1-hL_\chi\). Its derivative leg has
the pole \(h'_i(x_j)m_i(|\xi|)/\xi\) at \(z=x_i+\xi\), as in the
proof of Theorem~\ref{thm:two-neutral}. Multiplication by \(G_b(z,x_j)\)
and averaging gives the finite part in \eqref{eq:contact-D} and
\(\tfrac12\partial_1G_b(x_i,x_j)h_i'(x_j)\), since
\(\int_0^1m\,dm=1/2\). Multiplying the oriented return by the
remaining linear period gives the cubic ghost contribution
\[
 -2a^2N\sum_{i<j}\epsilon_{ijk}(D_{jij}-D_{iji})d_{kI}
                         =NQ_I^{\rm gh}.
\]
It agrees with the contracted ghost current in \eqref{eq:physical-U}.

In the fixed period coordinates, substitution of \(m=\widehat m-
\sum_{i<j}\theta_i\theta_j A_{ij}\) in the geometric first-source
density gives \(-A^b_{ij}\partial_b F_{kI}\). The inverse Berezinian
of this coordinate change gives \(-(\partial_b A^b_{ij})F_{kI}\).
The two puncture lifts have zero shift. Thus the geometric cubic
column in these units is
\begin{equation}\label{eq:g2-U}
 [123]{\cal F}_I\big|_{\widehat m}
  =N(M_I^{\rm osc}+Q_I^{\rm gh})
    -\sum_{i<j}\epsilon_{ijk}\sum_{b=11,12,22}
             \partial_b(A^b_{ij}Nd_{kI})=U_I .
\end{equation}
The derivative acts on the reduced ghost evaluations as well as the
spin section. At fixed super periods the factors \(\det(\widehat\Delta)^{-5}\)
and \(\widehat\Delta^{-1}\) in \eqref{eq:g2-minor} have no odd variation.

\paragraph{The paired coefficient.}
At the fixed even arguments write \(\Delta_0=\Omega_L-\Omega_R\)
for the value of \(\widehat\Delta\), including the right conjugation.
Let \(C_{\rm mix}\) be the conversion from the inherited geometric
coefficient to the physical one, calibrated on any nonzero
\((1,1)\) entry in this polarization. Such an entry exists since the
linear odd period map has rank two on each sheet. The preceding
reduced-frame calculation makes this a constant on the chart.
Equivalently, in the single raw Clifford frame the earlier projective
criterion identifies this scale with \(B_{*,0}/G_{*,0}\).
Indeed \(G_{\rm pol}\) belongs to the product of the two odd ideals,
so only the reduced projective scalar contributes at \((1,1)\).
The right-charge phase is included when transporting the projected
component back to puncture frames.
The geometric expression \eqref{eq:g2-minor} now pairs the two
cubic columns of \eqref{eq:g2-U} with \(\Delta_0^{-1}\).
Independently the physical calculation pairs them with the covariance
\(\langle p_I^\mu p_J^\nu\rangle=c_p(\Delta_0^{-1})_{IJ}\eta^{\mu\nu}\),
\(c_p=-1/(2\pi i)\). With \(Z_p=\det(-i\Delta_0)^{-5}\) the result is
\begin{equation}\label{eq:g2-top-direct}
 \boxed{\displaystyle
 C_{\rm mix}\,G_{123,123}
   =Z_p c_p(J_L\cdot J_R)\,U_L^{\mathsf t}\Delta_0^{-1}U_R
   = B_{123,123}.}
\end{equation}
The independent check in this formula is the signed oscillator and
finite-contact calculation, with the period-coordinate divergence.
It uses the reduced neutral identification, the first mixed calibration
and the same moving ghost projection on both sides. In the tangent
bases below it imposes the single condition
\(h_{23,23}+h_{13,13}=0\) on the nine possible scalar coefficients
of bidegree \((2,2)\). No nonzero example of
\(U_L^{\mathsf t}\Delta_0^{-1}U_R\) is required by the equality or
exhibited here. The full tensor comparison uses
Section~\ref{sec:paired-scalar}.
The overall sign agrees with the first mixed pairing because both
columns are in left-before-right order. More explicitly, put
\(k_a=N_a/(\gamma_a\lambda_a M^*_{a,0})\) in the original one-sheet
frames, where \(\gamma_a\) is the one-sheet period normalization
in \eqref{eq:g2-betacubic}. In genus two \(Z_p=-\det(\Delta_0)^{-5}\).
Comparing the first mixed coefficients in \eqref{eq:g2-minor} gives
\[
 C_{\rm mix}=-\frac{c_p k_L k_R}{\kappa_{\rm ord}}
            =\frac{k_L k_R}{2\pi i\,\gamma_{\rm res}\kappa_0}
            =\frac{k_L k_R}{\kappa_0}.
\]
The same conversion appears at the top. Every product of the
one-sheet oscillator, ghost and density-derivative contributions is
retained in \eqref{eq:g2-top-direct}. For example, write
\[
 H_{ij}^{\rm ct}=\partial_1G_b(x_i,x_j)h'_i(x_j)
                    -\partial_1G_b(x_j,x_i)h'_j(x_i),\qquad
 T_I=\sum_{i<j}\epsilon_{ijk}H_{ij}^{\rm ct}d_{kI}.
\]
The explicit half-contact in \(U\) is \(-a^2NT\). Pairing the two
explicit contacts therefore gives
\[
 +a^4N_LN_R T_L^{\mathsf t}\Delta_0^{-1}T_R
\]
on each side after extracting the common Gaussian and vector factor.

For an additional expression independent of the common scale, choose
two first rows per sheet so that \(K_0=(B_{i,j})_{1\le i,j\le2}\)
is invertible. Put \(V_{a,iI}=N_a d_{a,iI}\) on those rows and
\({\cal K}=Z_pc_p(J_L\cdot J_R)\). The four blocks, with the triple
index last on either side, are
\[
 {\cal K}\begin{pmatrix}V_L\\ U_L^{\mathsf t}\end{pmatrix}
        \Delta_0^{-1}\begin{pmatrix}V_R^{\mathsf t}&U_R\end{pmatrix}.
\]
Consequently the lower right entry is
\((B_{123,1},B_{123,2})K_0^{-1}(B_{1,123},B_{2,123})^{\mathsf t}\).
The direct calculation shows that the geometric minor obeys this
same equality and has the same three input blocks after the initial
normalization.

To see the ambiguity detected by this component, use tangent bases
with \(t_{1,1}=\zeta_1\eta_1+\zeta_2\eta_2\), as allowed by
\cite[Section~5]{CDN}. Normalize the initial projected coefficient to
\(t_{1,1}\). A hypothetical additional scalar \(1+H_{2,2}\), with
\(H_{2,2}=\sum_{i<j,\,k<l}h_{ij,kl}\zeta_i\zeta_j\eta_k\eta_l\),
would preserve the reduction and first response. It would shift the
top coefficient by
\[
 [\zeta_1\zeta_2\zeta_3\eta_1\eta_2\eta_3](t_{1,1}H_{2,2})
                      =h_{23,23}+h_{13,13}.
\]
The two complementary choices have the same sign in left-before-right
order. Equation~\eqref{eq:g2-top-direct} sets this residual combination
to zero after the lower coefficients have been matched. The single
projected test supplies this one constraint. For example, the correction
\(\lambda\zeta_1\zeta_2\eta_1\eta_2\) is invisible in this component
because its product with \(t_{1,1}\) vanishes. The rank-two linear
odd-period map guarantees a nonzero first mixed entry. The top entry
also depends on the cubic columns \(U_L,U_R\).

\section{The neutral two-Ramond scalar in genus three}
\label{sec:three-neutral}

Keep the marking, the two Ramond signs, the choice of neutral weights
and the period and Kodaira--Spencer frames of Section~\ref{sec:endpoints}.
Write \(P=P_3,\ M=M_3\); the external and loop momenta vanish.
There are five odd coordinates, so the new connected coefficient
to compute is quartic.

\begin{proposition}[Genus-three neutral comparison]\label{prop:three-neutral}
Assume the ordinary conformal Ward identity for the unnormalized
physical block in these frames. On a connected marked good chart
in genus three, $P=cM$ for a scalar $c$ independent of the pointed
spin curve and of its odd moduli. The value of $c$ depends on the
normalizations.
\end{proposition}

\begin{proof}

Choose five disjoint disks whose ordinary centers $x_p$ give
an evaluation basis for $H^0(K_C L)$. Take unit radial gravitino
bumps in the disk coordinates. In the split-metric slice hold
these profiles fixed as the even coordinates vary, with the eight
independent even Schiffer representatives supported away from the
disks. The dual spaces have dimensions five and eight by
Riemann--Roch. Set $\theta_5=0$, retaining its evaluation row.
Write $[4]=[\theta_1\theta_2\theta_3\theta_4]$ and $a=1/(4\pi)$
for the unit-bump coupling in the supercurrent convention
$\mathcal S_m=-\psi\cdot\partial X/2$. A connected coefficient
means a coefficient of $\log(Z/Z_0)$, where $Z_0$ is the value at
$\theta=0$.

\smallskip\noindent\emph{The four-disk coefficients in auxiliary frames.}
Use eight \(b\) rows and five auxiliary \(\beta\) rows outside the
active disks. Lemma~\ref{lem:augmented} identifies the logarithm with
the two matching determinants. Expanding the matter determinant of
Section~\ref{sec:separated} to the second power of its return matrix gives

\begin{equation}\label{eq:g3matter}
 Q^m=\tfrac52 a^4[4]\operatorname{tr}\big((W\Theta S\Theta)^2\big).
\end{equation}
For the Wick check order the three pairings as $12|34,13|24,14|23$.
Let $w$ be the corresponding products of two $W$'s and let $s$ be the
products of two $S$'s with Pfaffian signs $+,-,+$. The polarized
fermion kernel differs from the metric kernel by a rank-one term
in the worldsheet variables \cite[(2.14)--(2.18)]{DP}.
In real target components it has the form $h_i h_j J_{\mu\nu}$
with $J$ skew. Wick antisymmetrization on $2k$ legs using this term
gives a multiple of $J^{\wedge k}$. The other contractions trace its
indices in pairs with the metric, giving zero for $k>0$.
The connected Wick sum is therefore $10a^4\sum_{p\ne q}w_p s_q$.
Equal pairings are disconnected, and each unequal pairing has one
free target index. In the trace in \eqref{eq:g3matter} each unequal
pairing occurs four times.

For the same four active centers the second term of the cotangent
log determinant in Section~\ref{sec:separated} is

\begin{equation}\label{eq:g3aux}
 Q^{g,Y}=-\tfrac12 a^4[4]\operatorname{tr}\big((H\Theta_2V\Theta)^2\big).
\end{equation}
The physical ghost supercurrent has the vertices
$b\gamma/2$ and $-3\beta\partial c/2-(\partial\beta)c$
\cite[(4.7), (4.11)]{DPchiral}. A connected Wick cycle alternates
between $bc$ and $\beta\gamma$, with the derivative acting on the
same kernel leg as in $H,V$. Integrating the commuting pair and
taking the fermionic determinant gives the same two transfers.
Subtracting the disconnected pairings leaves the coefficient
$-1/2$ of the squared return matrix in the logarithm. All auxiliary
evaluations are away from the sources, so each smooth integral for
four distinct labels equals the center evaluation by holomorphy.

\smallskip\noindent\emph{Expansion on the moving cotangent zero modes.}

Keep the even rows identical in the two frames. Write $L_\chi$ for
the five smooth odd evaluation rows in the split-metric slice and
$h=(h_1,\ldots,h_5)$ for the split $\beta$ modes with
$h_p(x_j)=\delta_{pj}$. Then $L_\chi h=1$ by radial averaging.
We compute the change from auxiliary to actual rows, normalized at
the reduction. The evaluation Berezinian formula pairs the actual
rows with the \emph{moving} auxiliary-normalized zero modes
\cite[(3.22), (3.26)--(3.29)]{DPchiral}. The even rows on this basis
are constant. After a constant choice of columns the matrix is lower
block triangular, with identity even block and split odd block
$L_\chi h=1$. Its Berezinian is the inverse determinant of its
odd--odd block.

Let $U$ denote the degree-one transfer from $\beta$ to $b$ and
$T$ that from $b$ to $\beta$, using the auxiliary kernels with smooth
source integrals. Thus their distinct-site kernels are the transfers
above before performing the bump integrals. Auxiliary rows annihilate
each correction. For the five columns with prescribed split value
$h$ and zero even rows the equations are $b=U\beta$,
$\beta=h+Tb$. In the four-generator algebra these give exactly
\[
 \beta=h+TUh+TUTUh,\qquad
 F=L_\chi\beta=1+F_2+F_4,\quad
 F_2=L_\chi TUh,\quad F_4=L_\chi TUTUh.
\]
In particular the quartic row correction is
$[4](-\operatorname{tr}F_4+\tfrac12\operatorname{tr}F_2^2)$.
For the contraction of these open chains set
\[
 \Pi=hL_\chi,\qquad K=UT,\qquad C=U\Pi T .
\]
Closing the $\beta$-trace on a $b$ leg moves one degree-one factor
past three. In particular
$\operatorname{tr}F_4=-\operatorname{tr}(KC)$ and
$\operatorname{tr}F_2^2=-\operatorname{tr}(C^2)$.
The traces on the right denote the integrated cycles, or equivalently
the distinct-label contractions of the finite jet matrices. Consequently
\begin{equation}\label{eq:g3direct}
 \Delta_\chi=[4]\left(\operatorname{tr}(KC)
                       -\tfrac12\operatorname{tr}(C^2)\right).
\end{equation}
The two terms come respectively from the fourth-order motion of a
single column and the product of two second-order column motions.
Adding \eqref{eq:g3aux}, which is $-\tfrac12[4]\operatorname{tr}K^2$,
gives $-\tfrac12[4]\operatorname{tr}(K-C)^2$.
This verifies the direction of the frame change and the sign of the
twice-projected term directly from the zero modes.

\smallskip\noindent\emph{The product of the two half-contacts.}
Use \eqref{eq:contact-D} with the five evaluation-dual modes in the
present genus. Write \(D_{lij}=A_{lij}+\tfrac12B_{lij}\), where
\(A_{lij}\) is the finite-part term and
\(B_{lij}=\partial_1G_b(x_i,x_j)h_i'(x_l)\).
In \(H_{ij}V_{jk}H_{kl}V_{li}\), first take the smooth rows at \(j,l\).
The value leg is zero at the distinct target center, so only the two
derivative legs survive. Their remaining smooth averages are taken in
disjoint source disks \(i,k\). Each has its own radial mass variable
and contributes \(\int_0^1m\,dm=1/2\) to its pole term, by the
calculation preceding \eqref{eq:quadratic-neutral}. The product is
\(D_{lij}D_{jkl}\). With \(\epsilon_{jkli}\) the sign of the indicated
ordering of four distinct labels, the connected ghost coefficient is

\begin{equation}\label{eq:g3actual}
 Q^{g,\chi}=-2a^4\sum_{(i,j,k,l)\in S_4}
                    \epsilon_{jkli}D_{lij}D_{jkl}.
\end{equation}
In particular the term containing \emph{both} contacts in
\eqref{eq:g3direct} is
\[
 -\tfrac12 a^4\sum_{(i,j,k,l)\in S_4}
       \epsilon_{jkli}\,B_{lij}B_{jkl}.
\]
Only $-\operatorname{tr}(C^2)/2$ can contain both moving-pole
averages. The two derivative vertices supply $2\cdot2$, the
two averages supply $(1/2)^2$, and the ordered odd product is
$\theta_j\theta_k\theta_l\theta_i$. This independently fixes
the sign and multiplicity of the double contact. Computing with
smooth constraints from the outset uses the kernel $(1-\Pi)G_\beta^Y$,
and gives precisely \eqref{eq:g3actual}.

For either scalar the full connected quartic is
$Q^m+Q^{g,\chi}$. Its normalized ordinary coefficient is obtained
by adding $Q_{12}Q_{34}-Q_{13}Q_{24}+Q_{14}Q_{23}$, where
$Q_{ij}=-10a^2 S_{ij}W_{ij}-2a^2(D_{jij}-D_{iji})$ for $i<j$.
This last formula is the one-return trace with the same rows.
Each of the five disks can be omitted in turn. Thus all degree-two
and degree-four coefficients agree. An even scalar in five odd
variables has no further terms, so $P/M=P_0/M_0$ in this chart.

Lemma~\ref{lem:reduced-constant} makes this ratio constant in all
eight even directions as well. This proves the assertion on the
connected marked chart.
\end{proof}

\begin{corollary}[Separating NS sewing of the neutral constants]\label{cor:signed-ns-sewing}
Let $c_g=P_g/M_g$ be the comparison constant for the neutral
two-Ramond chiral scalar in genus $g$, with the marking, spin frames
and zero momenta of Proposition~\ref{prop:one-neutral}, Theorem~\ref{thm:two-neutral},
and Proposition~\ref{prop:three-neutral}, respectively. Use fixed-spin
BPZ sewing before the GSO sum. For both separating degenerations,
order the Ramond component first and use the same even-spin elliptic
tail, NS local coordinates, and determinant and antighost conventions.
On both sides place the even plumbing row first, then use core before
tail within each parity, and reverse the order on dualizing.
Use the core-first BPZ tensor product with the node vacuum and its
dual in the fixed pairing. Assume that the leading nonzero reduced vacuum coefficients factor by
the BPZ and geometric clutching maps with these ordered component
and tail frames. For a genus-\(h\) core let \(s_h\) be the conversion
between the physical and geometric leading sewing coefficients after
the core and tail factors are extracted, in the direction \(P/M\).
Then
\begin{equation}\label{eq:signed-ns-sewing}
                 \frac{c_1c_3}{c_2^2}=\frac{s_2}{s_1}.
\end{equation}
The raw matter cohomology ordering contributes \(-1\) to this
relative sign. Its value in the inherited period and BPZ frames
depends on the determinant conversion described below.
\end{corollary}

\begin{proof}
Sew the same elliptic tail to a genus-$h$ component carrying both
Ramond points, first for $h=1$ and then for $h=2$. Since the scalar
ratios are constant, we may compare the first nonzero vacuum
coefficients on the reduction. Denote by $v$ the physical-to-geometric
ratio for the NS-marked elliptic vacuum in the chosen frame.
Factorization gives \(c_2=s_1c_1v\) and \(c_3=s_2c_2v\).
Eliminating \(v\) proves \eqref{eq:signed-ns-sewing}.
The ordered BPZ vacuum and its dual have pairing
one. The plumbing conversion
$q^{-1/2}dq/q=2\,d\varepsilon/\varepsilon^2$ for
$q=\varepsilon^2$, $q^{1/2}=\varepsilon$, is common to both
calculations. We isolate the contributions to \(s_2/s_1\).

\emph{Restriction at the marked points.}
The normalization map at the NS node is an isomorphism near the two
Ramond divisors on the core. The ordered quotients
\(\omega^3(2R_j)/\omega^3\), their two-layer filtrations and their
trivialized determinant factors \(\Phi_j^2\) therefore pull back
identically, and cancel before ordering the node factors
\cite[Lemma~8.11]{FKP}. In the split NS normalization the scalar
has a matching constant at the node and the spin sections belong to the
direct sum on the two branches. The even-spin elliptic tail has no
holomorphic spin section, so the reduced fermionic period and Ramond
residue evaluations are the core evaluations in their original order.
On the physical side the vacuum channel carries the same two external
vertex frames down to the core. The geometric boundary comparison of
\cite[Theorem~C]{FKP} is stated up to sign. We compare the two
attachments in the same ordering as follows.

\emph{The determinant shuffle.}
Order the Ramond component first, kernels before quotient lifts, and
reverse the order on taking duals. Let \(n=(1,1)\) be the parity-rank
vector of the node quotient and \(b\) that of the normalized space of
sections of \(\omega^2(D')\) for the auxiliary divisor \(D'\).
The two paths in the FKP determinant square have shuffle exponents
\(n\cdot b\) and \(n\cdot b\), with dot product taken modulo two in
the even and odd frames separately. Appendix~\ref{app:shuffle}
writes the factors in their order in (9.20)--(9.25) and computes both
exponents. With auxiliary degree fixed, \(b\) changes by \((1,2)\)
between the two genera, so the two path signs change together.
For \(\cO\), the diagonal constant followed by the quotient lift has
determinant \(-1\). The node generator crosses \(h+1\) dual
\(H^1\) modes. Restoring component order then moves the core dual
block past both the tail constant and the tail dual block, with
sign \((-1)^{2h}=+1\). The product is \((-1)^h\), and its fifth
power is still \((-1)^h\).

\emph{The NS insertion in the inherited frame.}
Take the moving NS point as the origin of an ordinary disk
$(w,\vartheta)$, with all old antighost rows outside it. Put
$e_w=[dw|d\vartheta]$. In the geometric tangent quotient the map
of \cite[Lemma~2.14, (2.10)]{FKP} takes $e_w^{-2}$ to
$\partial_w$ and $\vartheta e_w^{-2}$ to
$-\tfrac12\partial_\vartheta$ at the origin. Its Berezinian in
these ordered tangent bases is $-2$. The old cotangents annihilate
motion of the added point, so extending their basis by quotient
lifts gives a block triangular evaluation. On division by the old
determinant only the local block survives. Its dual gives the same
cotangent conversion in both genera for the inherited insertion line
bundle $\Psi$ of \cite[Lemma~8.7]{FKP}.

On the physical side the leading fixed-spin NS vacuum has identity
matter insertion. Its unintegrated ghost factor is
$c\,\delta(\gamma)$, corresponding to the moving-point frame
$[dw|d\vartheta]$ in \cite[(6.106)--(6.107)]{WittenII}. The new
rows act by $b_{-1}$ and $\delta(\beta_{-1/2})$. The first
contraction is $b_{-1}c_1|0\rangle=|0\rangle$. In the second,
represent $\gamma_{1/2}$ by $x$ and its conjugate by $\partial_x$.
With dual delta-function normalizations the contraction is
$\delta(\partial_x)\delta(x)=\int ds\,\delta(x+s)=1$.
Thus the old component block is recovered with a common local
factor. Append the new row last within each parity. To perform
the local contraction the new $b$ crosses the old $\delta(\beta)$
rows. Their number is $2h-1$, hence one for $h=1$ and three for
$h=2$. The permutations differ by two transpositions and give
relative sign $+1$. The order inside the local contraction is
identical in the two sewings.

Appendix~\ref{app:shuffle} also compares the disconnected
normalization column to the ordered product of its two component
sections, before and after contraction to cohomology, and tracks
the local signs in \cite[(9.16)--(9.19)]{FKP}. Let \(\rho_h\)
denote the remaining sign comparing the ordinary matter determinant
in these cohomology frames with the determinant in the actual period
and ordered BPZ frames for this attachment. Up to a factor common to
both attachments, the sewing multiplier is \((-1)^h\rho_h\). Thus
\[
                   \frac{s_2}{s_1}=-\frac{\rho_2}{\rho_1}.
\]
The calculation of the NS ghost evaluation fixes its own relative
sign. The endpoint comparison for the matter period determinant remains
open, as explained at the end of Appendix~\ref{app:shuffle}.
\end{proof}

\section{Neveu--Schwarz insertions}\label{sec:ns}
The period description gives a single zero-momentum matter current
on a smooth paired background. With NS states carrying momentum one
also needs the local OPE sources and the ghosts. A sphere with two
NS vertices gives a case where all of these can be evaluated.

\subsection{Any number of separated NS matter currents at zero momentum}
\label{sec:one-ns}
The argument of Section~\ref{sec:matched-current} determines an insertion at a moving NS point $Q$.
It gives an operation on the tensor before imposing external
chiralities, so its zero-mode input retains the relative Clifford
conventions of Proposition~\ref{prop:matched-criterion}. Write
$W_{\rm res}$ for the map from period-matched pairs of regular forms
to their raw residues. After the one parity shift this is an
isomorphism onto $K_{\rm raw}$. Indeed on the reduction a pair in
its kernel has no ordinary part by Hodge transversality. The
remaining spin sections with zero evaluations lie in
$H^0(L(-D))=H^1(L)^\vee=0$ on either sheet. Thus a full-rank minor
is a unit over the local superbase \cite[Section~8]{I}.

For the list $b=b(B,\mathbf u,v)$ of Proposition~\ref{prop:matched-criterion} set
\[
 (\gamma_L,\gamma_R)=W_{\rm res}^{-1}b,\qquad
 {\cal I}_{L,Q}(B)(\mathbf u,v)=
                  \gamma_L\big|_{\mathcal D_{L,Q}} .
\]
On the right use $\gamma_R|_{\mathcal D_{R,Q}}$. Restriction means
evaluation on the superconformal distribution, so the answer belongs
to its dual at $Q$ tensored with the pullback of the original scalar
coefficient line bundle. Both maps in this prescription are intrinsic
in the oriented Ramond residue line bundles.
Changing an orientation changes the corresponding entry of $b$ and
of $W_{\rm res}$ in the same frame. For a physical block the two
forms just constructed are $dh_L/A$ and $-dh_R/A$, where
$A=A_{\rm raw}=+i\sqrt\kappa$ in the positive disk pullback frame
of Section~\ref{sec:matched-current}. Consequently evaluation on a local superconformal
generator gives precisely the insertion of the normalized matter field
$A^{-1}v\cdot D_L\mathbf X(Q)$, or of
$(-A)^{-1}v\cdot D_R\mathbf X(Q)$ on the right. In particular a
common scalar depending on the underlying Ramond surface pulls out of
this operation. No division by a projected coefficient at $Q$ occurs.
This constructs the single chiral matter factor of the zero-momentum
NS vertex, prior to ghost dressing or integration of the NS marking.

For two separated currents there is an additional contraction, even
at zero momentum. It can be isolated by the same uniqueness argument.
For example, hold the normalized right current of polarization $v'$
fixed at $Q$, and repeat the one-extra-scalar calculation as a
function of $P$ for polarization $v$. The list of Ramond boundary
coefficients is given by the one-current operation above, applied to
the zero-mode-transformed external tuples with their graded signs.
The right primitive now has the principal part, in compatible NS
coordinates away from the Ramond divisors,
\[
 \frac{v\cdot v'}{-A}\,
       D_{R,Q}\!\left[-\kappa\log
       (\widetilde z_P-\widetilde z_Q-
                    \widetilde\theta_P\widetilde\theta_Q)\right]\,
                       B(\mathbf u).
\]
This follows by contracting the additional scalar with the inserted
right current. Its derivative in $P$ has zero ordinary residue.
The left primitive has no corresponding pole. Two solutions with
these principal parts, the same Ramond boundary coefficients and
matching periods differ by a pair of regular forms with zero
$W_{\rm res}$; hence their derivatives coincide. This characterizes
the separated-current block whenever the free correlator exists.
A BRST prescription for the coincident closed-string NS vertex must
also specify the contact distribution on the diagonal, which is
invisible in a calculation with separated points.

The following extension to an arbitrary number of separated matter
insertions was suggested by Mauricio Corr\^ea.

\begin{proposition}[Reconstruction of separated NS matter currents]
\label{prop:separated-ns-currents}
Work on a marked good chart under the hypotheses of
Theorem~\ref{thm:paired-scalar}. Let \(Q_1,\ldots,Q_n\) be ordered NS
super points on either sheet, with pairwise disjoint reduced supports
away from the Ramond divisors. Put \(A=A_{\rm raw}=i\sqrt{\kappa}\),
\(\sigma_L=1\), and \(\sigma_R=-1\). For a target vector \(v\), write
\[
                 J_a(Q,v)=\frac{\sigma_a}{A}\,
                                 v\cdot D_a{\bf X}(Q),
                 \qquad a=L,R .
\]
The full Ramond tensor before external GSO projection, the singular
part of the scalar superpropagator, and the period and residue maps
determine the block with any finite number of these currents. Each
insertion contributes the dual of the superconformal distribution at
its point. In the common Clifford and determinant frames, the physical
and geometric blocks have the same comparison constant \(C_{g,r}^{LR}\)
as the block with no NS insertions.
\end{proposition}

\begin{proof}
Write \(B_n\) for the unnormalized physical block with the \(n\)
specified currents, so \(B_0=B\). To insert a further current of
polarization \(v\) at \(P\), put the new field first, followed by the
ordered currents and the Ramond slots. Let \(B_{n-1}^{\widehat j}\)
denote the block with the current at \(Q_j\) omitted.

We first construct a particular pair of differentials. At \(Q_j\) on
sheet \(a\), prescribe for a local primitive of the normalized
differential \(\gamma_a\) the polar part
\[
 \varepsilon_j\,\frac{v\cdot v_j}{A^2}\,
 D_{a,Q_j}\!\left[-\kappa\log Z_a(P,Q_j)\right]\,
 B_{n-1}^{\widehat j},
 \qquad Z_a(P,Q_j)=z_P-z_j-\vartheta_P\vartheta_j ,
\]
taken modulo regular terms in compatible NS coordinates. Here
\(\varepsilon_j\) is the Koszul sign for bringing the \(j\)-th current
past the preceding currents. The factor \(A^{-2}\) is the product of
the two same-sheet normalizations \(\sigma_a/A\), one for the existing
current and one for the new primitive. There is no pole on the
opposite sheet. Differentiation in \(Q_j\) removes the logarithm, so
the prescribed primitive is single-valued near \(Q_j\).

Choose auxiliary disks at the \(Q_j\) and subtract lifts of these
polar parts. After this subtraction, the unknown coefficients on each new disk
are regular Taylor coefficients. The regular unknowns satisfy the augmented primitive
matching problem of Lemma~\ref{lem:augmented} with a prescribed
right-hand side. Fixing the additive constant and setting the ordinary
and fermionic \(A\)-periods to zero therefore gives a particular
differential on each sheet. Let \(d_L,d_R\) be their ordinary
\(B\)-period vectors, in the signed convention above. Add on each
sheet the regular differential with zero fermionic \(A\)-periods and
ordinary \(A\)-period vector
\[
            x=(\widehat\Omega_L-\widehat\Omega_R)^{-1}(d_R-d_L).
\]
The resulting pair \(\gamma^0\) has matching ordinary periods. Denote
its raw Ramond residue vector, taken \emph{after} this correction,
by \(b_0\).

Let \(b\) be the ordered list obtained by applying the Ramond
Clifford zero modes of polarization \(v\) to the external slots
of \(B_n\), with the signs for passing the intervening insertions.
We claim that \(b-b_0\in K_{\rm raw}\). To see this, insert
\(v\cdot({\bf X}(P)-{\bf X}(P_*))\) into the same unnormalized
Schiffer expansion that defines \(B_n\), with \(P_*\) away from the
insertions. Write its local primitives as \(h_L,h_R\). At \(Q_j\)
the only singular contraction of the probe is with the current at
that point. It leaves \(B_{n-1}^{\widehat j}\) and gives exactly
the polar part above for \(\sigma_a h_a/A\). Choose the Schiffer
source disks away from the spectator points. In each source disk
the spectators are regular, so the filling calculation of
Section~\ref{sec:matched-current} applies coefficient by coefficient
in the odd parameters. The full scalar covariance, including its
harmonic part after the common loop integral, makes the scalar
difference single-valued. Hence the pair
\[
                 \gamma^{\rm phys}=\bigl(dh_L/A,-dh_R/A\bigr)
\]
has matching periods. Its Ramond expansions give precisely \(b\)
by the zero-mode calculation in the same section. Thus
\(\gamma^{\rm phys}-\gamma^0\) is a regular period-matched pair with
residue vector \(b-b_0\), proving the claim.

The reconstruction is consequently
\[
     \gamma=\gamma^0+W_{\rm res}^{-1}(b-b_0),
     \qquad
     B_{n+1}=\left.\gamma_a\right|_{\mathcal D_{a,P}}
\]
for a new insertion on sheet \(a\). Injectivity of \(W_{\rm res}\)
gives uniqueness and independence of the chosen polar lifts. The
right-hand side uses only \(B_n\) and the omitted-current blocks of
order \(n-1\). Starting with the one-current construction above,
induction recovers the physical correlator in every order, including
the Koszul signs under permutation of the insertions. Each step is
linear in the initial Ramond tensor. Since \(B=C_{g,r}^{LR}G\),
starting the same recursion with \(G\) gives the geometric blocks
with the asserted common normalization.
\end{proof}

This reconstruction concerns matter currents at separated points of
the given family. A BRST amplitude with additional NS vertices also
requires the ghost insertions and a prescription for contact terms
at collisions.

\subsection{Two Ramond and two NS vertices on the sphere}

Put the Ramond vertices at $0,\infty$ with momenta $k_1,k_2$,
and the NS vertices at $1,x$ with momenta $k_3,k_4$ and vector
polarizations $v,e$. Work on shell and impose $k_3\cdot v=k_4\cdot e=0$.
The supermoduli dimension is $(1|1)$. On the Ramond cylinder $w=\log z$
the distribution has generator $D=\partial_\eta+\eta\partial_w$.
Even translation in $w$ and the odd supertranslation fix the first NS
point at $(0,0)$ in cylinder coordinates. The other has coordinates
$(\log x,\eta)$, up to the residual simultaneous sign change of the
spin frames. The formulas use consistent local frames.

In the canonical pictures at the two Ramond and the fixed NS puncture,
the integrated NS vertex supplies the odd integral. Here \(\eta\)
is the physical odd coordinate and \(\psi_w\) is the positive-pole
Clifford fermion of Section~\ref{sec:matched-current}. Write
\[
 {\bf X}=X-i\sqrt{\kappa}\,\eta\psi_w,\qquad
 {\cal U}_e=i:\!e\cdot D{\bf X}\exp(ik_4\cdot{\bf X})\!:\, .
\]
With the odd coordinate on the left the coefficient of $\eta$ is
\[
 :\big(i e\cdot\partial_w X+
       \kappa(k_4\cdot\psi_w)(e\cdot\psi_w)\big)e^{ik_4\cdot X}: .
\]
The term from the exponential has the displayed plus sign because
$\eta$ crosses one fermion. The bottom component is
$\sqrt\kappa:e\cdot\psi_w e^{ik_4\cdot X}:$. Since $dw=dx/x$ and
$\psi_w=x^{1/2}\psi_z$, the top component times $dw$ gives the usual
picture-zero integrated vertex in $dx$. Transversality removes the
normal-ordering coordinate correction to the derivative vertex.

Suppress the common three-point normalization and set
\[
 J(v)=B(u_1,\Gamma(v)u_2),\quad
 M(v')=(e\cdot v')k_4-(k_4\cdot v')e,\quad
 \rho=\tfrac14[\Gamma(k_4),\Gamma(e)] .
\]
Then $[\rho,\Gamma(v')]=\Gamma(Mv')$. In this section
$a=\kappa k_4\cdot k_1,\ b=\kappa k_4\cdot k_3$ and
$\KN=x^a(1-x)^b$.
\begin{proposition}\label{mixed}
Up to a common vertex normalization the chiral integrand is
\[
 \omega=\kappa\,\KN
 \left(A_0\frac{dx}{x}+A_1\frac{dx}{x-1}\right),\qquad
 \begin{aligned}
 A_0&=(e\cdot k_1)J(v)+B(\rho u_1,\Gamma(v)u_2),\\
 A_1&=(e\cdot k_3)J(v)+J(Mv).
 \end{aligned}
\]
Both longitudinal replacements give twisted-exact forms:
\[
 \omega|_{e=k_4}=J(v)\,d\KN,\qquad
 \omega|_{v=k_3}=-J(e)\,d\KN .
\]
\end{proposition}
\begin{proof}
The derivative field contracts with the exponentials at $0,1$,
giving $\kappa e\cdot k_1/x+\kappa e\cdot k_3/(x-1)$.
The other term is the rotation current
$:(k_4\cdot\psi)(e\cdot\psi):$. Its Ward identity gives its spin action
$\rho$ at $0$ and its vector action $M$ at $1$. These actions follow by
contracting with the vector fermion, or taking two successive
fermion--spin-field OPEs of \cite[(2.1)]{HS} and antisymmetrizing.
The insertion at infinity determines the residue there by spin invariance.
There is no holomorphic one-form on $\PP^1$ to add. The three $c$ ghosts
and fixed-picture factors have the three-point normalization.

When $e=k_4$, $M=\rho=0$ and logarithmic differentiation gives the
first identity. For $v=k_3$, the Dirac equations give
$J(k_1)=J(k_2)=0$ and $J(k_3)=-J(k_4)$. In $A_1$ the terms
proportional to $e\cdot k_3$ cancel, leaving
$-(k_4\cdot k_3)J(e)$. In $A_0$ move $\rho$ to the second slot of
$B$ with its minus sign and use $k_3=-k_1-k_2-k_4$.
The term $\rho\Gamma(k_4)$ vanishes since $k_4^2=e\cdot k_4=0$.
In the remaining $\rho\Gamma(k_1)$ commute $\Gamma(k_1)$ to the left,
where the Dirac equation kills it. The commutator contributes
$(e\cdot k_1)J(k_4)-(k_4\cdot k_1)J(e)$. This proves the second identity.
\end{proof}
The master beta integral applies with $T_{12|34},T_{23|14}$ replaced by
$\kappa A_0,\kappa A_1$. The two Ward identities hold before integration.
This constructs a flat-target RNS insertion in a specified supermoduli
slice. An intrinsic NS operator on the general coefficient bundle of
\cite{I} still requires a family construction.

\subsection{Any number of NS vertices with two Ramond punctures}
The same gauge has a useful extension. Retain the two R points at
$0,\infty$ and one fixed NS vertex at $1$ in picture $-1$. For $n-1$
additional NS vertices there are precisely $n-1$ moving superpoints
$(w_i,\eta_i)$ on this fixed cylinder. Integrating the odd coordinates
gives one zero-picture integrated vertex of the preceding form per
moving point. This describes the interior with distinct reduced
points. Boundary terms in changing slices require a separate sewing
analysis.

Here is a finite formula for the remaining spinor factor. It also
specifies how the opposite-chirality pairing of the undecorated
two-Ramond problem enters amplitudes with many NS insertions. For
radially ordered fermions $\psi(v_j,z_j)$, $|z_1|>\cdots>|z_m|$,
write $\gamma(v)=\Gamma(v)/\sqrt2$. Their ground-state matrix
element is
\begin{equation}\label{ramwick}
 \left(\prod_j z_j^{-1/2}\right)
 \sum_{\mathcal P}\operatorname{sgn}(\mathcal P)
 \prod_{(i,j)\in\mathcal P}\!
   \frac{(v_i\cdot v_j)\,z_j}{z_i-z_j}
 \ B\!\left(u_\infty,\,
       \gamma(v_{\ell_1})\cdots\gamma(v_{\ell_k})u_0\right).
\end{equation}
The sum is over partial pairings $i<j$, with unpaired indices
$\ell_1<\cdots<\ell_k$. The sign moves the paired indices into
adjacent ordered pairs followed by the ordered unpaired indices;
exchanging two whole pairs has even sign. The formula follows by
expanding $\psi(z)=z^{-1/2}\sum_{d\in\mathbb Z}\psi_d z^{-d}$.
The zero modes are $\gamma(v)$, and commuting the positive modes to
the right contributes $\sum_{d>0}(z_j/z_i)^d=z_j/(z_i-z_j)$ for
each contraction. This proves \eqref{ramwick} in its radial chamber;
analytic continuation gives the other orderings with the specified
spin frames. Normal-ordered coincident currents are taken by point
splitting and subtracting the singular free-fermion OPE. For two
fields in radial order the scalar part is
$(z_i z_j)^{-1/2}(z_i+z_j)/(2(z_i-z_j))$, which checks the
coefficient of the Ramond zero mode.

At every integrated point choose either the derivative term or the
current term of the vertex. Apply \eqref{ramwick} to the fixed NS
fermion and both fermions of every chosen current. For derivative
vertices take the bosonic Gaussian sum over partial pairings:
an unpaired derivative $i e_i\cdot\partial X(z_i)$ contributes
$\kappa\sum_{j\ne i} e_i\cdot k_j/(z_i-z_j)$, and a pair of
derivatives contributes $\kappa e_i\cdot e_j/(z_i-z_j)^2$.
Multiply by the common momentum exponential correlator, the vertex
coefficients and the differentials at moving points. The three
$c$ ghosts and the fixed superghost correlator are constants in this
gauge. These rules compute the chiral forms for any $n\geq1$.
They retain both oscillator contractions and Clifford zero modes.

The geometric insertion line bundles have the corresponding transformation
law. Forgetting one moving NS mark on the smooth configuration space
has relative canonical Berezinian equal to the Berezinian at that point,
$s_i^*\omega$. The exact sequence of cotangents thus cancels that factor
in $K_{\mathcal M}\otimes\bigotimes_i(s_i^*\omega)^{-1}$.
Iteration identifies the bare measure line bundle with the pullback
of the measure line bundle on three-point moduli.
The same cancellations occur in the proof of the punctured Mumford
isomorphism \cite[Lemma 8.11]{FKP}, where the restriction quotients for
disjoint NS divisors split as their direct sum. On this cylinder all
Ramond evaluation data are pulled back from the fixed Ramond sphere.
The matter correlator \eqref{ramwick} supplies a state-dependent operation
on the two ground-state slots. It explains why multiplying the bare
equal-chirality projection by a scalar at each marking gives zero even
when the physical amplitude is nonzero.

\section{From the local comparison to the full measure}\label{sec:questions}

Theorem~\ref{thm:paired-scalar} gives \(\Xi=0\) for the unintegrated
Ramond ground-state tensor on a connected marked good chart. To
descend this comparison one must identify the coefficient line bundles
and the physical sections on chart overlaps, including the changes
of slice and of period frames. The proof uses independent left and
right Schiffer supports above the reduced diagonal. A real gauge in
which the two gravitinos have conjugate supports requires the
corresponding change-of-slice and contact calculation.

In a fixed spin sector, multiplying the unnormalized physical block
by a nonzero genus-dependent constant preserves the Ward identities
used in the local theorem. Absolute normalization in the inherited
geometric and BPZ frames therefore requires a calibration
or an independent comparison of sewing maps. The calibrated equality
in Theorem~\ref{thm:paired-scalar} determines every other local
polarization amplitude from that single input. Identifying a priori
the two independently prescribed absolute scales would additionally
require evaluating the reduced ratio in \eqref{eq:paired-normalization}. For the neutral chiral
two-point coefficients, under the leading vacuum factorization in
Corollary~\ref{cor:signed-ns-sewing}, the common elliptic vacuum factor
cancels from \(c_1c_3/c_2^2=s_2/s_1\). Determining the relative
sign requires the signed conversion of the ordinary matter determinant
to the period and BPZ frames for the two attachments. A global sewing
statement would also have to treat the other boundary strata.

To pass from a fixed-spin block to a physical spin sum one must
transport the determinant and external-state frames along the loops
that permute the roots. This transport constrains their relative
phases. On the physical diagonal a loop moving a Ramond puncture
translates both roots by the same two-torsion class, preserving
their difference. The closed-string prescription must also specify
how the left and right roots are paired and weighted.
Section~\ref{sec:elliptic-spin-sum} exhibits the distinction explicitly
for two Ramond punctures on an elliptic curve.

With nonzero Ramond momenta the primitive of the matter current has
a logarithm at a Ramond marking. Additional NS insertions create
their own OPE sources. Extending the zero-momentum argument then
requires solving an inhomogeneous period problem and identifying
the ghost and contact contributions to a BRST insertion on the
geometric coefficient line bundle. The longitudinal identities of
Proposition~\ref{mixed} give tests for such a construction.

\appendix

\section{The complex beta integral and its moments}\label{app:beta}
For the sphere differential of Section~\ref{sec:twisted-periods} the
master integral is
\[
 I_0(a,b)=\int_{\CC}|x|^{2a-2}|1-x|^{2b-2}\,d^2x .
\]
It converges absolutely for \(\Re a,\Re b>0\), \(\Re(a+b)<1\).
In this strip Schwinger's identity
\(A^{-s}=\Gamma(s)^{-1}\int_0^\infty t^{s-1}e^{-tA}\,dt\)
applies to both factors. The Gaussian integral over \(x\) gives
\[
 \frac{\pi}{\Gamma(1-a)\Gamma(1-b)}
 \int_0^\infty\!\!\int_0^\infty
 \frac{s^{-a}t^{-b}}{s+t}
 \exp\!\left(-\frac{st}{s+t}\right)\,ds\,dt .
\]
Put \(s=\lambda v,\ t=\lambda(1-v)\). Integration in \(\lambda\)
gives \(\Gamma(1-a-b)\), leaving
\(\int_0^1v^{b-1}(1-v)^{a-1}dv\). This proves the gamma quotient
in Section~\ref{sec:twisted-periods}.

Let \(J_{mn}\) denote the integral with the extra factor
\(x^m\bar x^n\). Reflection in the real axis gives \(J_{10}=J_{01}\);
the shift identities
\[
 J_{11}=I_0(a+1,b),\qquad
 I_0(a,b+1)=J_{00}-J_{10}-J_{01}+J_{11}
\]
then give \(J_{10}=aI_0/(a+b)\) and \(J_{11}=a^2 I_0/(a+b)^2\).
These are identities of meromorphic functions. To justify linearity
when individual convergence strips differ, use cutoffs near
\(0,1,\infty\) and continue each local Mellin integral. For example
the constant angular term at zero is
\(2\pi\int_0^\epsilon r^{2a-1}dr=\pi\epsilon^{2a}/a\); successive
Taylor terms shift the exponent. At resonant momenta one of
\(a,b,-a-b\) is integral, so a boundary monodromy is trivial.
The amplitude there is the meromorphic continuation of the original
integral, including its pole when present.

\section{Independent checks in theta and residue frames}\label{app:fay}

\subsection{All relative fourth powers on the good locus}
Fix residue-orthonormal frames of $E=\bigoplus_i L_{p_i}$ using
$L^2=K_C(D)$, an ordering of the points, a basis of $H^0(L)$, and
consistent Abel paths and prime-form frames. Locally choose a
half-Abel lift of $D$. More explicitly, with base point $p_0$, choose
$\xi\in\operatorname{Pic}^0 C$ represented by
$\tfrac12\sum A(p_i)$ for $A(p)=\operatorname{AJ}(p-p_0)$.
Then $\delta=L(-rp_0)\otimes\xi^{-1}$ satisfies $\delta^2=K_C$.
Put $u_S=\sum_i q_i A(p_i)$. In the conventional chiral trivialization
the unnormalized one-species spin block with its charge-exponential
constant set to one is
\[
 {\cal B}_S=\vartheta[\delta](u_S)\prod_{i<j}E(p_i,p_j)^{q_iq_j}
\]
up to a common factor \cite[(2.13)]{HS}. For an odd characteristic
this uses the numerator directly; division by a vacuum theta
constant would be singular.

\begin{theorem}\label{relative}
On $H^1(L)=0$ there is locally a nowhere-zero factor $F$, independent
of the neutral subset $S$, such that
\[
                         d_S^4=F\,{\cal B}_S^4 .
\]
In particular the projective vectors of componentwise fourth powers
agree for all five-species polarized weight coefficients. This statement
uses the charge-exponential convention above. It is invariant under
reversal of a residue frame. The ordered Clifford convention for the unsquared statement is fixed in
Theorem~\ref{thm:unsquared}.
\end{theorem}
\begin{proof}
We first write the evaluation form of the abelian Fay determinant identity.
There are nonzero $c,b_i$, independent of $S$, such that
in local theta and prime-form frames
\begin{equation}\label{fay}
 d_S=c\,\vartheta[\delta](-u_S)
       \prod_{\substack{i<j\\i,j\in S}}E(p_i,p_j)\prod_{i\in S}b_i .
\end{equation}
Choose an auxiliary divisor $H=\sum_{j=1}^r h_j$, disjoint
from $D$, for which $H^0(L)\to L|_H$ is invertible. Choose its
rows successively outside the base locus of the remaining sections.
The line bundle $A_0=L(-H)$ of degree $g-1$ is acyclic. Its Szeg\H{o} kernels
with one simple pole at each $h_j$ form a basis of $H^0(A_0(H))$
after trivializing the column fibers, since their respective principal
parts are independent. Apply the scalar Fay determinant formula to
their evaluations at the $p_i$, $i\in S$
\cite[Ch.~II]{Fay}; see also \cite[Theorem 5.1]{EO}.
The theta factor is the section for $A_0(H-D_S)=L(-D_S)$, up to
Serre duality if the transposed kernel convention is used.
The pairwise numerator in the moving rows is the product of prime forms
in \eqref{fay}; the numerator in the $h_j$ and change of basis are
constant. The denominator $\prod_{i\in S,j}E(p_i,h_j)$
contributes one factor per row. Conversion to the residue frames does
likewise. Changing from the translated theta to the half-characteristic
convention introduces an exponential affine-linear in $\sum_{i\in S}A(p_i)$,
again a constant times single-row factors. This proves \eqref{fay},
initially away from theta zeros and then by holomorphy.

The evaluation image $K$ is maximal isotropic by the residue theorem
applied to products of sections of $L$; its dimension is $r$, since
$H^0(L(-D))=H^1(L)^\vee=0$. In the orthonormal basis of $E$, let $*$
be the complex linear middle-dimensional Hodge star for the ordered
volume. For a decomposable multivector spanning $\det K$, its star
spans $\det K^\perp=\det K$. Thus for some fixed nonzero $\zeta$
and shuffle signs $\epsilon_S$ we have
$d_{S^c}=\epsilon_S\zeta\,d_S$ for every $S$, by comparing
coefficients. In particular
$d_S^4=\zeta^{-2}(d_Sd_{S^c})^2$.

Multiply \eqref{fay} for $S$ and $S^c$. All $b_i$ occur once.
The theta factors have opposite arguments, so their product is
$\vartheta[\delta](u_S)^2$ times the fixed parity of $\delta$.
The prime-form exponent is $1$ for two charges of the same sign and
$0$ for opposite signs. It equals $2q_iq_j+1/2$ in both cases.
Thus $d_Sd_{S^c}$ is $\mathcal B_S^2$ times a fixed factor,
including $\prod_{i<j}E(p_i,p_j)^{1/2}$. Squaring proves the claim.
All common factors are nonzero on the chart; a minor can vanish without
affecting the identity. For five species take products: determinant
row-order signs disappear in the fourth power.
\end{proof}

\subsection{Four elliptic Ramond points at fixed spin}

Let $E=\CC/(\mathbb Z+\tau\mathbb Z)$ with origin zero and four distinct
Ramond points $p_1,\ldots,p_4$. Fix $dz$ and write
$L^2\simeq\cO(\sum p_i)$, so $\deg L=2$ and $h^0(L)=2$.
Let $t\in E$ be the group sum of the zeros of a nonzero section of $L$
(equivalently, of any divisor in $|L|$).
Then $2t=\sum p_i$. For a basis of sections, write $d_{ij}$ for
the two-row evaluation minor at $p_i,p_j$, with the rows in this order.
The ratio
\[
 R_L=\frac{d_{12}d_{34}}{d_{13}d_{24}}
\]
cancels every evaluation frame and the basis determinant. It is a
meromorphic function, evaluated initially where the denominator is
nonzero. It is accessible inside ten target dimensions: in two species
use $12,34$ for the numerator and $13,24$ for the denominator;
the other three species can be fixed to $12,13,14$. This gives even
degree at every puncture in both components.

\begin{proposition}
Choose lifts of the points, $t_0=\tfrac12\sum_i p_i$, and write
$t=t_0+h$ modulo periods, where $h$ is a half-period. Write
$A_{ij}=p_i+p_j-t_0$ and $E_{ij}$ for the prime form. Let
$\vartheta_h$ be the Jacobi theta function with characteristic whose
unique zero modulo periods is $h$. Then
\[
 R_L=
 \frac{E_{12}E_{34}}{E_{13}E_{24}}\,
 \frac{\vartheta_h(A_{12})\vartheta_h(A_{34})}
      {\vartheta_h(A_{13})\vartheta_h(A_{24})}.
\]
This is also the ratio of the products of the two bosonized chiral
matter blocks for the indicated species, in the convention where their
ordered charge exponentials have unit constant phase.
\end{proposition}
\begin{proof}
Choose $u$ with $2u=t$. The map to $\PP^1$ given by $|L|$ has
involution $p\mapsto t-p$ and, up to a projectivity, coordinate
$f(p)=\wp(p-u)$. Hence $R_L$ is the ordinary cross-ratio of the
four $f(p_i)$. In the difference $\wp(v)-\wp(w)$ the theta
addition formula gives factors $\vartheta_1(v-w)\vartheta_1(v+w)$
divided by $\vartheta_1(v)^2\vartheta_1(w)^2$, up to a common
constant. This identity also follows by comparing zeros and double
poles and the Laurent coefficient at $v=0$. All single-point factors
cancel in the cross-ratio. The difference arguments give the displayed
prime forms. The sum arguments give $\vartheta_1(A_{ij}-h)$ after
choosing compatible lifts. Translation to $\vartheta_h(A_{ij})$
introduces an exponential linear in $A_{ij}$ and a constant.
They cancel since $A_{12}+A_{34}=A_{13}+A_{24}=0$.

For a positive subset $ij$ the unnormalized one-complex-fermion
matter block is proportional to
$\vartheta_h(A_{ij})\prod_{k<l}E_{kl}^{q_kq_l}$
in local spin and prime-form frames \cite[(2.13)]{HS}.
Form the product for the subset and its complement, and divide by the
analogous product for $13,24$. The exponent differences are $+1$
at $12,34$, $-1$ at $13,24$, and zero at the other pairs.
The remaining theta factors give the formula. For an odd characteristic
the unnormalized block is used throughout, with no division by
$\vartheta_h(0)$.
\end{proof}
This is a fixed-spin test on the bosonic reduction. Its theta zeros
also have an intrinsic meaning: $d_{ij}$ vanishes at distinct points
precisely when $L\simeq\cO(p_i+p_j)$. The two complementary minors
then vanish together by $L^2\simeq\cO(\sum p_i)$.
A one-loop string amplitude would also require odd-moduli integration,
ghosts, external wavefunctions, loop momenta and the physical spin sum.

\section{The reduced density in the genus-two period derivative}\label{app:top-density}
The moduli derivative in \eqref{eq:physical-U} acts on the entire
first odd coefficient. For clarity we give the reduced density
entering that formula in theta and prime-form coordinates.

For an explicit local expression choose generic reference points
$y_1,\ldots,y_5$ for the $b$ insertions. In formulas with a theta
argument, points denote their Abel images in consistent lifts. Write
$\Delta_R$ for the vector of Riemann constants, $a_R=(u+v)/2$,
$d=(u-v)/2$, and take
\[
 s(z)=\frac{\vartheta[\delta](z-a_R)}
                {\sqrt{E(z,u)E(z,v)}}.
\]
In this convention one may use the following expression, up to a
moduli-independent normalization fixed with the first mixed response:
\begin{align}
 N &= C_*\, Z^{-15}\,
       \frac{\det(\langle\mu_i,q_j\rangle)}
            {\det(q_j(y_i))}
       H_b H_\beta\,
       \frac{\vartheta[\delta](d)^4}{E(u,v)^{3/4}},\label{eq:top-density}\\
 H_b&=\vartheta\big(\textstyle\sum y_i-u-v-3\Delta_R\big)
 \frac{E(u,v)\prod_{i<j}E(y_i,y_j)}
      {\prod_i E(y_i,u)E(y_i,v)}
 \frac{\prod_i\sigma(y_i)^3}{\sigma(u)^3\sigma(v)^3},\nonumber\\
 H_\beta&=
 \frac{\sigma(u)\sigma(v)\prod_i\sqrt{E(x_i,u)E(x_i,v)}}
 {\vartheta[\delta](\sum x_i-a_R-2\Delta_R)
 E(u,v)^{1/4}\prod_{i<j}E(x_i,x_j)\prod_i\sigma(x_i)^2}.
 \nonumber
\end{align}
Here $q_j$ is any basis of $H^0(K^2(D))$, $\sigma$ is Fay's
multivalued differential, and $Z$ is the chiral scalar factor in
\cite[(4.3)--(4.5)]{DPchiral}. In particular its cube is
\[
 Z^3=\frac{\vartheta(z_1+z_2-t-\Delta_R)E(z_1,z_2)
             \sigma(z_1)\sigma(z_2)}
 {\det(\omega_I(z_j))\,\sigma(t)E(z_1,t)E(z_2,t)}
\]
for generic auxiliary points. To obtain~\eqref{eq:top-density}, the $bc$ charges
are five $+1$ and two $-1$ and their background charge is three.
The superghost exponential charges are three $+1$ and two $-1/2$;
their pair exponents are $-q_iq_j$. These give $H_b,H_\beta$ by
chiral bosonization \cite{DPchiral,Sen}. The four spectator matter fermions
supply $\vartheta[\delta](d)^4$ up to their fixed cocycle sign; the
active fermion supplies $s(z)$. Their combined puncture prime-form
exponent is $1/4-4/4=-3/4$. Replacing the five reference evaluations
by the even slice multiplies the $b$ zero-mode determinant by the
displayed determinant ratio. The three smooth $\beta$ functionals
equal their center evaluations on all zero modes. This last equality
applies directly to the reduced determinant; the pair contraction
required the finite contact in~\eqref{eq:contact-D}.
Formula~\eqref{eq:top-density} makes the divergence in~\eqref{eq:physical-U} a derivative of
reduced theta functions, prime forms and finite determinants.
Writing \(M_\mu=(\langle\mu_i,q_j\rangle)\) and \(M_y=(q_j(y_i))\), the derivative of the log of their determinant ratio is
$\operatorname{tr}(M_\mu^{-1}\partial_aM_\mu-
M_y^{-1}\partial_aM_y)$. Freezing this ratio in general even
coordinates would give an incorrect coefficient.

\section{The ordered determinant shuffle at a separating NS node}\label{app:shuffle}
For Corollary~\ref{cor:signed-ns-sewing} both Ramond punctures are on the
genus-\(h\) core, and the common tail is an even-spin elliptic vacuum.
We keep the ordered bases of the local node quotients identical for
\(h=1,2\).

We use the multiplication resolutions of
\cite[proof of Lemma~9.5, (9.16)--(9.25)]{FKP}. Work on the
reduction, put kernels before quotient lifts, and reverse the order
of factors on dualizing. For rank vectors modulo two the exponent
for interchanging two blocks is
$r\cdot s=r_0s_0+r_1s_1$. At the node $Q$ put
\[
 P_Q=\Pi\mathcal O_Q,\quad H=\langle e,\theta_1e,\theta_2e\rangle,
 \quad N=H/P_Q,\quad Z=\Pi\mathcal O_{Z_B}.
\]
Here $P_Q$ maps to the span of $(\theta_1-\theta_2)e$ and $Z_B$ is
FKP's $0|1$ scheme at the node. Their ranks, in the order
$P_Q,H,N,Z$, are $0|1,1|2,1|1,1|1$. Write their rank vectors
as $p,\eta,n,z$, so $\eta=p+n$ and $z=n$.

On the normalization let $A,B$ be the spaces of sections of
$\Pi\omega(D'),\omega^2(D')$ for a sufficiently positive auxiliary
divisor $D'$ away from the node. Let $I,J$ be their respective jets
on $D'$, and $F,G$ their jets on the zero divisor of the
multiplication section. Each pair of jet spaces has equal rank.
The entries below denote ordered determinant factors; the rows are
in the order in which they occur on the left of FKP (9.20).
\[
\begin{array}{lll}
\toprule
\text{Resolution in FKP} & \text{Nodal curve} & \text{Normalization}\\
\midrule
 (9.24) & B\,H\,J^\vee & B\,J^\vee\\
 (9.23)^\vee & I\,A^\vee & I\,A^\vee\\
 (9.22)^\vee & G\,N\,H^\vee B^\vee & G\,B^\vee\\
 (9.21) & P_Q\,A\,F^\vee Z^\vee & A\,F^\vee\\
\bottomrule
\end{array}
\]
Write $a,b,g'$ for the rank vectors of $A,B,G$. Extracting the
node factors $H,N,H^\vee,P_Q,Z^\vee$ to the front in order gives
the exponent
\[
 \eta\cdot b+(n+\eta)\cdot(b+a+g')+p\cdot(a+g')=n\cdot b .
\]
This sign can change with $h$. To compare the two paths in the
determinant square, first cancel $J^\vee I$ and instead contract
$H^\vee B^\vee$ against $BH$ before extracting the node factors.
Relative to the normalized column, this contributes
\[
 (b+\eta)\cdot(b+\eta+a+g'+n)-b\cdot(b+a+g').
\]
Bringing $A$ to $A^\vee$ adds $a\cdot(n+p)$, and extracting the
surviving node factors ahead of $GF^\vee$ adds $g'\cdot(n+p)$.
The sum is again $n\cdot b$, since $\eta\cdot(\eta+n)=0$.
For example, if the auxiliary degree is fixed, the rank of $B$ changes
by $(1,2)$ when $h$ increases by one. Indeed, on the Ramond component
the even and odd summands before twisting by $D'$ are
$(K L^{-1})^2$ and $(K L^{-1})^2 L$, respectively, with
$\deg L=h$. Thus both paths acquire the same minus sign. Their
relative sign is $+1$. The residual jet contractions use the same
ordered node basis in both genera.

\paragraph{From the disconnected normalization to the two components.}
Write \(C,T\) for the core and tail, and use \(C\) before \(T\)
at each parity of a direct sum. The component map on a determinant
word is the permutation putting all core factors before all tail
factors, preserving the order in each component. Dualizing reverses
the two factors. Thus for a word \(X_1^{\pm}\cdots X_m^{\pm}\) the
exponent for extracting the component words is
\[
 \sum_{i<j}r_{i,T}\cdot r_{j,C}
       +\sum_{i:\,X_i\ {\rm dualized}}r_{i,T}\cdot r_{i,C}.
\]
Here a dual block has the same parity-rank vector as the original.

Apply this formula to the normalization column of the table.
Choose the auxiliary divisor on \(T\) of sufficiently large even
degree \(d\), away from the attaching point. On the even-spin
elliptic tail \(K_T=\cO_T\) and the spin bundle has degree zero.
After this twist, each of the two parity summands of both
\(\Pi\omega(D')\) and \(\omega^2(D')\) has \(d\) sections and
vanishing first cohomology. The two jet spaces at \(D'_T\) each
have rank \(d|d\). The restricted multiplication section has \(d\)
zeros there counted on the whole tail, since
\(\deg(K_T L_T^{-1}(D'_T))=d\); choose the zeros simple and off
the attaching point. The two restriction spaces on this zero
divisor likewise have rank \(d|d\). Consequently all six tail
blocks \(A_T,B_T,I_T,J_T,F_T,G_T\) have parity-rank vector zero
modulo two. Every crossing in the displayed sum has sign \(+1\).
Multiplication, restriction, and the identifications on the
zero divisors are direct sums of their component maps. Thus the
trivialization in (9.25)--(9.26) gives the ordered product of the
two multiplication trivializations in these term frames.

For completeness this calculation commutes with passage to the
component cohomology frames. In each component write a two-term
complex in bases \(V_i=(K_i,U_i)\), \(W_i=(dU_i,Q_i)\), where
\(K_i,Q_i\) represent its kernel and cokernel. Use lower-case
letters for the corresponding rank vectors. In
\(V_iW_i^\vee=(K_i,U_i,Q_i^\vee,(dU_i)^\vee)\)
the contraction has exponent \(u_i\cdot q_i\).
Adapting the two direct sums first, contracting, and extracting
the component cohomologies has exponent
\[
 u_C\cdot k_T+q_C\cdot u_T+
 (u_C+u_T)\cdot(q_C+q_T)+q_C\cdot(k_T+q_T).
\]
Extracting the component term determinants first and contracting
each has exponent
\[
 w_C\cdot(v_T+w_T)+u_C\cdot q_C+u_T\cdot q_T.
\]
They are equal modulo two, since \(w_C=u_C+q_C\) and
\(v_T+w_T=k_T+q_T\). This verifies multiplicativity also when
both elliptic cohomology groups are nonzero. The component Serre
pairings use the direct sum trace and these reversed duals.

The earlier sign in \cite[(9.16)--(9.19)]{FKP} must also be compared.
The node summand occurs first in (9.16) and last in (9.17).
Interchanging a \(1|1\) node space with the jets at \(e\)
ordinary simple zeros has exponent \((1,1)\cdot(e,e)=0\).
The maps that remain at the node identify the local bases of
\(Z\) and \(N\) up to the same fixed convention in both sewings:
the image of \(P_Q\) is generated by \((\theta_1-\theta_2)e\)
and the quotient basis is \(e,\theta_1e\).
The trivialization from (9.18) and the plumbing comparison in
Step~1 of the proof of \cite[Lemma~9.5]{FKP} likewise use just the
two ordered branch coordinates. Their joint local sign therefore
cancels in the ratio of attachments.

To identify the endpoints, first group the unmarked component
determinants. The unmarked tail terms \(\operatorname{Ber}R\Gamma\cO_T\)
and \(\operatorname{Ber}R\Gamma\mathcal P_T^k\) have Euler rank zero
in both parities. Adding the two moving NS marks introduces quotient
blocks of rank \(1|1\). Moving the core quotient past the unmarked tail
or past the other \(1|1\) quotient has even exponent. Perform the
identifications with the NS insertion factors in core--tail order
and retain that order. In the positive cotangent presentation the
ordered component modes and the ordered tangent tests give a block
diagonal Serre evaluation. Equivalently, reversing duals of the
pointed tangent spaces of ranks \(3h|2h\) and \(1|1\) gives the
factor \((-1)^h\); reversing the corresponding order of the dual
evaluation frames contributes the same factor. Their quotient is one.
The even plumbing row is first in both presentations.

The Ramond jets are on \(C\). The moving NS rows on each component
are appended in the order used in Corollary~\ref{cor:signed-ns-sewing}.
To pass from parity-grouped ghost insertions to the core-first BPZ
product, tail \(b\)-rows cross the odd rows of the core. The
once NS-marked core has \(2h\) such rows, and the tail is the same
in both sewings. This permutation has the same sign for \(h=1,2\),
also if the local NS row is extracted first, leaving \(2h-1\).
With the factorization hypotheses of the corollary, these
cotangent and ghost comparisons give the same sign in the two
attachments.

\paragraph{The ordinary matter determinant and its period frame.}
For the nodal curve \(X=C\cup_Q T\) the ordinary cohomology sequence is
\[
\begin{aligned}
0\longrightarrow H^0(\cO_X)&\longrightarrow
 H^0(\cO_C)\oplus H^0(\cO_T)
 \xrightarrow{\ (c,t)\mapsto c-t\ }\CC_Q\\
 &\longrightarrow H^1(\cO_X)\longrightarrow
 H^1(\cO_C)\oplus H^1(\cO_T)\longrightarrow 0 .
\end{aligned}
\]
Use the core and tail constants \(c,t\) as ordered frames. In these
frames the diagonal generator \((1,1)\) followed by the quotient lift
\((1,0)\) has determinant \(-1\). Denote the core and tail \(H^1\)
blocks by \(U,V\), of dimensions \(h,1\). Moving the node generator
past their two dual blocks contributes \((-1)^{h+1}\). With the order
reversed on dualizing, the remaining permutation is
\[
      c\,t\, V^\vee U^\vee \longmapsto c\,U^\vee\,t\,V^\vee .
\]
The \(h\) core dual modes cross the tail constant and the tail dual
mode. The sign of this permutation is \((-1)^{h(1+1)}=+1\), in
agreement with the component extraction formula above. The complete
raw sign is therefore
\[
        (-1)\,(-1)^{h+1}\,(+1)=(-1)^h .
\]
The node quotient is even, and the even-spin elliptic tail has no
odd \(\cO\)-cohomology. Taking the fifth power retains this sign.

To interpret it one must compare the raw dual volume with the
period volume used at the node and the two volumes used for the
ordered BPZ product on \(C,T\). For an actual exterior wedge of
rank \(n\), reversing its factors has sign
\(\epsilon_n=(-1)^{n(n-1)/2}\). If the comparison to these three
endpoint frames introduces one reversal from the raw dual order to
the forward Hodge order, its contribution to the attachment is
\[
     \frac{\epsilon_{h+1}}{\epsilon_h\epsilon_1}=(-1)^h .
\]
One such conversion would cancel the raw matter sign. Establishing
that it occurs exactly once requires the signed map from the
normalization sequence to the period determinant on \(X\) and the
ordered product of the period determinants on \(C,T\) used in BPZ
sewing. Lemma~\ref{lem:augmented} identifies the individual jump
classes with the duals of the normalized differentials under the
period pairing. Its determinant comparison is divided by its reduced
value, which removes the constant orientation factor at each endpoint.
A simultaneous reversal in the geometric and physical frames also
cancels from their ratio. This leaves the relative conversion
\(\rho_2/\rho_1\) in Corollary~\ref{cor:signed-ns-sewing}
undetermined in the inherited frames.

\end{document}